\documentclass[11pt,a4paper]{article}
\usepackage[utf8]{inputenc}
\usepackage[margin=2.0cm]{geometry}
\usepackage{amsmath,amssymb,mathtools,bm}
\usepackage{amsthm}
\newtheorem{proposition}{Proposition}
\newtheorem{corollary}{Corollary}
\usepackage{booktabs,longtable,array}
\usepackage{graphicx}
\usepackage{xcolor}
\usepackage{tikz}
\usetikzlibrary{arrows.meta,positioning,calc,decorations.pathreplacing,fit}
\usepackage{microtype}
\usepackage{enumitem}
\usepackage{braket}
\usepackage{hyperref}
\newcommand{\vev}[1]{\left\langle #1 \right\rangle}
\hypersetup{colorlinks=true,linkcolor=blue,urlcolor=blue,citecolor=blue}
\graphicspath{{./}}
\newcommand{\safeincludegraphics}[2][]{%
  \IfFileExists{#2}{%
    \includegraphics[#1]{#2}%
  }{%
    \fbox{\parbox{0.85\textwidth}{\centering\vspace{1.0cm}\textbf{Figure Placeholder}\\[0.35em]\small\texttt{\detokenize{#2}}\vspace{1.0cm}}}%
  }%
}
\newcommand{\Tr}{\operatorname{Tr}}
\newcommand{\Ree}{\operatorname{Re}}
\newcommand{\Imm}{\operatorname{Im}}

\newcommand{\ii}{\mathrm{i}}
\newcommand{\dd}{\mathrm{d}}

\newcommand{\tr}{\operatorname{tr}}
\newcommand{\succeqzero}{\succeq 0}

\newcommand{\psd}{\succeq 0}

\title{Some Aspects of Matrix Theory via Positivity Bootstrap}

\author{Shu Luo\thanks{\texttt{luo-s26@mails.tsinghua.edu.cn}}\\
\small\textit{C. N. Yang Institute for Advanced Study, Tsinghua University, Beijing 100084}}
\date{December 2026}

\begin{document}
\maketitle

\begin{abstract}
We apply and extend the positivity bootstrap framework of Lin and Zheng (arXiv:2410.14647) to static and dynamical observables in the Banks-Fischler-Shenker-Susskind (BFSS) matrix model. At large $N$ we obtain ground-state bounds, as well as thermal-energy and real-time correlator intervals in the ungauged model. At finite $N$ we retain independent multi-trace moments and implement a full color--rotation component decomposition. Specifically, for $SU(3)$ model, we are able to get an island for ground state wavefunction radius. For the $SU(2)$ threshold bound state we derive an analytic bound on membrane dipole fluctuations. Combining algebraic identities with published moment bounds, we constrain the mean excitation energy of the complete three-form current. We also show its dissociation into two D0-branes dominates the excitation probability of a weak Gaussian null-flux pulse in the long-pulse limit.
\end{abstract}

\tableofcontents

\section{Introduction and motivation}

The BFSS model is a maximally supersymmetric $0+1$-dimensional Yang--Mills theory, proposed as a nonperturbative description of M-theory in the infinite-momentum frame~\cite{BFSS,PolchinskiMTheory}. Its matrix degrees of freedom describe the collective coordinates of $N$ D0-branes. At large $N$ and strong 't~Hooft coupling, the model is related to the near-horizon D0-brane geometry~\cite{IMSY}. Finite-temperature lattice calculations have tested this gauge/gravity relation quantitatively at both large $N$ and finite $N$~\cite{BerkowitzEtAl,HanadaFiniteN}. Computing observables directly in BFSS therefore offers a way to study both strongly coupled supersymmetric dynamics and quantum gravity.

The zero-temperature problem is difficult because the commutator potential vanishes whenever the matrices commute. D0-branes can then separate along noncompact flat directions. The Hamiltonian has a continuum at threshold~\cite{SupermembraneContinuum}, although supersymmetry is expected to allow a normalizable zero-energy bound state in the gauge-singlet sector. Index calculations and bound-state analyses support this picture~\cite{SethiStern,MNS}. These flat directions make finite-dimensional diagonalization and unconstrained variational calculations hard to control.

In the bootstrap approach to BFSS theory, we work directly with moments. We search over linear functionals on a finite operator algebra, require every retained exact identity to hold, and impose
\begin{equation}
 \left\langle \mathcal O^\dagger\mathcal O\right\rangle\geq0
 \label{eq:intro-positivity}
\end{equation}
for every operator $\mathcal O$ in the truncated space. This moment-matrix approach has been used in ordinary and matrix quantum mechanics~\cite{HHK}, and even simple BFSS inequalities give useful bounds on $\langle\Tr X^2\rangle$~\cite{LinD0}. Supersymmetry supplies further relations: in a zero-energy ground state, $Q_\alpha|\Omega\rangle=0$, so the supercharge equations connect many bosonic and fermionic moments. Our large-$N$ construction follows the $SO(9)$-resolved BFSS construction of Lin and Zheng~\cite{LinZhengBFSS}.

Two features matter when building this hierarchy. Positivity must hold in every $SO(9)$ irreducible channel, including all mixed tensor structures within a channel. We generate the invariant tensors and crossing matrices with GroupMath~\cite{GroupMath}. The choice of variables also changes at finite $N$. Planar factorization closes the leading single-trace equations, but connected multi-trace moments remain independent at finite $N$. In principle one must also account for finite-rank trace identities~\cite{Procesi} and separate color-singlet and color-adjoint Gram matrices; for this organization we follow the matrix and lattice-gauge-theory approach of Ref.~\cite{KazakovaZhengFiniteN}.

Recent work has extended the matrix bootstrap in several directions. Higher-level bosonic multimatrix calculations~\cite{LinZhengMultimatrix2026} and a modern Matrix-theory review~\cite{LinTASI2025} provide useful context. Collective loop-space methods reorganize bosonic kinetic constraints using coordinate moments~\cite{LiuCollective2026}, while BPS bootstrap studies heavy supersymmetric states in four-dimensional $\mathcal N=4$ Yang--Mills theory~\cite{ChenBPSBootstrap2026}. Thermal EEB methods~\cite{thermal-mqm} now include direct relative-entropy conic optimization~\cite{AdamsConicThermal2026}, alongside real-time and Euclidean correlator frameworks~\cite{LMN,Euclidean2pt}. Three recent $SU(2)$ BFSS studies supply complementary wavefunction and bootstrap benchmarks~\cite{MichelScheinpflugYinSU2,BajajLinSU2,SanjurjoZikopoulosSU2}.

Our focus is the full nine-boson, sixteen-fermion BFSS system. We pursue four complementary directions: higher static truncations organized by fusion trees; ungauged thermal energies, real-time correlators, and a squeezed-state quench; finite-color component moments with an $SU(3)\times\operatorname{Spin}(9)$ implementation; and response bounds for a DLCQ-compatible weak null-flux pulse. These applications employ distinct state assumptions and operator algebras. 

The remainder of the paper is organized as follows. In Sec.~\ref{large N static}, we begin with the large-$N$ ground-state $SO(9)$ operator basis and introduce the algebraic, Gauss, supersymmetry, and positivity constraints. We use the analytic Level-6 boundary together with the Level-7 and complete six-fermion Level-$8^+$ results to check our implementation against Ref.~\cite{LinZhengBFSS}. We then construct the complete Level-9 and Level-$10^+$ models, compare their results in Fig.~\ref{fig:l7}, and locate the Level-$8^+$ left endpoint using a joint square relaxation. In Sec.~\ref{sec:bfss-energy-temperature}, we study the ungauged large-$N$ energy--temperature relation using the static thermal bootstrap framework of Ref.~\cite{thermal-mqm}, obtaining bosonic, fermionic, and total energy intervals at fixed Monte Carlo radii.

In Sec.~\ref{sec:bfss-thermal-realtime}, we turn to the real-time correlator bootstrap of thermal large-$N$ BFSS, using the framework presented in Sec.~\ref{sec:bfssrt-framework}. We present ungauged Level-6 and full-EEB Level-8 calculations at $T=0.5$ ($\beta=2$), and compare the short-time bootstrap bounds with large-$N$ extrapolations of the Gaussian-state approximation~\cite{BuividovichGaussianBFSS} (detailed in Appendix~\ref{app:gaussian-bfss}), finding compatible short-time imaginary data after separating the known initial-radius dependence. We then treat the nonstationary equal-time radius and dilation flow after an instantaneous canonical squeeze of an ungauged thermal reference state, using degree-ten Bernstein time tests and initial-reference EEB without imposing thermal equilibrium during the subsequent evolution.

In Sec.~\ref{sec:finite N}, we describe the finite-$N$ ground-state construction and retain the single-open-word ($m=1$) organization as a methodological baseline. We then specialize to $SU(3)$, build finite-norm component Gram spaces with the enlarged admissible Ward and stationarity catalog, and present the completed $K$ and normalized $R^4$ scans, including closed Level-10 candidate boundaries. The lower-level curves use independently recomputed full color--rotation decompositions.

Section~\ref{sec:gefree} studies the internal response of the two-D0 bound state to an eleven-dimensional four-form flux. We derive an equal-time bound on the membrane dipole and express the variance of the complete current, including its fermion bilinear, in terms of a bosonic determinant. The Level-14 intervals of Bajaj and Lin~\cite{BajajLinSU2} then constrain the mean excitation energy. We identify the scattering channel selected by the complete current. Using the exterior estimates of Muramatsu~\cite{MuramatsuResponse}, we bound the total low-energy weight of stable excitations in Proposition~\ref{prop:current-bound-weight}. With the scattering theorem of Qi~\cite{QiBFSSScattering}, this gives the long-pulse dissociation fraction in Corollary~\ref{cor:current-dissociation} and the energy distribution of the outgoing pair.

Section~\ref{sec:conclusion} summarizes our findings and discusses open directions. Finally, Appendix~\ref{app:correlator} presents the quartic-MQM complex-time benchmark and the thermal frequency-domain bootstrap with its quartic-MQM results, and Appendix~\ref{app:gaussian-bfss} documents our Gaussian-state implementation and two-time extension. Appendix~\ref{app:numerical-audits} provides numerical audits for the calculations in the main text, and Appendix~\ref{app:two-d0-point-weight} proves the threshold bound-state weight estimate of Proposition~\ref{prop:current-bound-weight}.

\section{Large-\texorpdfstring{$N$}{N} static moment bootstrap}\label{large N static}
\subsection{Model, conventions, and target observable}

The BFSS model~\cite{BFSS} contains nine adjoint Hermitian bosonic matrices $X_I$, their conjugate momenta $P_I$, and sixteen adjoint Majorana fermionic matrices $\psi_\alpha$. Writing $\lambda_{\rm tH}=N g_{\rm YM}^2$ and setting this coupling to one, we use the Hamiltonian
\begin{equation}
 H=N^2\,\tr\!\left[
 \frac12 P_I P_I
 -\frac14[X_I,X_J][X_I,X_J]
 -\frac12\psi_\alpha(\Gamma^I)_{\alpha\beta}
 [X_I,\psi_\beta]
 \right].
 \label{eq:Hamiltonian}
\end{equation}
Here $I=1,\ldots,9$, $\alpha=1,\ldots,16$, and $\tr=N^{-1}\Tr$; repeated indices are summed. The real symmetric gamma matrices satisfy $\{\Gamma^I,\Gamma^J\}=2\delta_{IJ}$, with $\Gamma^{IJ}=\frac12[\Gamma^I,\Gamma^J]$. For traceless $SU(N)$ matrices the canonical algebra is
\begin{align}
 [(X_I)_{ij},(P_J)_{kl}]&=\frac{\ii}{N}\delta_{IJ}\Pi_{ij;kl},\nonumber\\
 \{(\psi_\alpha)_{ij},(\psi_\beta)_{kl}\}&=\frac1N\delta_{\alpha\beta}\Pi_{ij;kl},\qquad
 \Pi_{ij;kl}=\delta_{il}\delta_{jk}-\frac1N\delta_{ij}\delta_{kl}.
 \label{eq:normalized-canonical-algebra}
\end{align}
All other elementary brackets vanish. The generator of time evolution has prefactor $N\Tr=N^2\tr$; $K$ below is its kinetic contribution divided by $9N^2$. We use the anti-Hermitian momentum variable
\begin{equation}
 \widetilde P=-iP.
 \label{eq:Ptilde}
\end{equation}
In this convention the kinetic objective is
\begin{equation}
 K=-\frac12 m_{PP},
 \qquad
 m_{PP}=\frac19\vev{\tr\widetilde P_I\widetilde P_I},
 \label{eq:Kobjective}
\end{equation}
while the physical kinetic energy $K$ remains positive. The horizontal scan parameter is
\begin{equation}
 x_2=\frac19\vev{\tr X_I X_I}.
 \label{eq:x2}
\end{equation}

In these canonical conventions, the supercharge is written as
\begin{equation}
 Q_\alpha=N\Tr\!\left[P_I(\Gamma^I)_{\alpha\beta}\psi_\beta
 -\frac{\ii}{2}[X_I,X_J](\Gamma^{IJ})_{\alpha\beta}\psi_\beta\right].
 \label{eq:normalized-supercharge}
\end{equation}
Let $\mathcal G_A$ generate the $SU(N)$ color transformations, with $A=1,\ldots,N^2-1$. The supersymmetric gauge-singlet ground state satisfies
\begin{equation}
 Q_\alpha\lvert\Omega\rangle=0,\qquad
 \mathcal G_A\lvert\Omega\rangle=0 .
 \label{eq:groundstate}
\end{equation}
The bootstrap represents this state through moment functionals satisfying these conditions, the operator algebra, and Hilbert-space positivity.

We assign the fields the following fractional levels:
\begin{equation}
 \ell(X)=1,
 \qquad \ell(P)=2,
 \qquad \ell(\psi)=\frac32.
 \label{eq:levels}
\end{equation}
For an ordered word $w=A_1A_2\cdots A_n$, define
\begin{equation}
 \ell(w)=\sum_{r=1}^{n}\ell(A_r).
\end{equation}
At cutoff $L$, we keep invariant moments with $\ell(w)\leq L$. A given field sequence can contain more than one $SO(9)$ singlet channel, so a moment variable carries both a word label $w$ and an invariant-channel label $a$:
\begin{equation}
 m_{w,a}=\vev{\tr\!\left(\mathcal I^{(a)}\cdot w\right)},
 \qquad
 a=1,\ldots,n_{\mathbf 1}(w).
 \label{eq:moments}
\end{equation}
Here $\mathcal I^{(a)}$ is an $SO(9)$ invariant tensor constructed and normalized with GroupMath~\cite{GroupMath}. Permuting open indices changes the invariant basis. We use exact crossing matrices to return each permuted tensor to the canonical invariant basis. This keeps distinct index pairings separate.

\subsection{Constraints}

Let $|A|=0$ for a bosonic factor and $|A|=1$ for a fermionic factor, with parity added modulo two. For a single trace, moving the first factor around the trace produces a graded sign:
\begin{equation}
 \vev{\tr(A_1A_2\cdots A_n)}
 =(-1)^{|A_1|\sum_{r=2}^{n}|A_r|}
 \vev{\tr(A_2\cdots A_nA_1)}+\mathcal C_{\rm can}.
 \label{eq:cyclicity}
\end{equation}
The term $\mathcal C_{\rm can}$ contains the bosonic CCR contact terms from reordering $P$ and $X$, as well as the fermionic CAR contact terms generated when a fermion passes other fermions. Color-index contractions of these canonical brackets can generate double traces. At large $N$, factorization turns them into products of lower moments~\cite{tHooft}. We first compute the correction with open tensor indices, then project it onto the invariant channels of the rotated word.

\paragraph{Hermiticity.}

We impose compatibility with Hermitian conjugation before reducing the moment variables. Conjugation reverses the ordered word, complex-conjugates its invariant tensor, and contributes a minus sign for every internal $\widetilde P=-\ii P$. In our generally complex tensor basis, the relation is
\begin{equation}
 \overline{m_{w,a}}=(-1)^{n_{\widetilde P}(w)}
 \sum_b R^{\rm H}_{ab}(w\rightarrow w^{\rm rev})m_{w^{\rm rev},b}.
 \label{eq:hermiticity}
\end{equation}
Here $n_{\widetilde P}(w)$ counts momentum factors in $w$, and $R^{\rm H}$ is the change-of-basis matrix obtained by reversing the tensor indices and complex-conjugating the invariant tensor. In a Hermiticity-adapted basis the independent coordinates can be chosen real~\cite{LinZhengBFSS}. We first preserve real and imaginary parts in the invariant-tensor basis and solve these relations together with the Gram Hermiticity equations $M^{(R)}=(M^{(R)})^\dagger$ to determine the independent real coordinates.

\paragraph{Gauss-law insertions.}

Physical states are gauge singlets. Therefore, for every base operator $O$, one imposes
\begin{equation}
 \vev{\tr(O\mathcal G)}=0.
 \label{eq:gauss}
\end{equation}
Here $\mathcal G$ is the traceless matrix Gauss constraint associated with the generators $\mathcal G_A$ in Eq.~\eqref{eq:groundstate}. In matrix notation,
\begin{equation}
    \mathcal G = \left(\ii[X_I, P_I] + \frac12\{\psi_\alpha, \psi_\alpha\}\right)_{\rm adj}\,.
\end{equation}
The subscript ${\rm adj}$ projects the full matrix expression onto its traceless color-adjoint part; an overall normalization of the Gauss constraint does not change its singlet kernel.
We project the open-index contractions in $XP-PX$ and $\psi\psi$ onto invariant channels before assembling the equations. This avoids building exponentially large dense tensors.

\paragraph{Supersymmetric Ward identities.}

The supersymmetry condition in Eq.~\eqref{eq:groundstate} implies the following Ward identities.
Thus for every odd-fermion operator $O_\alpha^{(r)}$, where $r$ labels an independent ordered-word spinor coupling, the ground-state condition gives
\begin{equation}
 \vev{\{Q_\alpha,O_\alpha^{(r)}\}}=0.
 \label{eq:susyward}
\end{equation}
To make this identity more explicit, define $\delta_\alpha A=[Q_\alpha,A]_{\rm gr}$, using a commutator for even $A$ and an anticommutator for odd $A$. Equation~\eqref{eq:normalized-supercharge} gives
\begin{align}
 \delta_\alpha X_I&=-\ii(\Gamma^I)_{\alpha\beta}\psi_\beta,\nonumber\\
 \delta_\alpha\psi_\beta&=(\Gamma^I)_{\alpha\beta}P_I
 -\frac{\ii}{2}(\Gamma^{IJ})_{\alpha\beta}[X_I,X_J],\nonumber\\
 \delta_\alpha P_I&=(\Gamma^{IJ})_{\alpha\beta}[X_J,\psi_\beta].
 \label{eq:exact-susy-variations}
\end{align}
We keep the graded sign picked up when the supercharge passes preceding fermions. We also project the varied tensor onto invariant channels before writing the moment expression. Doing this early avoids forming the full, high-dimensional outer-product tensor.

\paragraph{Positive semidefinite constraints.}
Apart from linear equalities, we also have SDP constraints. Since a Gram product adds the levels of its two factors, each one-sided operator is chosen according to $\ell(O)\leq L/2$. These operators are decomposed into irreducible $SO(9)$ representations $R$:
\begin{equation}
 O_{w,a;\mu}^{(R)},
 \qquad \mu=1,\ldots,\dim R.
\end{equation}
For arbitrary complex coefficients $c_{w,a}$, Hilbert-space positivity implies
\begin{equation}
 \sum_{w,a;v,b}c_{w,a}^*
 M^{(R)}_{(w,a),(v,b)}c_{v,b}\geq0,
\end{equation}
where
\begin{equation}
 M^{(R)}_{(w,a),(v,b)}
 =\sum_{\mu}
 \vev{\tr\!\left[
 (O_{w,a;\mu}^{(R)})^\dagger O_{v,b;\mu}^{(R)}
 \right]}.
 \label{eq:momentblock}
\end{equation}
Every irreducible representation therefore supplies an independent positive-semidefinite constraint
\begin{equation}
 M^{(R)}\psd.
 \label{eq:psd}
\end{equation}

\subsection{Level-6 analytic bootstrap bound}

At fixed $x_2$, Level 6 contains 139 variables to be eliminated and 408 nonzero affine relations. The linear system has rank 129, leaving ten real free variables.

\paragraph{Upper bound from an explicit PSD block.}
Up to the fixed Clebsch--Gordan normalizations adopted here, we use the three spinor operators
\begin{equation*}
 \mathcal O_{1,\alpha}=\psi_\alpha,
 \qquad
 \mathcal O_{2,\alpha}
   =(\Gamma^I)_{\alpha\beta}X_I\psi_\beta,
 \qquad
 \mathcal O_{3,\alpha}
   =(\Gamma^I)_{\alpha\beta}\psi_\beta X_I.
\end{equation*}
The order of $X$ and $\psi$ matters. Although $\mathcal O_2$ and $\mathcal O_3$ belong to the same $SO(9)$ spinor representation, they are different matrix words. Before reduction, the block is
\begin{equation*}
 M_{rs}=\sum_{\alpha}
 \vev{\tr\!\left(\mathcal O_{r,\alpha}^{\dagger}
                         \mathcal O_{s,\alpha}\right)},
 \qquad r,s=1,2,3,
\end{equation*}
Define the four-point coordinate $a_4=M_{33}/144=\frac1{144}\sum_\alpha\vev{\tr(\mathcal O_{3,\alpha}^\dagger\mathcal O_{3,\alpha})}$. After the same fixed congruence normalization of the three rows, the Ward equations give
\begin{equation}
 B_{\rm up}=
 \begin{pmatrix}
  8&18K&-18K\\
  18K&144(x_2-a_4)&0\\
  -18K&0&144a_4
 \end{pmatrix}\psd.
 \label{eq:l6-upper-block}
\end{equation}
This is the moment, or Gram, matrix in the $SO(9)$ spinor irrep $R=(0,0,0,1)$. The diagonal minors give $a_4\geq0$ and $x_2-a_4\geq0$. The rest of the PSD condition relates these positive four-point norms to the Yukawa/kinetic entries $18K$. For $0<a_4<x_2$, the Schur complement gives
\begin{equation*}
 0\leq8-\frac{(18K)^2}{144(x_2-a_4)}
          -\frac{(18K)^2}{144a_4}.
\end{equation*}
Since $\frac{1}{a_4}+\frac{1}{x_2-a_4}\geq\frac{4}{x_2}$ with equality at $a_4=x_2/2$, we obtain from positivity
\begin{equation}
 K^2\leq\frac{8x_2}{9},
 \qquad
 K_{\max}^{(6)}(x_2)=\frac23\sqrt{2x_2}.
 \label{eq:l6upper}
\end{equation}

\paragraph{Lower bound from elimination of the other moments.}

Another Level-6 block (including $X$ and $P$) contains the simple $2\times2$ principal minor
\begin{equation}
 \begin{pmatrix}
  9x_2&9/2\\
  9/2&18K
 \end{pmatrix}\psd.
 \label{eq:l6-heisenberg-block}
\end{equation}
Its determinant gives the canonical uncertainty contribution
$ x_2K\geq\frac18\,.$
The mixed $X$--$P$--fermion blocks and supersymmetric Ward identities strengthen this lower bound by constraining the auxiliary moments. In the analytic Level-6 reduction of Ref.~\cite{LinZhengBFSS}, the result strengthens it to
\begin{equation}
 x_2\geq\frac{3K^2}{16}+\frac{1}{8K},
 \qquad K>0.
 \label{eq:l6-lower-rational}
\end{equation}

The MOSEK~\cite{MOSEK} scan reproduces the boundary obtained by the analytic Level-6 elimination of Ref.~\cite{LinZhengBFSS}. At fixed $x_2$, its lower branch is the smallest positive root of
\begin{equation}
 3K^3-16x_2K+2=0.
 \label{eq:l6lowerpoly}
\end{equation}
When three real roots exist, they can be written as
\begin{equation}
 K_j=\frac83\sqrt{x_2}\cos\left[
 \frac13\arccos\left(-\frac{9}{64x_2^{3/2}}\right)
 -\frac{2\pi j}{3}\right],
 \qquad j=0,1,2,
 \label{eq:l6-cubic-roots}
\end{equation}
and $K_{\min}^{(6)}$ is the smallest positive member of this set.

At the tip the two curves meet, with $x_2=9K^2/8$. Substituting this into the cubic gives
\begin{equation}
 3K^3-16\left(\frac98K^2\right)K+2=2-15K^3=0.
\end{equation}
We therefore obtain
\begin{equation}
 K_* =\left(\frac{2}{15}\right)^{1/3},
 \qquad
 x_{2,\min}^{(6)}=\frac98\left(\frac{2}{15}\right)^{2/3}
 =\frac34\left(\frac3{50}\right)^{1/3}
 \simeq0.293615.
 \label{eq:l6threshold}
\end{equation}

\subsection{Complete irreducible blocks and static bounds}\label{sec: complete psd}

The static hierarchy is organized by the level of the words on the two sides of each Gram matrix. For a projected word $[W]_{R,a}$ we use
\begin{equation}
 [W]_{R,a}\equiv {\cal P}_{R,a}W,
 \qquad a=1,\ldots,\mu_R(W),
 \label{eq:static-projected-word}
\end{equation}
where ${\cal P}_{R,a}$ projects the ordered word $W$ onto the $a$th copy of the $SO(9)$ irrep $R$. A repeated superscript in $[W]_{R}^{\oplus m}$ denotes $m$ distinct ordered projection channels. They are independent entries until the exact cyclicity, Hermiticity, and Ward equations identify them.

For a list ${\cal B}_R$ of projected operators, the complex Hermitian block is
\begin{equation}
 (M_R)_{ab}=\left\langle {\cal B}_{R,a}^{\dagger}{\cal B}_{R,b}\right\rangle,
 \qquad
 {\cal R}(M_R)=
 \begin{pmatrix}
  \Ree M_R&-\Imm M_R\\
  \Imm M_R& \Ree M_R
 \end{pmatrix}\succeqzero .
 \label{eq:static-block-realification}
\end{equation}
The complex order $n_R=|{\cal B}_R|$ counts projected operators in the block; the $SO(9)$ dimension $\dim R$ is a separate representation label. The real cone used by the solver has order $2n_R$. This distinction is important when comparing the number of matrix entries with the number of moment variables.

\paragraph{Growth of the static hierarchy.}

The hierarchy grows in several different ways. Level 6 is the analytic base problem, whose closed-form boundaries in Eqs.~\eqref{eq:l6upper} and \eqref{eq:l6-lower-rational} provide analytic benchmarks for the higher truncations. Level 7 adds the first higher-word channels while maintaining the Level-6 equations. Level $8^+$ adds the complete six-fermion kinematic sector and all three-fermion operators. Level 9 adds the complete $XP\psi$ and $XXX\psi$ half-words. Level 10 keeps the full operator basis and its exact equality system. The present Level-$10^+$ extension keeps every Level-10 block and adds the four ordered $X\psi^3$ half-words in all of their $SO(9)$ channels, including the old--new cross entries.

The resulting matrix scale is summarized in Table~\ref{tab:static-hierarchy-scale}. Here ``All variables'' are the unreduced, normalization-fixed coordinates of the exact moment equations, ``Constraint rank'' is the rank of all assembled affine linear relations, ``Free coordinates'' are the coordinates left after exact elimination, and ``PSD Gram blocks'' is the number of irreducible Gram blocks. For Level $10^+$ the raw row is the effective coordinate count of the common lifted symbolic model after the fixed normalization entries are removed: it includes 100 auxiliary coordinates $p_{ab}$ replacing products $m_am_b$ in the planar relations, as well as the symbolic $x_2^2$ coordinate. These counts precede the pointwise substitution of $x_2$; the $p_{ab}$ parametrize the product relaxation.

\begin{table}[htbp]
  \centering\scriptsize
  \caption{Static SDP model sizes from Level 6 through the Level-$10^+$ extension.}
 \label{tab:static-hierarchy-scale}
  \begin{tabular}{@{}lrrrrr@{}}
 \toprule
  Quantity & Level 6 & Level 7 & Level $8^+$ & Level 9 & Level $10^+$\\
 \midrule
  All variables & 139 & 1,136 & 5,164 & 24,150 & 146,401\\
  Constraint rank & 129 & 1,119 & 5,099 & 24,002 & 145,134\\
 Free coordinates & 10 & 17 & 65 & 148 & 1,267\\
PSD Gram blocks & 10 & 12 & 19 & 21 & 30\\
 \bottomrule
 \end{tabular}
\end{table}

\paragraph{Fusion-tree evaluation of Ward and Gram contractions.}\label{sec:fusion-tree}

The higher-level calculations evaluate Ward identities and Gram entries through fusion trees. Intermediate $SO(9)$ representations organize contractions of the ordered operator basis, allowing common subwords to share the same intertwiners while preserving the full set of moment constraints.

For an ordered word $w=A_1\cdots A_n$, we choose a binary tree whose leaves are the elementary fields and whose internal vertices fuse two contiguous subwords. A vertex $v$ stores the ordered subword $w_v$, its fermion parity, the $SO(9)$ representation $R_v$, and the multiplicity label within that representation. If $v$ has children $v_L$ and $v_R$, its projected tensor is assembled recursively as
\begin{equation}
 {\cal T}_{v}^{R,\alpha}
 =\sum_{\beta,\gamma}
 C^{R,\alpha}_{R_L,\beta;R_R,\gamma}\,
 {\cal T}_{v_L}^{R_L,\beta}
 {\cal T}_{v_R}^{R_R,\gamma},
 \qquad w_v=w_{v_L}w_{v_R},
 \label{eq:fusion-tree-recursion}
\end{equation}
where $C$ is the exact Clebsch--Gordan/intertwiner tensor in the fixed GroupMath convention. The tree also records the graded sign acquired when fermionic subwords are exchanged and the matrix-trace ordering at the root. Thus two words with the same multiset of fields but different order, such as $X\psi X\psi$ and $X\psi\psi X$, remain different nodes and produce different Gram entries.

As a worked example, consider the word 
\begin{equation}
 w_{\alpha\beta}^{IJ}=X_I\psi_\alpha X_J\psi_\beta .
 \label{eq:fusion-tree-example-word}
\end{equation}
We first project the two ordered subwords
\begin{equation}
 u_{I\alpha}=X_I\psi_\alpha,
 \qquad
 v_{J\beta}=X_J\psi_\beta,
 \label{eq:fusion-tree-example-subwords}
\end{equation}
using the fixed decomposition $9\otimes16=16\oplus128$. For a chosen intermediate channel $S$ and multiplicity $a$, the left subtree is
\begin{equation}
 u^{S,a}_{\rho}
 =C^{S,a;\rho}_{9,I;16,\alpha}\,X_I\psi_\alpha,
 \qquad
 v^{S',b}_{\sigma}
 =C^{S',b;\sigma}_{9,J;16,\beta}\,X_J\psi_\beta .
 \label{eq:fusion-tree-example-left-right}
\end{equation}
The root then couples $S$ and $S'$ to the final channel $(R,c)$:
\begin{equation}
 [X\psi X\psi]_{R,c;\mu}
 =\sum_{S,a,S',b,\rho,\sigma}
 C^{R,c;\mu}_{S,a,\rho;S',b,\sigma}
 u^{S,a}_{\rho}v^{S',b}_{\sigma} .
 \label{eq:fusion-tree-example-root}
\end{equation}
For example, the ordered $16\otimes16$ branch decomposes as
\begin{equation}
 16\otimes16=1\oplus9\oplus36\oplus84\oplus126,
 \qquad \operatorname{Sym}^2(16)=1\oplus9\oplus126,
 \qquad \bigwedge^2(16)=36\oplus84.
 \label{eq:fusion-spinor-square}
\end{equation}
The $16\otimes128$, $128\otimes16$, and $128\otimes128$ branches use their own exact intertwiner tables. 

The same example shows how an individual Gram entry is produced. If the two one-sided operators are the $(R,c)$ projections of $X\psi X\psi$ and $X\psi\psi X$, the two projections give
\begin{equation}
 (M_R)_{(X\psi X\psi,c),(X\psi\psi X,d)}
 =\sum_{\mu}
 \left\langle
 [X\psi X\psi]_{R,c;\mu}^{\dagger}
 [X\psi\psi X]_{R,d;\mu}
 \right\rangle .
 \label{eq:fusion-tree-example-gram-entry}
\end{equation}
The two trees share the $X\psi$ and $\psi X$ intertwiners and preserve the distinct matrix orderings. Cyclicity, canonical $X$--$P$ reordering, and Hermiticity reduce the resulting coefficient to an entry of the joint block $M_R$.

For each subtree the ordered coupling is specified by
\begin{equation}
 [w_v]_{R_v,a_v},\qquad |w_v|=\sum_{A\in w_v}|A|\pmod2.
\label{eq:fusion-tree-key}
\end{equation}
Here $a_v$ distinguishes repeated copies of $R_v$. The root also has the cyclic ordering of the matrix factors; tree recoupling changes the representation basis without permuting that product. Common subwords share the same intertwiners in Gram products and Ward identities, with the final projection selecting the required representation.

For the Level-$10^+$ half-word $X\psi^3$, the unfused rotation-index space has dimension $9\cdot16^3=36{,}864$. Resolving the three-spinor subtree as in Eq.~\eqref{eq:static-psi3-decomposition}, then coupling it to the vector, organizes the contraction by intermediate representations and multiplicities. The four orderings $X\psi\psi\psi$, $\psi X\psi\psi$, $\psi\psi X\psi$, and $\psi\psi\psi X$ remain separate operators. Exact permutation or recoupling maps couple nonadjacent tensor factors while preserving their matrix product order.

Every leaf and internal vertex is kept in exact arithmetic. Coefficients are represented by rational numbers multiplied by the finite radical factors fixed by the invariant-tensor basis. After the root is projected, the result is expanded into the affine or quadratic polynomial in the moment coordinates. The algebraic reduction applies cyclicity, canonical $X$--$P$ reordering, Hermiticity, Gauss-law insertions, and supersymmetric Ward identities. In the $x_2$ scan, $x_2$ and $x_2^2$ remain symbolic through this common elimination step; the resulting common map is then specialized to each value of $x_2$.

\paragraph{Level $8^+$: joint six-fermion positivity.}

The $8^+$ calculation adds the pure six-fermion kinematic sector and all three-fermion operators. The ordered three-spinor tensor product obeys
\begin{equation}
 16^{\otimes3}=5(16)\oplus4(128)\oplus3(432)
 \oplus(672)\oplus2(768).
 \label{eq:static-psi3-decomposition}
\end{equation}
Whenever a three-fermion channel shares an irrep with an original block, we use one joint Gram matrix,
\begin{equation}
 M_R^{(8^+)}=
 \begin{pmatrix}
  M_R^{\rm original}&C_R\\ C_R^\dagger&M_R^{\psi^3}
 \end{pmatrix}\succeq0,
 \qquad
 (C_R)_{ab}=\vev{({\cal B}^{\rm original}_{R,a})^\dagger
 [\psi\psi\psi]_{R,b}} .
 \label{eq:static-level8plus-joint-gram}
\end{equation}
For a trial radius interval $[c-r,c+r]$, $c$ is its center, $r>0$ its half-width, and $s=(x_2-c)/r$ the normalized radius. Introduce $h$ as an outer lift of $s^2$ and $\zeta$ as the corresponding lift of $x_2^2$. The left endpoint is located with the square relaxation
\begin{equation}
 x_2=c+rs,\qquad
 x_2^2\longrightarrow\zeta=c^2+2crs+r^2h,\qquad
 \begin{pmatrix}1&s\\s&h\end{pmatrix}\succeq0,
 \quad h\leq1,\quad -1\leq s\leq1,
 \label{eq:static-level8plus-radius-search}
\end{equation}
which gives the endpoint estimate (numerical validation is described in Appendix~\ref{app:audit-static})
$x_{2,\min}^{(8^+)}\simeq0.340639$ and
$K_{\rm tip}\simeq0.487676$.

\paragraph{Level 9: complete $XP\psi$ and $XXX\psi$ channels.}

Level 9 adds the six ordered $XP\psi$ words and the four ordered $XXX\psi$ words at half-cutoff. All multiplicities in a common irrep are assembled into one joint block, so the new channels are correlated with the earlier Level-$8^+$ moments. The 21 blocks contain 270 projected operator occurrences and 6,994 ordered Gram entries. The new irreps $(3,0,0,1)$ and $(1,1,0,1)$ have complex orders four and eight, respectively. The exact complete-Level-9 reduction leaves 148 free real coordinates after the equality projection; the numerical validation is described in Appendix~\ref{app:audit-static}.

\paragraph{Level $10^+$: Level 10 plus $X\psi^3$.}

The unextended Level-10 construction contains 507,510 original rows, has certified rank 122,501, and leaves 573 free real coordinates. The Level-$10^+$ model keeps the complete Level-10 equality and Gram system and adds the four ordered $X\psi^3$ half-words, their full $SO(9)$ channel decomposition, and all old--new Gram cross entries. The exact representation inventory has 56 projected words, 965 projected operator occurrences, 30 Gram blocks, maximum complex order 98, and 53,885 ordered Gram entries. Relative to Level 10 this is an increment of 196 projected occurrences and 16,968 ordered entries. The largest new joint blocks are the spinor channels $(0,0,0,1)$ and $(1,0,0,1)$, whose complex orders are 80 and 98.

The equality reduction keeps $x_2$ and $x_2^2$ symbolic, so one common affine map applies throughout the radius scan. Table~\ref{tab:static-block-elements-l10plus} in Appendix~\ref{app:audit-static} lists every one-sided word, its $SO(9)$ representation, and its multiplicity in the Level-$10^+$ construction. All cross entries within a common channel enter one joint Gram block. Appendix~\ref{app:audit-static} summarizes the numerical checks.

\paragraph{Relation to other large-$N$ reductions.}
The coordinate-loop formulation of Ref.~\cite{LiuCollective2026} organizes bosonic kinetic identities through loop joining and splitting, with coordinate moments as its independent variables. Its relaxed SDP gives energy lower bounds, while a sequential search approximates planar factorization. A supersymmetric extension could combine this reduction with fusion trees by incorporating the fermion algebra and supercharge Ward identities into the coordinate description.

Allowed-region geometry connects this hierarchy to other bootstrap settings. Ref.~\cite{ChenBPSBootstrap2026} finds broad regions associated with explicit moduli in weak-coupling $\mathcal N=4$ Yang--Mills BPS sectors and motivates an island search for black-hole states. In BFSS, the corresponding questions concern the threshold ground state and its flat-direction tails. Studying how the allowed region changes with truncation and infrared regularization can clarify the role of these tails.

\begin{figure}[htbp]
\centering
 \safeincludegraphics[width=0.98\textwidth]{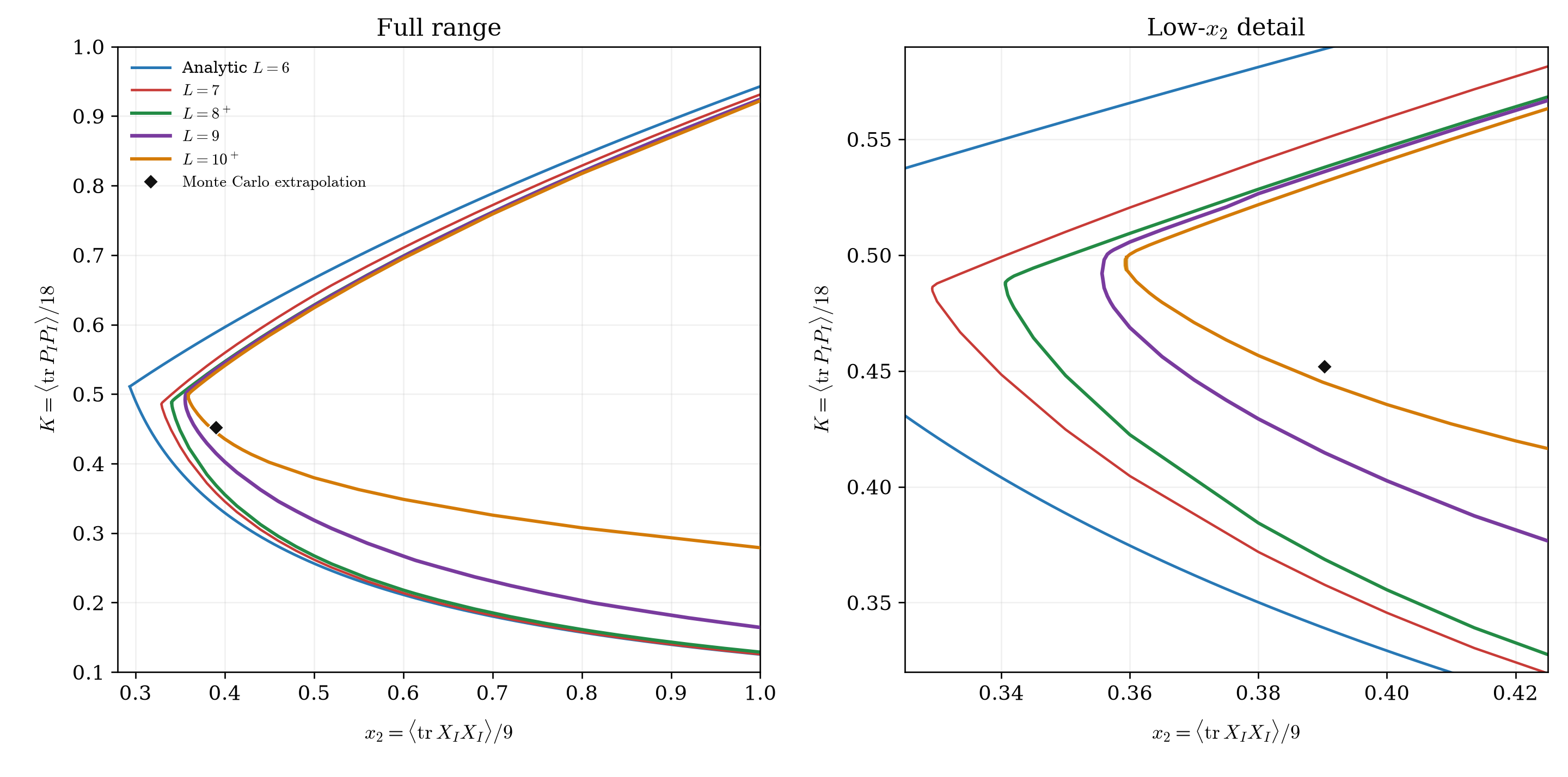}
\caption{Large-$N$ static bootstrap comparison from Level 6 through Level $10^+$. The black diamond denotes the Monte Carlo extrapolation; the right panel enlarges the small-radius region. The truncations and numerical results are described in Appendix~\ref{app:audit-static}.}
\label{fig:l7}
\end{figure}

We also compare the large-$N$ bootstrap bounds with the extrapolation prescribed in Appendix~D of Ref.~\cite{LinZhengBFSS}. In the conventions used here, the radius and commutator observables are related to the bootstrap coordinates by
\begin{equation}
 x_2=\frac{R^2}{9}, \qquad K=\frac{F^2}{36}.
 \label{eq:mc-to-bootstrap-coordinates}
\end{equation}
Here $R^2=\vev{\tr X_I X_I}$ and $F^2=-\vev{\tr[X_I,X_J]^2}$ are summed over spatial indices. Write $N_\tau$ for the Euclidean lattice size. The Appendix-D ansatz extrapolates lattice size and rank simultaneously, with $a,b$ the continuum planar intercepts and the other coefficients parametrizing lattice, rank, and temperature dependence:
\begin{align}
 R^2(N,N_\tau)&=a+\frac{a_N}{N^2}+\frac{a_L}{N_\tau},
 \label{eq:appendix-d-radius-fit}\\
 F^2(N,N_\tau,T)&=b+b_T T^{9/5}+\frac{b_N}{N^2}+\frac{b_L}{N_\tau}.
 \label{eq:appendix-d-force-fit}
\end{align}

The low-temperature lattice study of Ref.~\cite{MCSMC} improves the thermodynamic benchmark. Extracting zero-temperature coordinates $(x_2,K)$ also requires mass, lattice, rank, and temperature extrapolations of the scalar extent. Figure~\ref{fig:l7} uses the specified Appendix-D extrapolation for comparison with the moment bounds.

\subsection{Large-\texorpdfstring{$N$}{N} thermal BFSS energy bounds}
\label{sec:bfss-energy-temperature}

We now use the static thermal bootstrap framework first introduced in Ref.~\cite{thermal-mqm} to bound the energy at finite temperature. The calculation covers $T=0.5,0.6,\ldots,1.0$ in the ungauged large-$N$ BFSS theory. At each temperature we fix the radius expectation value
\begin{equation}
 R^2(T)=\left\langle\tr\sum_{I=1}^9 X_I^2\right\rangle_T,
 \qquad x_2(T)=\frac{R^2(T)}9,
 \label{eq:energy-temperature-radius}
\end{equation}
using a smooth fit to the continuum, large-$N$ Monte Carlo data of Berkowitz, Hanada, Rinaldi, and Vranas~\cite{BerkowitzUngauged}. The energy intervals are evaluated at these fitted radii; Appendix~\ref{app:audit-realtime} specifies the numerical inputs. We optimize the bosonic, fermionic, and total energies separately.

At inverse temperature $\beta$, define
\begin{equation}
 \omega_\beta(A)=\frac{\Tr(e^{-\beta H}A)}{Z_\beta},
 \qquad Z_\beta=\Tr e^{-\beta H}.
 \label{eq:bfssrt-thermal-functional}
\end{equation}
The thermal trace includes every color sector of the ungauged Hilbert space. The Euclidean path-integral description has antiperiodic fermions, matching the thermal ensemble of Ref.~\cite{BerkowitzUngauged}. Set $\hbar=k_B=\lambda_{\rm tH}=1$. Restoring the coupling, the numerical temperature is $T_{\rm phys}/\lambda_{\rm tH}^{1/3}$ and the energy variables are
\begin{align}
 \varepsilon_K&=\frac{\langle H_K\rangle}{N^2\lambda_{\rm tH}^{1/3}},&
 \varepsilon_V&=\frac{\langle H_V\rangle}{N^2\lambda_{\rm tH}^{1/3}},&
 \varepsilon_F&=\frac{\langle H_F\rangle}{N^2\lambda_{\rm tH}^{1/3}},\nonumber\\
 \varepsilon_B&=\varepsilon_K+\varepsilon_V,&
 \varepsilon&=\varepsilon_B+\varepsilon_F.
 \label{eq:energy-temperature-normalization}
\end{align}
Here $H_K,H_V,H_F$ are the kinetic, commutator-potential, and Yukawa parts of the Hamiltonian, summed over all directions. In particular, $\varepsilon_K=9K$ includes all nine bosonic directions. The fermionic contribution can be negative even though the Hamiltonian is nonnegative. In particular, we have the thermal virial relation
\begin{equation}
2\varepsilon_K=4\varepsilon_V+\varepsilon_F.
 \label{eq:energy-temperature-virial}
\end{equation}

The linear identities still include normalization, Hermiticity, graded cyclicity with CCR/CAR corrections, the applicable planar factorization relations, and the generated stationary equations. Stationarity still holds at finite temperature, whereas the zero-energy supersymmetric Ward identities do not. Likewise, the zero-temperature ground-state positivity condition $\langle O^\dagger [H, O]\rangle \ge 0$ is replaced by the energy--entropy-balance (EEB) inequality, which follows from the KMS condition and Hilbert-space positivity (and can equivalently be derived via Jensen's inequality for the spectral measure). The matrix-logarithm approximation of the EEB we apply here has three Gauss--Radau nodes and three successive square-root lifts, denoted $(n_{\rm R},n_{\rm s})=(3,3)$~\cite{matrix-log}. In one source block, suppress the representation label and set $Z_0=B$. Introduce Hermitian $Z_1,Z_2,Z_3$ and $\Theta_1,\Theta_2,\Theta_3$. The EEB lift is
\begin{align}
 &A\succeq0,\qquad B\succeq0,\nonumber\\
 &\begin{pmatrix}Z_{j-1}&Z_j\\Z_j&A\end{pmatrix}\succeq0,
       \qquad j=1,2,3,\nonumber\\
 &\begin{pmatrix}
 Z_3-A-\Theta_a&-\sqrt{u_a}\,\Theta_a\\
 -\sqrt{u_a}\,\Theta_a&A-u_a\Theta_a
 \end{pmatrix}\succeq0,\qquad a=1,2,3,\nonumber\\
 &\sum_{a=1}^3w_a\Theta_a+\frac\beta8 C=0,
 \label{eq:energy-temperature-eeb-lift}
\end{align}
where
\begin{equation}
 (u_1,u_2,u_3)=\left(0,\frac{6-\sqrt6}{10},\frac{6+\sqrt6}{10}\right),
 \qquad
 (w_1,w_2,w_3)=\left(\frac19,\frac{16+\sqrt6}{36},
                         \frac{16-\sqrt6}{36}\right).
 \label{eq:energy-temperature-radau}
\end{equation}
The last equality eliminates $\Theta_3$ linearly. Here $A_{ij}=\langle O_i^\dagger O_j\rangle_\beta$, $B_{ij}=\langle O_jO_i^\dagger\rangle_\beta$, and $C_{ij}=\langle O_i^\dagger[H,O_j]\rangle_\beta$ in each source block. Complex Hermitian cones use the realification in Eq.~\eqref{eq:static-block-realification}. These are finite Gauss--Radau and matrix-square-root outer constraints on the exact EEB inequality~\cite{matrix-log,thermal-mqm}.

A different numerical route is to impose the operator relative-entropy cone directly. Adams~\cite{AdamsConicThermal2026} applies QICS to one- and two-matrix anharmonic oscillators, avoiding the matrix-logarithm approximation and its auxiliary SDP variables. This offers a possible extension of the BFSS thermal optimization. The calculations reported here use the Gauss--Radau lift in Eq.~\eqref{eq:energy-temperature-eeb-lift}.

The coordinate $y_{\mathbf1}$ is the expectation of the identity. Order the eight cones in Eq.~\eqref{eq:energy-temperature-eeb-lift} as $A,B$, the three square-root cones, and the three Radau cones, and denote them by $\mathcal K_{R,j}$. Writing $\mathcal L_T$ for the linear identities, the actual optimization is
\begin{equation}
 \begin{aligned}
 &\underset{y,\{Z,\Theta\}}{\operatorname{min/max}}\quad
       \mathcal O(y),\qquad
       \mathcal O\in\{\varepsilon_B,\varepsilon_F,\varepsilon\},\\
 &\mathcal L_T(y)=0,\qquad y_{\mathbf1}=1,\qquad
       x_2=x_{2,\rm fit}(T),\\
 &M_R(y)\succeq0,\qquad A_R=A_R^\dagger,\quad
       B_R=B_R^\dagger,\quad C_R=C_R^\dagger,\\
 &\mathcal K_{R,j}(y,Z,\Theta)\succeq0\quad(j=1,\ldots,8),\qquad
       \sum_aw_a\Theta_{R,a}+\frac\beta8C_R(y)=0,\\
 &\varepsilon(y)\geq0.
 \end{aligned}
 \label{eq:energy-temperature-complete-sdp}
\end{equation}

We label the three energy--entropy-balance (EEB) source truncations Level 7, Level 8 and Level 10. Their source operators obey $\ell(O)\leq7/2$, $4$, and $5$, respectively. The Level-7 and Level-8 source families use the Level-8 static Gram basis, while the Level-10 family uses the Level-10 static basis. Since $[H,O]$ raises the weighted level by one, $C_{ij}=\langle O_i^\dagger[H,O_j]\rangle$ can contain higher-level words and we still need to eliminate them through linear combination. 

\begin{table}[htbp]
 \centering\small
 \caption{Thermal energy model sizes at fixed $T$ and $x_2$. All use $(n_{\rm R},n_{\rm s})=(3,3)$. The variable counts include auxiliary planar-product coordinates beyond those involving $x_2$; the equality rank also includes the retained null-direction relations.}
 \label{tab:energy-temperature-model-size}
 \begin{tabular}{@{}lrrr@{}}
 \toprule
 Quantity & Level 7 & Level 8 & Level 10\\
 \midrule
 All variables & 6,869 & 31,609 & 344,516\\
 Constraint rank & 4,870 & 21,545 & 144,915\\
 Free variables & 1,999 & 10,064 & 199,601\\
 EEB source operators & 51 & 139 & 769\\
 EEB $SO(9)$ sectors & 12 & 17 & 28\\
 Maximum real PSD block rank & 44 & 84 & 308\\
 \bottomrule
 \end{tabular}
\end{table}

\begin{figure}[htbp]
 \centering
 \safeincludegraphics[width=\textwidth]{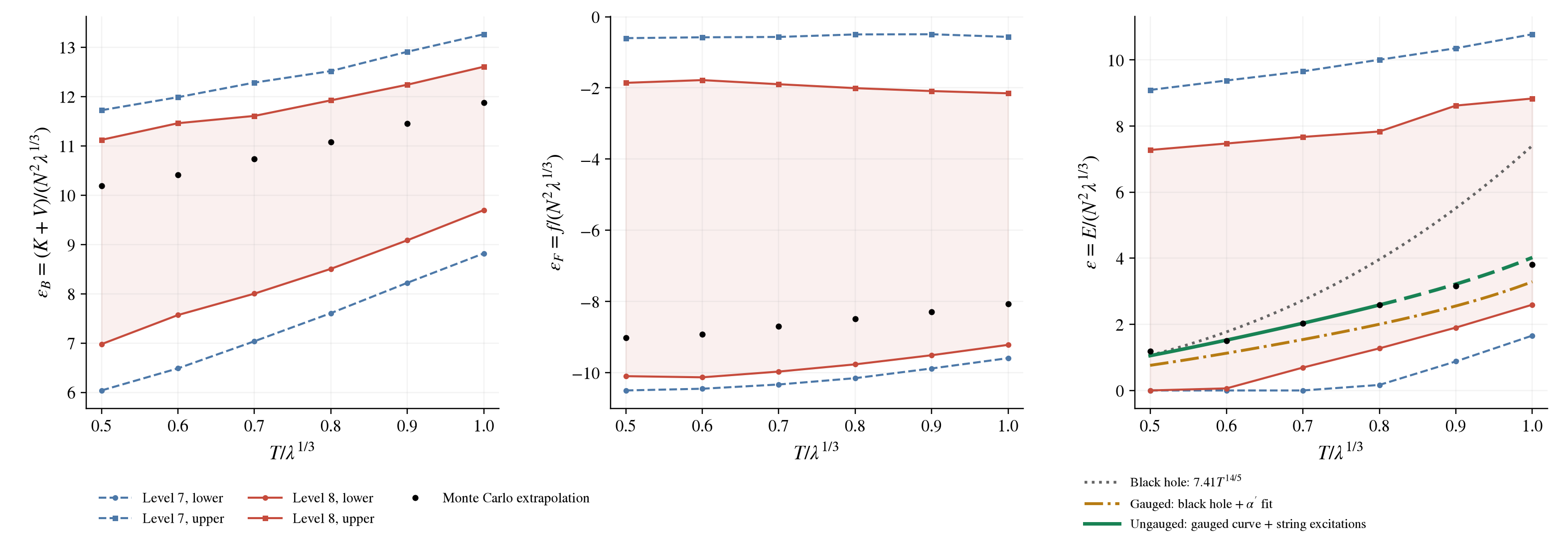}
 \caption{Ungauged large-$N$ thermal energy intervals at the fitted radii. Numerical validation is discussed in Appendix~\ref{app:audit-thermal-energy}. The panels show $\varepsilon_B$, $\varepsilon_F$, and $\varepsilon$. Blue dashed curves show Level 7; red solid curves show Level 8, with the Level-8 lower-to-upper interval shaded. Black points are the large-$N$, continuum Monte Carlo values of Ref.~\cite{BerkowitzUngauged}. In the total-energy panel, the grey dotted curve is $7.41T^{14/5}$, the gold dash-dotted curve includes the gauged $\alpha'$ corrections in Eq.~\eqref{eq:energy-temperature-alpha-prime}, and the green curve also includes non-singlet string excitations, Eq.~\eqref{eq:energy-temperature-ungauged-curve}. Its dashed portion at $T>0.8$ extends beyond the temperature range used to fit the excitation gap. }
 \label{fig:energy-temperature-bounds}
\end{figure}

Apart from kinematical and dynamical constraints, there are other directions removed. If $M\succeq0$ and the existing equations imply $v^\dagger Mv=0$, then $Mv=0$; its components supply linear equations. We use these implied equations to expose the known singular directions of the EEB cones. For comparison, the literature gives the total energy directly. To compare the separate contributions, define its dimensionless commutator observable $F^2$ so that $\varepsilon_V=F^2/4$. Combining the total energy with Eq.~\eqref{eq:energy-temperature-virial} gives
\begin{equation}
 \varepsilon_B^{\rm MC}=\frac{\varepsilon^{\rm MC}}3+
                              \frac{(F^2)^{\rm MC}}2,
 \qquad
 \varepsilon_F^{\rm MC}=\frac{2\varepsilon^{\rm MC}}3-
                              \frac{(F^2)^{\rm MC}}2.
 \label{eq:energy-temperature-mc-decomposition}
\end{equation}
The central Monte Carlo values are taken from Tables~1 and 2 of Ref.~\cite{BerkowitzUngauged}; the separate bosonic and fermionic energies are derived using the thermal virial relation. For example, at $T=0.5$ they give approximately $(\varepsilon_B,\varepsilon_F,\varepsilon)=(10.1933,-9.0133,1.18)$. Figure~\ref{fig:energy-temperature-bounds} shows these derived central points. Their joint uncertainty depends on the covariance of energy and $F^2$, which is unavailable in the reference.

Table~\ref{tab:energy-temperature-model-size} compares the completed Level-7/8 model sizes with the assembled Level-10 conditional family. The latter has passed the original-equality and projected-coefficient checks, but its final coefficient-rank check, physical-parameter-domain coverage, and SDPB solve remain pending. The energy intervals reported below refer to Levels 7 and 8. At low temperature the bosonic and fermionic contributions nearly cancel. Their interval widths can therefore be modest relative to each separate contribution but large relative to the remaining total energy. Joint optimization of the total energy reflects correlations between the two sectors. The total-energy lower endpoint reaches the positivity floor $\varepsilon=0$ at $T=0.5,0.6,0.7$ for Level 7, and at $T=0.5$ for Level 8. At $T=0.6$, the Level-8 lower endpoint is $0.06246363$. The energy-specific primal--dual audits are given in Appendix~\ref{app:audit-thermal-energy}.

\paragraph{Comparison with supergravity and non-singlet excitations.}
The black-D0-brane equation of state describes the gauge-singlet thermal sector, while the present EEB scan uses the ungauged thermal trace. Decomposing the kinematical Hilbert space as $\mathcal H_{\rm kin}=\bigoplus_R V_R\otimes\mathcal M_R$ and writing $Z_R=\Tr_{\mathcal M_R}e^{-\beta H_R}$ gives
\begin{equation}
 Z_{\rm gauged}=Z_{\mathbf1},\qquad
 Z_{\rm ungauged}=\sum_R\dim(V_R)Z_R.
 \label{eq:energy-temperature-gauge-projection}
\end{equation}
In units of $\lambda_{\rm tH}^{1/3}$, type-IIA supergravity predicts~\cite{IMSY,BerkowitzEtAl}
\begin{equation}
 \varepsilon_{\rm gauged}\simeq7.41T^{14/5},\qquad
 N^{-10/21}\ll T\ll1.
 \label{eq:energy-temperature-supergravity-window}
\end{equation}
The gold curve in Fig.~\ref{fig:energy-temperature-bounds} includes the leading string-length corrections,
\begin{equation}
 \varepsilon_{\rm gauged}^{(\alpha')}(T)
 =7.41T^{14/5}+a_1T^{23/5}+a_2T^{29/5},\qquad
 a_1=-9.90,\quad a_2=5.78.
 \label{eq:energy-temperature-alpha-prime}
\end{equation}
The coefficients are the zero-deformation Monte Carlo fits $a_1=-9.90\pm0.31$ and $a_2=5.78\pm0.38$ of Ref.~\cite{MCSMC}. 

Maldacena and Milekhin~\cite{MaldacenaMilekhin} associate the additional non-singlet sectors with open-string excitations near the boundary. An adjoint gap $\Delta_{\rm adj}=c_{\rm adj}\lambda_{\rm tH}^{1/3}$ with multiplicity $d_{\rm adj}$ gives the leading low-temperature correction
\begin{align}
 \varphi_{\rm ungauged}-\varphi_{\rm gauged}
 &\simeq-d_{\rm adj}T e^{-c_{\rm adj}/T},\nonumber\\
 \varepsilon_{\rm ungauged}-\varepsilon_{\rm gauged}
 &\simeq d_{\rm adj}c_{\rm adj}e^{-c_{\rm adj}/T},
 \label{eq:energy-temperature-nonsinglet-correction}
\end{align}
where $\varphi=\mathcal F_{\rm th}/(N^2\lambda_{\rm tH}^{1/3})$. Using the fit $d_{\rm adj}=2$, $c_{\rm adj}=0.92\pm0.11$ over $0.45\leq T\leq0.8$~\cite{BerkowitzUngauged}, the green comparison curve is
\begin{equation}
 \varepsilon_{\rm ungauged}^{\rm pred}(T)
 =7.41T^{14/5}-9.90T^{23/5}+5.78T^{29/5}
       +1.84e^{-0.92/T}.
 \label{eq:energy-temperature-ungauged-curve}
\end{equation}
Its dashed portion extends the fit to $T>0.8$. At $T=0.5$, the MC energies are $1.18(10)$ in the ungauged theory and $0.755(15)$ in the gauged theory~\cite{BerkowitzUngauged}. This splitting is smaller than the present Level-8 interval width and provides a useful scale for strengthening the thermal constraints.

\section{Large-\texorpdfstring{$N$}{N} BFSS real-time bootstrap}
\label{sec:bfss-thermal-realtime}

We first formulate the complex-time correlator SDP in Sec.~\ref{sec:bfssrt-framework} and apply its real-time boundary specialization to thermal large-$N$ BFSS. The completed thermal scan lies on the real-time boundary of the KMS strip; the complex-time formulation also describes its extension into the strip. Section~\ref{sec:bfss-quench-equal-time} then studies a canonical-squeeze preparation and its nonstationary equal-time evolution, with EEB constraining the thermal reference state.

\subsection{Thermal time-bootstrap framework}
\label{sec:bfssrt-framework}

\paragraph{State, target, and operator truncation.}
We use the thermal functional in Eq.~\eqref{eq:bfssrt-thermal-functional}, with the trace taken over the ungauged kinematical Hilbert space. In this subsection $\langle\tr A\rangle_\beta$ includes both the thermal Hilbert-space trace and the normalized color trace. The Wightman function per direction is
\begin{equation}
 G_I(t)=\left\langle\tr X_I(t)X_I(0)\right\rangle_\beta,
 \qquad X_I(t)=e^{\ii Ht}X_Ie^{-\ii Ht},\qquad I=1,\ldots,9,
 \label{eq:bfssrt-target}
\end{equation}
and $SO(9)$ invariance gives
\begin{equation}
 G_\Sigma(t):=\sum_{I=1}^{9}G_I(t)=9G_I(t).
 \label{eq:bfssrt-so9-sum}
\end{equation}
The static coordinates, momentum convention, and field weights are those of Eqs.~\eqref{eq:Ptilde}--\eqref{eq:moments}; expectation values are now thermal. The one-sided Gram cutoff is defined in Sec.~\ref{large N static}. 

\paragraph{Joint static thermal constraints.}
The static equations impose normalization, Hermiticity, graded cyclicity with CCR/CAR contact terms, applicable planar relations, and stationarity. For every representation there is
\begin{equation}
 M^{(R)}(m)=\left(\left\langle\tr
 (O_i^{(R)})^\dagger O_j^{(R)}\right\rangle_\beta\right)_{ij}\succeqzero.
 \label{eq:bfssrt-static-psd}
\end{equation}
The ungauged thermal ensemble uses the kinematical Hilbert-space trace. Its constraints are the canonical algebra, thermal stationarity, KMS relations, and positivity, with the ground-state supercharge and zero-energy equations reserved for the static supersymmetric problem.

\begin{figure}[tbp]
\centering
\begin{tikzpicture}[x=1cm,y=1cm,>=Latex,font=\small]
 \fill[blue!4] (0,0) rectangle (7,-3.6);
 \draw[gray!45,dashed] (0,-3.6)--(7,-3.6);
 \draw[gray!65,->] (0,0)--(7.2,0);
 \node[above] at (6.7,.12) {$\Ree z=t$};
 \draw[gray!65,->] (0,.4)--(0,-4.05) node[below,text=gray!80!black] {$\tau=-\Imm z$};
 \draw[green!45!black,very thick,->] (.08,0)--(5.75,0);
 \node[green!35!black,above] at (3.15,.10) {computed BFSS branch: $\tau_\star=0$};
 \draw[blue!70!black,very thick,->] (0,-.08)--(0,-1.7);
 \draw[blue!70!black,very thick,->] (0,-1.9)--(0,-3.53);
 \node[blue!70!black,left,align=right] at (-.10,-.82) {$I_{\rm L}$\\$E(v)\succeq0$};
 \node[blue!70!black,left,align=right] at (-.10,-2.73) {$I_{\rm U}$\\$E(v)\succeq0$};
 \draw[orange!80!black,very thick,->] (.08,-1.8)--(5.8,-1.8);
 \fill[blue!70!black] (0,0) circle (2pt);
 \fill[orange!80!black] (0,-1.8) circle (2.5pt);
 \fill[blue!70!black] (0,-3.6) circle (2pt);
 \fill[orange!80!black] (5.8,-1.8) circle (2.7pt);
 \node[above right] at (.1,-1.74) {$\mathsf G(0,\tau_\star)=E(\tau_\star)$};
 \node[orange!80!black,below,align=center] at (3.8,-1.95)
    {$I_{\rm R}:\ \Gamma_{\tau_\star}(u)\succeq0$\\projected real-time evolution};
 \node[above,align=center] at (5.8,-1.63) {$z_\star=t_\star-\ii\tau_\star$};
 \node[above right] at (.12,-3.48) {$E(\beta)=\mathcal K(E(0))$};
 \node[below right] at (.12,-.12) {$E(0)=M(m)$};
 \node[gray!70!black] at (4.7,-3.35) {$0\leq\tau\leq\beta$};
 \node[draw=gray!60,rounded corners=2pt,fill=white,text width=4.2cm,
       align=center,minimum height=.85cm] (input) at (10.45,-.05)
       {static moments $m$\\Gram positivity $+$ EEB};
 \node[draw=gray!60,rounded corners=2pt,fill=white,text width=4.2cm,
       align=center,minimum height=.85cm] (joint) at (10.45,-1.35)
       {joint contour constraints\\EOM $+$ PSD $+$ KMS};
 \node[draw=gray!60,rounded corners=2pt,fill=white,text width=4.2cm,
       align=center,minimum height=.85cm] (dual) at (10.45,-2.65)
       {finite dual ansatz\\PSD on each full interval};
 \node[draw=gray!60,rounded corners=2pt,fill=white,text width=4.2cm,
       align=center,minimum height=.7cm] (bounds) at (10.45,-3.85)
       {bounds on $\Ree G(z_\star),\Imm G(z_\star)$};
 \draw[->,gray!70] (input)--(joint);
 \draw[->,gray!70] (joint)--(dual);
 \draw[->,gray!70] (dual)--(bounds);
\end{tikzpicture}
\caption{Complex-time correlator bootstrap. Left: the positive Euclidean trajectory over the full KMS interval is split at $\tau_\star$, where the real-time Gram branch attaches. The requested correlator is an off-diagonal entry at the terminal point. Right: static and contour variables are constrained jointly, then bounded by a finite dual certificate. For the completed BFSS boundary calculation (green), $\tau_\star=0$ and static EEB replaces the explicit Euclidean trajectory and KMS endpoint rows. The orange contour sketches the extension to interior complex times.}
\label{fig:bfssrt-complex-framework}
\end{figure}
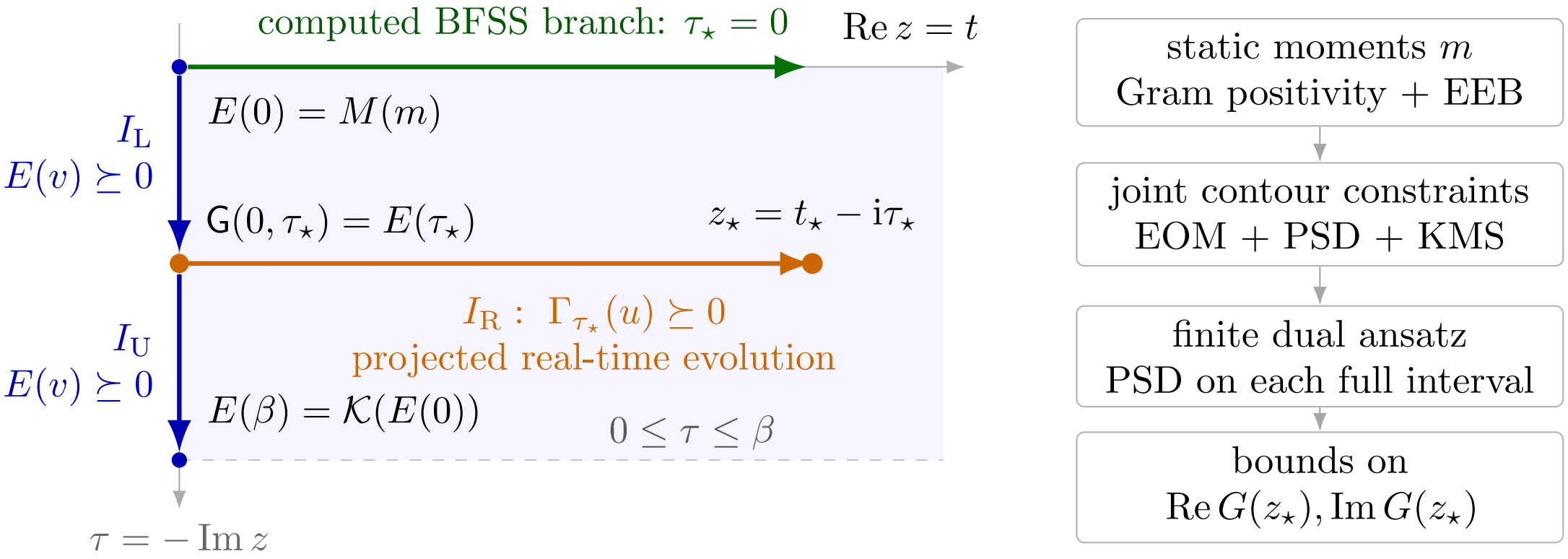

Let $E(v)$ be the positive Euclidean Gram kernel defined in Eq.~\eqref{eq:bfssrt-cross-kernel}, with $E(0)$ the static Gram matrix. For an adjoint-closed basis write $O_j^\dagger=\sum_iO_i(\mathsf U_\dagger)_{ij}$. Ordinary thermal trace cyclicity gives the KMS endpoint map~\cite{Kubo,MartinSchwinger}
\begin{equation}
 E(\beta)=\mathcal K(E(0)),\qquad
 \mathcal K(Z)=\mathsf U_\dagger^{\mathsf T}Z^{\mathsf T}\overline{\mathsf U_\dagger}.
 \label{eq:bfssrt-kms-map}
\end{equation}
In the real symmetric Euclidean convention this reduces to $\mathsf U_\dagger^{\mathsf T}E(0)\mathsf U_\dagger$. The full complex-time problem uses an unknown positive Euclidean trajectory over $[0,\beta]$, its projected evolution, this KMS map, and the attachment in Eq.~\eqref{eq:bfssrt-complex-attachment}. In contrast, here our thermal information enters through the EEB construction of Sec.~\ref{sec:bfss-energy-temperature}, with the same source matrices $A,B,C$. The real-time runs use a two-node Gauss--Radau outer relaxation with one square-root lifting step. This lower-cost EEB outer relaxation, $(n_{\rm R},n_{\rm s})=(2,1)$, acts on the shared zero-time moments; its smaller lift is chosen for the larger time-dependent problem. Figure~\ref{fig:bfssrt-complex-framework} displays both the general extension and that boundary specialization.

\paragraph{Complex-time multi-point positivity.}
Let $\mathbf O$ be an operator vector in one channel. For $0\leq v\leq\beta$, define a weighted Hilbert--Schmidt operator and its kernel by
\begin{equation}
 \begin{aligned}
 \mathcal B_i(u,v)&=e^{-vH/2}O_i(u)e^{-(\beta-v)H/2},\\
 \mathsf G_{ij}(u,v)&=\frac1{NZ_\beta}\Tr_{\mathcal H,\mathrm{col}}
       \left[\mathcal B_i(u,v)^\dagger\mathcal B_j(0,v)\right],\\
 E(v)&=\mathsf G(0,v),\qquad E(0)=M(m).
 \end{aligned}
 \label{eq:bfssrt-cross-kernel}
\end{equation}
Here $\Tr_{\mathcal H,\mathrm{col}}$ traces over the Hilbert space and color indices. Equivalently, the numerator for $\mathsf G_{ij}$ is
$\Tr_{\mathcal H,\mathrm{col}}[e^{-(\beta-v)H}O_i^\dagger(u)e^{-vH}O_j]$.
For a Hermitian $X_I$ insertion, the desired entry is
\begin{equation}
 \mathsf G_{XX}(t,\tau)=G_I(t-\ii\tau)
 =\left\langle\tr X_I(t-\ii\tau)X_I(0)\right\rangle_\beta,
 \qquad 0\leq\tau\leq\beta.
 \label{eq:bfssrt-complex-target}
\end{equation}
The adjoint in Eq.~\eqref{eq:bfssrt-cross-kernel} is taken before analytic continuation; $(O_i(z))^\dagger$ would involve the conjugate time and is a different expression.

Since $E(v)$ is a Gram matrix, $E(v)\succeq0$. On the real-time boundary, stationarity makes both one-time diagonal blocks equal to $M(m)$, and positivity gives
\begin{equation}
 \Gamma_0(u)=\begin{pmatrix}M(m)&\mathsf G(u,0)\\\mathsf G(u,0)^\dagger&M(m)\end{pmatrix}\succeq0.
 \label{eq:bfssrt-two-time-gram}
\end{equation}
More generally, for a target $z_\star=t_\star-\ii\tau_\star$ inside the strip, apply the same Gram argument to $\{\mathcal B_i(u,\tau_\star),\mathcal B_j(0,\tau_\star)\}$:
\begin{equation}
 \Gamma_{\tau_\star}(u)=
 \begin{pmatrix}
 E(\tau_\star)&\mathsf G(u,\tau_\star)\\
 \mathsf G(u,\tau_\star)^\dagger&E(\tau_\star)
 \end{pmatrix}\succeq0,\qquad 0\leq u\leq t_\star\,.
 \label{eq:bfssrt-complex-attachment}
\end{equation}
At zero real-time separation the attachment is
\begin{equation}
 \mathsf G(0,\tau_\star)=E(\tau_\star),\qquad
 \Gamma_{\tau_\star}(0)=\mathcal J(E(\tau_\star)),\qquad
 \mathcal J(E):=\begin{pmatrix}E&E\\E&E\end{pmatrix} .
 \label{eq:bfssrt-attachment-map}
\end{equation}
These Gram constraints hold throughout each time interval. For a finite thermal trace, they follow directly from the Hilbert--Schmidt representation; with an infrared regulator, the same construction applies to the regulated functional.

\paragraph{Time evolution.}
We first compute the Hamiltonian commutator in an ambient operator basis:
\begin{equation}
 [H,O_j]=\sum_kO_kD_{kj}.
 \label{eq:bfssrt-generator}
\end{equation}
Before truncation, stationarity and Heisenberg evolution imply
\begin{equation}
 \partial_vE=-D^\dagger E=-ED,\qquad
 \partial_u\mathsf G=-\ii D^\dagger\mathsf G=-\ii\mathsf G D.
 \label{eq:bfssrt-ambient-eom}
\end{equation}
Projection retains the linear combinations that close on the chosen entries. A projected pair $(C_q,D_q)$ consists of fixed coefficient matrices specifying one such scalar differential identity; $q$ labels the independent differential equations. The matrix $D$ in Eq.~\eqref{eq:bfssrt-generator} acts on operators; $D_q$ acts on matrix entries. 

For example, in the real Euclidean convention, pad an active symmetric coefficient matrix $S$ into the ambient space and allow an antisymmetric stationarity coefficient $W=-W^{\mathsf T}$. The source combinations are assembled from their complete ambient Hamiltonian images. Define
\begin{equation}
 \begin{aligned}
 \mathcal F(S,W)&=DS+SD^{\mathsf T}+WD^{\mathsf T}-DW,\\
 \Pi_\perp\mathcal F(S_q,W_q)&=0,\qquad
 C_q^{\rm E}=S_q|_{\rm act},\qquad
 D_q^{\rm E}=-\frac12\mathcal F(S_q,W_q)|_{\rm act}.
 \end{aligned}
 \label{eq:bfssrt-CD-euclidean}
\end{equation}
Here $\Pi_\perp$ extracts all entries outside the active block. A null-space calculation finds the admissible $(S_q,W_q)$; the resulting equation is $C_q^{\rm E}:\partial_vE=D_q^{\rm E}:E$. The term containing $W$ adds a stationary identity, allowing higher-level coefficients to cancel before projection. The projection condition cancels the coefficients outside the active space. Independent stationary coefficient matrices supported on the active block supply the accompanying algebraic rows.

For the implemented real branch, the pairs can be written explicitly. If $e_{ij}$ is the elementary $n\times n$ matrix and $\eta\in\{1,-\ii\}$ selects a real or imaginary part, define the Hermitian extractor
\begin{equation}
 \mathcal X_\eta(Z)=\frac12
 \begin{pmatrix}0&\overline{\eta Z}\\(\eta Z)^{\mathsf T}&0\end{pmatrix},\qquad
 \mathcal X_\eta(Z):\Gamma=
 \Ree\!\left(\eta\sum_{ij}Z_{ij}\mathsf G_{ij}\right),
 \label{eq:bfssrt-entry-extractor}
\end{equation}
where $U:V=\Ree\Tr(U^\dagger V)$ throughout the projected equations. A cutoff-safe source $i$ gives
\begin{equation}
 \begin{gathered}
 \mathbb C_q=\mathcal X_\eta(e_{ij}),\qquad
 \mathbb D_q=\mathcal X_\eta(Z_q^{\rm left}),\qquad
 (Z_q^{\rm left})_{kj}=-\ii\overline{D_{ki}},\\
 \frac{\dd}{\dd u}\bigl(\mathbb C_q:\Gamma_{\tau_\star}(u)\bigr)
       =\mathbb D_q:\Gamma_{\tau_\star}(u).
 \end{gathered}
 \label{eq:bfssrt-weak-eom}
\end{equation}
Unspecified entries of $Z_q^{\rm left}$ vanish. The right-source equation instead has $(Z_q^{\rm right})_{ik}=-\ii D_{kj}$. Linear combinations can produce further closed rows as in Eq.~\eqref{eq:bfssrt-CD-euclidean}. CCR/CAR reduce the words within each equal-time insertion, while the two-time Gram matrix relates the separate insertions. After realification these are real linear constraints on a Hermitian positive trajectory. As a low-level check, $[H,X_I]=-\ii P_I$ gives $\dot G_I(t)=\langle\tr P_I(t)X_I(0)\rangle_\beta$ with the sign convention of Eq.~\eqref{eq:bfssrt-target}.

\paragraph{Continuous primal and finite dual.}
Let $\mathfrak S_L(\beta,x_2)$ be the joint feasible set of normalized static moments and EEB auxiliary matrices satisfying the canonical, cyclicity, Hermiticity, stationary, Gram, and EEB constraints of this section at the prescribed radius. Set $\mathcal T_\phi[\mathsf G]=\Ree[e^{-\ii\phi}\mathsf G_{XX}(t_\star,\tau_\star)]$. For each fixed target and sign $\epsilon_{\rm opt}=\pm1$, optimize
\begin{equation}
 \begin{aligned}
 p_{\phi,\epsilon_{\rm opt}}(t_\star,\tau_\star)
 =\inf_{m,\zeta,E,\mathsf G,\Gamma}\quad
 &\epsilon_{\rm opt}\,\Ree\!\left[e^{-\ii\phi}\mathsf G_{XX}(t_\star,\tau_\star)\right]\\
 \text{subject to}\quad
 &(m,\zeta)\in\mathfrak S_L(\beta,x_2),\qquad E(0)=M(m),\\
 &E(v)\succeq0,\quad A_a^{\rm E}:E(v)=0,\quad
 C_q^{\rm E}:\partial_vE=D_q^{\rm E}:E,\\
 &E(\beta)=\mathcal K(E(0)),\\
 &\Gamma_{\tau_\star}(u)\succeq0,\quad
 A_a^{\rm R}:\Gamma_{\tau_\star}(u)=a_a(E(\tau_\star)),\\
 &\mathbb C_q:\partial_u\Gamma_{\tau_\star}
       =\mathbb D_q:\Gamma_{\tau_\star},\qquad
 \Gamma_{\tau_\star}(0)=\mathcal J(E(\tau_\star)).
 \end{aligned}
 \label{eq:bfssrt-joint-primal}
\end{equation}
Here $\zeta$ collects the EEB auxiliaries. The algebraic rows include the fixed diagonal blocks in Eq.~\eqref{eq:bfssrt-complex-attachment}; their right-hand sides $a_a$ are affine in the shared static and attachment data. Euclidean constraints hold for all $v\in[0,\beta]$, and real-branch constraints for all $u\in[0,t_\star]$. At $\tau_\star=0$, remove the Euclidean rows and use $E(0)=M(m)$ directly; this is the EEB-based program used for the BFSS results. Taking $\phi=0,\pi/2$ and both signs gives four endpoint problems. 

Even with finitely many operators the primal contains unknown functions of time. We make the computation finite on the dual side, following the time-evolution and Euclidean correlator frameworks~\cite{LMN,Euclidean2pt}: multiply the projected rows by time-dependent functions, integrate derivative terms by parts, and choose a finite polynomial ansatz for those functions. A PSD polynomial certificate controls the whole interval. This avoids finite differences, interpolation of a sampled PSD trajectory, and analytic continuation of fitted Euclidean data. The separate operator-level and polynomial-degree truncations are specified below; Appendix~\ref{app:quartic-complex-time} illustrates the complex-time construction in quartic MQM.

\paragraph{Dual certificate and its multipliers.}
We derive the certificate for the implemented real-time boundary problem, $\tau_\star=0$, by introducing a multiplier for each constraint family and then integrating the derivative terms by parts, as in Ref.~\cite[Sec.~2.2 and Appendix~A.5]{Euclidean2pt}. We keep the physical time $u\in[0,t_\star]$ and the projected matrices $A_a^{\rm R},\mathbb C_q,\mathbb D_q$ of Eqs.~\eqref{eq:bfssrt-weak-eom} and \eqref{eq:bfssrt-joint-primal}. In particular, $\mathbb D_q$ already contains the Lorentzian factor $-\ii$.

Retain $m$ for the physical static moments and $\zeta$ for the EEB auxiliaries. Collect them into the real coordinate vector $y=(m,\zeta)$ and write the affine static constraints of the implemented SDP as
\begin{equation}
 A_Ly=b_L,\qquad P_j(y)\succeq0.
 \label{eq:bfssrt-dual-static-data}
\end{equation}
Here $A_L,b_L$ specify the static equalities, and $P_j$ are the static Gram and EEB pencils. The attachment is $\Gamma_0(0)=\mathcal J(M(m))$, while the algebraic rows on the real branch have right-hand sides $a_a(M(m))$. Thus the static moments remain optimization variables, shared by all dynamic blocks.

First specify the terminal observable and its PSD constraint. Let $v_X$ be the fixed column selecting the per-direction $X_I$ insertion in its source block, with the normalization included. For a cached vector block contracted over all nine directions, this column is $v_X=e_X/3$, where $e_X$ is the unit column for its $X$ row. Define
\begin{equation}
 \begin{gathered}
 J_X=\begin{pmatrix}v_X^\dagger&0\\0&v_X^\dagger\end{pmatrix},\qquad
 \Gamma_X(u):=J_X\Gamma_0(u)J_X^\dagger
 =\begin{pmatrix}x_2&G_I(u)\\\overline{G_I(u)}&x_2\end{pmatrix}\succeq0,\\
 |G_I(u)|\leq x_2.
 \end{gathered}
 \label{eq:bfssrt-cauchy}
\end{equation}
Using the extractor in Eq.~\eqref{eq:bfssrt-entry-extractor}, set
\begin{equation}
 \widehat O_{\phi,\epsilon_{\rm opt}}
 :=\epsilon_{\rm opt}\mathcal X_{e^{-\ii\phi}}(v_Xv_X^\dagger),\qquad
 \widehat O_{\phi,\epsilon_{\rm opt}}:\Gamma_0(t_\star)
 =\epsilon_{\rm opt}\mathcal T_\phi[\mathsf G].
 \label{eq:bfssrt-dual-target}
\end{equation}
The target choices are $\phi=0,\pi/2$ and $\epsilon_{\rm opt}=\pm1$, as in Eq.~\eqref{eq:bfssrt-joint-primal}.

Introduce real scalar functions $\lambda_A^{(a)}(u)$ for the algebraic rows and continuously differentiable real scalar functions $\lambda_D^{(q)}(u)$ for the projected differential rows. Define the Hermitian matrix
\begin{equation}
 \lambda_D(u):=\sum_q\lambda_D^{(q)}(u)\mathbb C_q.
 \label{eq:bfssrt-dual-derivative-multiplier}
\end{equation}
The constant real vector $\lambda_B$ multiplies $A_Ly-b_L$. Introduce Hermitian PSD multipliers $\Lambda_\Gamma(u)$ for $\Gamma_0(u)\succeq0$, $Y_j$ for $P_j(y)\succeq0$, and the $2\times2$ matrix $Z$ for the terminal minor $\Gamma_X(t_\star)\succeq0$. The real number $b_{\rm dual}$ will be the lower bound on the signed target. With the pairing $U:V=\Ree\Tr(U^\dagger V)$ defined above, the corresponding action is
\begin{equation}
 \begin{aligned}
 \mathcal I={}&\widehat O_{\phi,\epsilon_{\rm opt}}:\Gamma_0(t_\star)
       +\lambda_B^{\mathsf T}(A_Ly-b_L)
       -\sum_jY_j:P_j(y)-Z:\Gamma_X(t_\star)\\
 &+\int_0^{t_\star}\!\Big\{
       \sum_a\lambda_A^{(a)}(u)
          [A_a^{\rm R}:\Gamma_0(u)-a_a(M(m))]\\
 &\hspace{3.5em}+\sum_q\lambda_D^{(q)}(u)
          [\mathbb D_q:\Gamma_0(u)-\mathbb C_q:\partial_u\Gamma_0(u)]
          -\Lambda_\Gamma(u):\Gamma_0(u)\Big\}\,\dd u.
 \end{aligned}
 \label{eq:bfssrt-dual-action}
\end{equation}
On a primal-feasible assignment the equality terms vanish, and every subtracted PSD pairing is nonnegative, so $\mathcal I\leq\epsilon_{\rm opt}\mathcal T_\phi[\mathsf G]$. Representation-block sums are implicit.

Integrating the $\partial_u\Gamma_0$ term by parts gives the boundary contribution $\lambda_D(0):\Gamma_0(0)-\lambda_D(t_\star):\Gamma_0(t_\star)$. Cancellation of the interior coefficient of $\Gamma_0(u)$ requires
\begin{equation}
 \Lambda_\Gamma(u)=
 \sum_a\lambda_A^{(a)}(u)A_a^{\rm R}
 +\sum_q\lambda_D^{(q)}(u)\mathbb D_q
 +\partial_u\lambda_D(u)\succeq0.
 \label{eq:bfssrt-dual-polynomial}
\end{equation}
The terminal coefficient must satisfy
\begin{equation}
 \widehat O_{\phi,\epsilon_{\rm opt}}-\lambda_D(t_\star)
       =J_X^\dagger ZJ_X,\qquad Z\succeq0.
 \label{eq:bfssrt-cho-terminal}
\end{equation}
The remaining zero-time and static terms are set equal to $b_{\rm dual}$ by the affine identity
\begin{equation}
 \begin{aligned}
 &\lambda_D(0):\mathcal J(M(m))
 -\int_0^{t_\star}\!\sum_a\lambda_A^{(a)}(u)a_a(M(m))\,\dd u-b_{\rm dual}\\
 &\hspace{2em}=\lambda_B^{\mathsf T}(b_L-A_Ly)
                   +\sum_jY_j:P_j(y),\qquad Y_j\succeq0.
 \end{aligned}
 \label{eq:bfssrt-cho-static}
\end{equation}
This is coefficient matching in all components of $y$: both the constant and every coordinate coefficient must agree. It is not an evaluation at one chosen static witness. If the static equalities have already been eliminated, matching is performed in the remaining affine coordinates and $\lambda_B$ can be reconstructed for the original-coordinate audit.

On the primal feasible set, these conditions give
\begin{equation}
 \epsilon_{\rm opt}\mathcal T_\phi[\mathsf G]-b_{\rm dual}
 ={}\int_0^{t_\star}\Lambda_\Gamma(u):\Gamma_0(u)\,\dd u
       +Z:\Gamma_X(t_\star)
    +\sum_jY_j:P_j(y)\ \geq0.
 \label{eq:bfssrt-cho-certificate}
\end{equation}
Maximizing $b_{\rm dual}$ for the two signs therefore yields $b_{{\rm dual},+}\leq\mathcal T_\phi[\mathsf G]\leq-b_{{\rm dual},-}$.

To obtain the finite SDP used in the numerical runs, introduce $s=u/t_\star\in[0,1]$ and expand the scalar multipliers as
\begin{equation}
 \lambda_A^{(a)}(u)=\sum_{r=0}^{2}\alpha_{ar}s^r,\qquad
 \lambda_D^{(q)}(u)=\sum_{r=0}^{2}\delta_{qr}s^r.
 \label{eq:bfssrt-dual-multiplier-coefficients}
\end{equation}
Here $\alpha_{ar}$ and $\delta_{qr}$ are real optimization variables. Since the projected matrices retain their physical-time definitions, the derivative term in Eq.~\eqref{eq:bfssrt-dual-polynomial} is $\partial_u\lambda_D=t_\star^{-1}\sum_q(\delta_{q1}+2\delta_{q2}s)\mathbb C_q$. A sufficient interval-positivity certificate is
\begin{equation}
 \Lambda_\Gamma(t_\star s)
 =(1-s)^2S_0+2s(1-s)S_1+s^2S_2,\qquad S_0,S_1,S_2\succeq0.
 \label{eq:bfssrt-bernstein}
\end{equation}
The Hermitian matrices $S_r$ are fixed linear combinations of the multiplier coefficients, obtained by matching powers of $s$; their entries are not an additional independent copy of the optimization variables. The finite SDP variables are the multiplier coefficients, the entries of $Y_j,Z$, the scalar $b_{\rm dual}$, and $\lambda_B$ if the static equalities are retained explicitly. This is the Bernstein version of the positive-basis construction in Ref.~\cite[Eqs.~(19)--(21)]{Euclidean2pt}. For an interior complex-time target, introduce separate multipliers on the two Euclidean pieces and the real branch, with their boundary terms coupled by the attachment and KMS relations in Eqs.~\eqref{eq:bfssrt-complex-attachment} and \eqref{eq:bfssrt-kms-map}.

\paragraph{Quartic-MQM benchmarks.}
Appendix~\ref{app:quartic-complex-time} illustrates the complex-time construction in the planar quartic-MQM ground state. With exact zero-time moments, the Level-6 problem yields upper and lower surfaces for both the real and imaginary parts on a $5\times5$ grid over $0\leq t\leq3$, $0\leq\tau\leq1$ (Fig.~\ref{ground}). This example takes $\beta\to\infty$. A separate thermal quartic benchmark compares frequency reconstruction with direct Euclidean time-domain bounds in Appendix~\ref{subsubsec:quartic-frequency-results}. At $N_f=8$, their largest endpoint difference over the four tested Euclidean times is $1.96\times10^{-5}$; Table~\ref{tab:quartic-frequency-time-compare} and Figs.~\ref{fig:111}--\ref{fig:l12} give the comparison. The ground-state and thermal examples use the distinct couplings and state inputs specified there.

\subsection{Ungauged Level-6 and Level-8 real-time bootstrap result}
\label{sec:bfssrt-all-irrep-results}
\label{sec:bfssrt-level8-full}

The Level-6 and Level-8 calculations use the same ungauged large-$N$ thermal functional and the per-direction observable $C_{XX}(t)=G_I(t)$ of Eq.~\eqref{eq:bfssrt-target}. Their common input is
\begin{equation}
 T=0.5,\qquad \beta=2,\qquad
 x_2=G_I(0)
 \simeq0.4117468457,
 \label{eq:bfssrt-level8-input}
\end{equation}
taken from the smooth Monte Carlo radius fit of Sec.~\ref{sec:bfss-energy-temperature}, which gives $R^2(0.5)=3.7057216$. This fitted central radius is held fixed in both calculations. We combine the static Gram and EEB constraints with two-time Gram positivity, the operator identities, Hamiltonian evolution, and the terminal $XX$ Cauchy--Schwarz inequality.

\paragraph{Numerical size of the real-time programs.}
The continuous primal adds unknown two-time matrix entries to the shared static thermal feasible set. In the implemented finite dual, this extra freedom is represented by the polynomial multipliers and PSD certificate matrices in Eqs.~\eqref{eq:bfssrt-dual-polynomial}--\eqref{eq:bfssrt-bernstein}. Table~\ref{tab:bfssrt-model-size} gives the actual sizes for one nonzero-time, one-sided endpoint problem. Static primal coordinates and dual certificate coordinates refer to different formulations and are counted separately.

\begin{table}[htbp]
\centering\small
\caption{Sizes of the implemented thermal real-time programs at the input in Eq.~\eqref{eq:bfssrt-level8-input}, with quadratic multipliers and $(n_{\rm R},n_{\rm s})=(2,1)$. Counts refer to real scalar coordinates. PSD matrix coordinates are counted once through their independent symmetric entries; solver-created slack copies and equality multipliers reconstructed for the audit are excluded. The ranks are those of the numerical reductions.}
\label{tab:bfssrt-model-size}
\begin{tabular}{@{}lrr@{}}
\toprule
Quantity & Level 6 & Level 8\\
\midrule
Static coordinates before equality reduction & 396 & 6,158\\
Static numerical equality rank & 287 & 5,231\\
Free static coordinates & 109 & 927\\
Static Gram and EEB PSD cones & 35 & 107\\
\midrule
Dynamic certificate blocks & 10 & 27\\
Submitted scalar coordinates after terminal reduction & 1,648 & 21,825\\
Independent equality rows & 190 & 908\\
Total certificate PSD cones & 66 & 189\\
\bottomrule
\end{tabular}
\end{table}

For a dynamic block of complex one-time order $n_r$, let $q_r$ count the retained real scalar derivative rows before removing redundancies, and let $d_j$ be the real orders of the static PSD cones. The quadratic ansatz gives
\begin{equation}
 N_{\rm cert}=3\sum_r(2n_r^2+q_r)
       +\sum_j\frac{d_j(d_j+1)}2+5.
 \label{eq:bfssrt-certificate-size}
\end{equation}
The first term counts the algebraic and differential multiplier coefficients; the second counts the static cone multipliers $Y_j$. The last five coordinates comprise the four real parameters of the Hermitian $2\times2$ terminal multiplier and the bound. Thus $N_{\rm cert}=1,032+611+5=1,648$ at Level 6 and $15,828+7,488+5=23,321$ at Level 8. The latter retains 17 Level-8 dynamic blocks together with all ten Level-6 blocks. Its terminal identities eliminate 1,496 coordinates, leaving 21,825 submitted scalar coordinates with 908 independent equality rows still imposed.

These are the sizes of the implemented correlator models. Their seven and 29 distinct EEB sources are the cutoff-safe sources whose Hamiltonian images fit in the active one-time basis; the Level-8 implementation also explicitly retains the smaller Level-6 lifts. They therefore have different source inventories and a smaller matrix-log lift than the 51/139/769-source $(3,3)$ thermal-energy models in Table~\ref{tab:energy-temperature-model-size}. A real-time extension using the full Level-10 EEB family would require additional dynamic construction; its total variable count has not been established.

\begin{figure}[htbp]
\centering
\safeincludegraphics[width=0.98\textwidth]{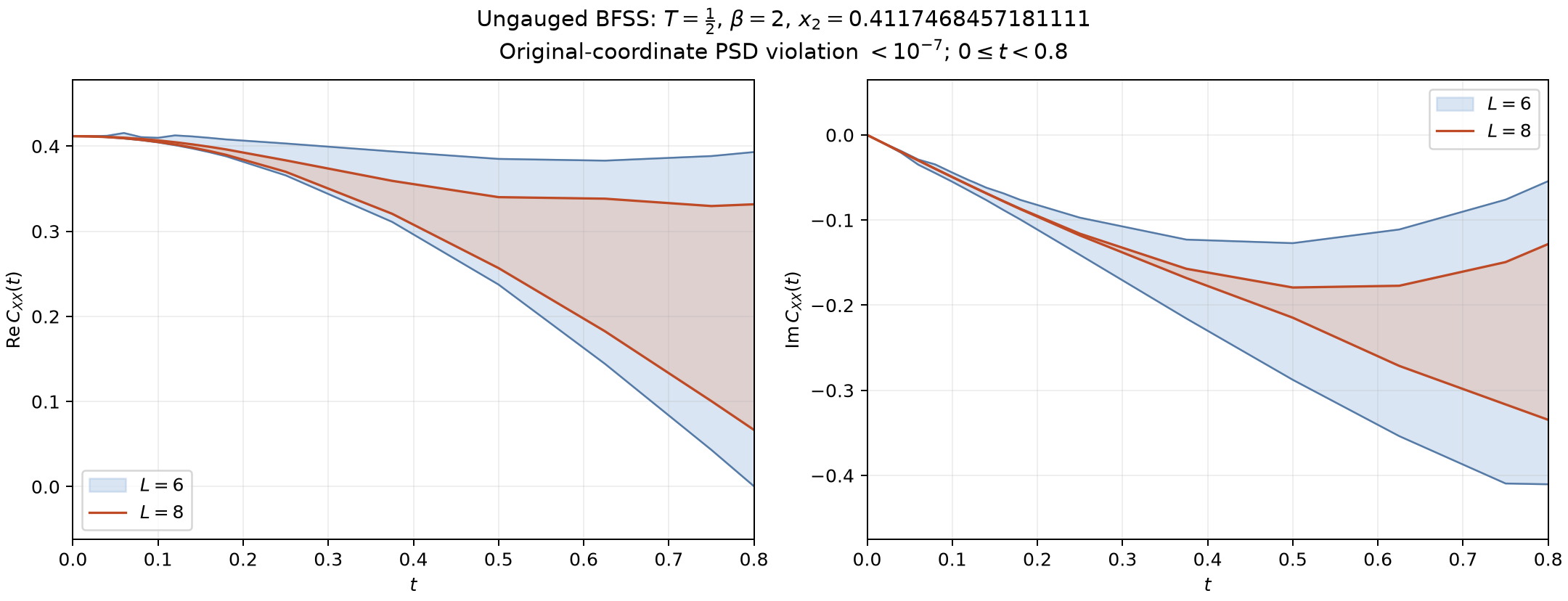}
\caption{Ungauged large-$N$ BFSS real-time bounds at $T=0.5$, $\beta=2$, and the fixed radius in Eq.~\eqref{eq:bfssrt-level8-input}. Blue denotes Level 6 and orange-red denotes Level 8. Lines join the sampled endpoints, and shading shows the corresponding intervals. The two panels show real and imaginary parts over $0\leq t<0.8$, where the intervals are substantially tighter than the Cauchy--Schwarz envelope $|G_I(t)|\leq x_2$.}
\label{fig:bfssrt-level8-refined}
\label{fig:real time}
\end{figure}

For the common coarse Level-6/8 comparison, we use $t_j=j/8$, $j=0,\ldots,12$, up to $t=1.500$. At zero time, we insert the exact values $\Ree G_I=x_2$ and $\Imm G_I=0$; these endpoint values are fixed by the operator algebra. Numerical validation is given in Appendix~\ref{app:audit-realtime}. At $t=0.5$, for example, we obtain the Level-8 intervals
\begin{align}
 \Ree G_I(0.5)&\in[0.256760,\,0.340079],\nonumber\\
 \Imm G_I(0.5)&\in[-0.214681,\,-0.179223].
 \label{eq:bfssrt-corrected-level8-half}
\end{align}
Figure~\ref{fig:bfssrt-level8-refined} displays the range $0\leq t<0.8$, where the real-time intervals remain significantly tighter than the trivial Cauchy--Schwarz envelope $|G_I(t)|\leq x_2$.

To look more closely at the initial behaviour, we run the same ungauged large-$N$ programs on
\begin{equation}
 \mathcal T_{\rm short}=\{0.02j:j=1,\ldots,9\}\subset(0,0.2),
 \qquad \Delta t=0.02.
 \label{eq:bfssrt-earlytime-grid}
\end{equation}
The open interval excludes $t=0.20$, and we insert $t=0$ exactly through $C_{XX}(0)=x_2$. At each nonzero time and level, we solve separately for the real lower, real upper, imaginary lower, and imaginary upper endpoints, giving 36 distinct directions per level on the short-time grid. Together with the coarse grid, this gives 21 nonzero times and 84 endpoint problems at each level. Numerical verification of both grids is given in Appendix~\ref{app:audit-realtime}.

\begin{figure}[htbp]
 \centering
 \safeincludegraphics[width=0.9\textwidth]{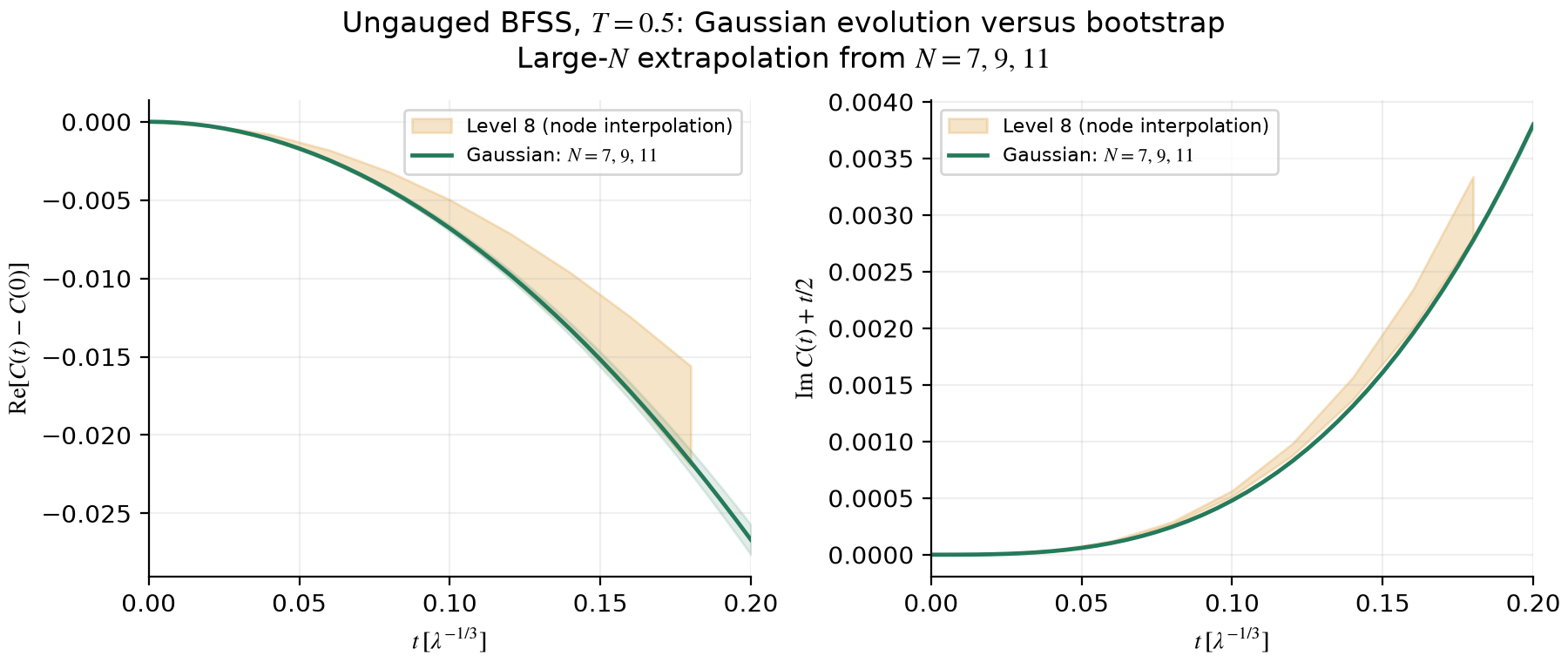}
 \caption{Gaussian-state evolution and the ungauged large-$N$ Level-8 bootstrap at $T=0.5$, $\beta=2$. The bootstrap intervals use Eq.~\eqref{eq:bfssrt-level8-input}, and the green curves show the Gaussian ensemble extrapolation. The left panel subtracts each preparation's initial radius through $\Ree[C(t)-C(0)]$, and the right panel shows $\Imm C(t)+t/2$. The Gaussian bands combine statistical uncertainty and extrapolation sensitivity as defined in Appendix~\ref{app:gaussian-sampling}. The radius-normalized imaginary comparison is described by Eq.~\eqref{eq:bfssrt-radius-normalized-imag}.}
\label{fig:bfssrt-earlytime-comparison}
 \label{fig:bfssrt-gaussian-shorttime-comparison}
\end{figure}

Independently computed Level-6 and Level-8 certificates give nested intervals at every displayed short-time node. Figure~\ref{fig:bfssrt-earlytime-comparison} compares the Level-8 shape with Gaussian-state evolution.

\paragraph{Comparison with Gaussian-state approximation.}
We compare the short-time bounds with the Gaussian-state method of Buividovich, Hanada, and Sch\"afer~\cite{BuividovichGaussianBFSS}. The bosonic means and covariances evolve together with the fermionic covariance and its contribution to the bosonic force. We extend this evolution to an unequal-time Wightman function by propagating fluctuations with the instantaneous quadratic Hamiltonian. Appendix~\ref{app:gaussian-bfss} gives the resulting two-time approximation.

The Gaussian ensemble minimizes the approximate free energy at $T=0.5$. Its initial radius, $C_{\rm G}(0)\simeq0.36044$, differs from the prescribed bootstrap radius by about $12.5\%$. We therefore compare $\Ree[C(t)-C(0)]$. Sampling, the extrapolation in $1/N^2$, and the uncertainty envelope are specified once in Appendix~\ref{app:gaussian-sampling}.

As a benchmark, at $t=0.10$ the displayed extrapolation gives
\begin{equation}
 \Ree[C_{\rm G}(0.10)-C_{\rm G}(0)]=-0.00680173,
 \label{eq:bfssrt-gaussian-shape-example}
\end{equation}
with statistical standard error $6.31\times10^{-5}$. The corresponding Level-8 interval is $[-0.00684661,\allowbreak -0.00497898]$. The Gaussian central value lies inside this interval. The Gaussian central values lie inside the Level-8 intervals at all nine positive nodes through $t=0.18$.

The imaginary part requires a separate check. We obtain
\begin{equation}
 \Imm C_{\rm G}(0.10)=-0.0495209,
 \label{eq:bfssrt-gaussian-imag-example}
\end{equation}
with statistical standard error $2.79\times10^{-7}$ and fit sensitivity $2.82\times10^{-7}$. The Level-8 interval is $[-0.0494841,-0.0494339]$. The Gaussian central value lies below its lower endpoint by $3.68\times10^{-5}$; its combined statistical and fit-sensitivity half-width is $8.29\times10^{-7}$. At all nine positive nodes, the Gaussian imaginary uncertainty band lies below the Level-8 interval. The comparison involves distinct initial radii, which enter the cubic coefficient of $\Imm C(t)$. The right panel of Fig.~\ref{fig:bfssrt-earlytime-comparison} subtracts the common canonical slope $\Imm C'(0)=-1/2$ and keeps this radius dependence. Its contribution can be separated at short times using the expansion below.

The short-time expansion identifies which information these two panels test. With $\mathcal L A=[H,A]$, define $s_n[X_I]=\langle\tr X_I\mathcal L^nX_I\rangle_\beta$, with $I$ held fixed. Stationarity and the planar canonical brackets give
\begin{equation}
 \begin{aligned}
 G_I(t)&=x_2-\frac{\ii}{2}t
       -\frac12\langle\tr P_I^2\rangle_\beta t^2
       +\frac{\ii}{6}s_3[X_I]t^3+O(t^4),\\
 s_3[X_I]&=8x_2,\qquad
 \Imm G_I(t)+\frac t2=\frac43x_2t^3+O(t^5).
 \end{aligned}
 \label{eq:bfssrt-short-time-diagnostic}
\end{equation}
The canonical algebra fixes the linear imaginary term, and the kinetic moment determines the real curvature. For the undeformed (massless) Hamiltonian, the third moment is the trace of the bosonic force Hessian: $\Tr_{\rm adj}(\operatorname{ad}_{X_J}^2)=2N\Tr X_J^2$, summed over the eight directions $J\ne I$. The Yukawa force is independent of $X$, so its derivative vanishes at this order; fermions enter through the state and higher moments. Changing the thermal radius to $C_{\rm G}(0)$ shifts the cubic imaginary coefficient by $\frac43[C_{\rm G}(0)-x_2]$. To separate this known initial-radius dependence, define
\begin{equation}
 \mathcal I_C(t):=\frac{\Imm C(t)+t/2}{C(0)}.
 \label{eq:bfssrt-radius-normalized-imag}
\end{equation}
For the equilibrium correlator, Eq.~\eqref{eq:bfssrt-short-time-diagnostic} gives $\mathcal I_{G_I}(t)=\frac43t^3+O(t^5)$; the Gaussian propagation used here has the same normalized cubic coefficient. At all nine short-time nodes, the normalized Gaussian central values lie within the corresponding normalized Level-8 intervals. Adding the known cubic radius correction to the Gaussian imaginary part likewise brings all nine central values inside the original Level-8 intervals. Appendix~\ref{app:audit-realtime} gives the numerical comparison.

The short-time data are therefore compatible after accounting for the known radius dependence. Terms of order $t^5$ and higher have dependence on higher moments and on the unequal-time propagation approximation. In the real part, subtracting $C(0)$ removes the constant offset, while the kinetic moment continues to determine the quadratic curvature. A dynamical comparison at a common initial preparation additionally matches the radius, kinetic moment, and relevant higher moments.

\subsection{Squeezed-state quench and equal-time bootstrap}
\label{sec:bfss-quench-equal-time}

We next study a nonstationary, $SO(9)$-invariant preparation in the same large-$N$ ungauged theory. Write $\langle A\rangle_{a_{\rm sq}}=\Tr(\rho_{a_{\rm sq}}(0)A)$ for the squeezed preparation defined below, with $a_{\rm sq}=1.05$. The observables are the squared extent per direction and its dilation flow,
\begin{align}
 r(t)&=\frac{1}{9N}\left\langle\Tr\sum_I X_I(t)^2\right\rangle_{a_{\rm sq}},
 &J(t)&=\frac{1}{18N}\left\langle\Tr\sum_I
       \{X_I(t),P_I(t)\}\right\rangle_{a_{\rm sq}},
 &\dot r(t)&=2J(t).
 \label{eq:quench-radius-flow}
\end{align}
The physical velocity is $\dot X_I=P_I$; we convert the $\widetilde P=-\ii P$ convention to this observable. The squared extent $r$ and dilation flow $J$ are equal-time expectation values in the evolving state, with $\dot r=2J$.

\paragraph{Preparation and initial data.}
Let $\rho_{\beta_0}$ denote the ungauged thermal reference functional, with $\beta_0=2$ and $\lambda_{\rm tH}=1$. Choose generators $\Tr(T^aT^b)=\delta^{ab}$ and write $X_I=X_I^aT^a$, $P_I=P_I^aT^a$. The variables $y_I^a=\sqrt N X_I^a$ and $\pi_I^a=\sqrt N P_I^a$ obey $[y_I^a,\pi_J^b]=\ii\delta_{IJ}\delta^{ab}$. Define
\begin{equation}
 \mathcal D=\frac12\sum_{I,b}\{y_I^b,\pi_I^b\},\qquad
 S(a_{\rm sq})=\exp[-\ii(\log a_{\rm sq})\mathcal D],\qquad a_{\rm sq}=1.05.
 \label{eq:quench-squeeze-unitary}
\end{equation}
Then $S^\dagger X_I S=a_{\rm sq}X_I$, $S^\dagger P_I S=a_{\rm sq}^{-1}P_I$, and the fermions are unchanged. We prepare
\begin{equation}
 \rho_{a_{\rm sq}}(0)=S(a_{\rm sq})\rho_{\beta_0}S(a_{\rm sq})^\dagger,\qquad
 \rho_{a_{\rm sq}}(t)=e^{-\ii Ht}\rho_{a_{\rm sq}}(0)e^{\ii Ht}.
 \label{eq:quench-density-matrix}
\end{equation}
Thus the perturbation is an instantaneous canonical squeeze: it expands the coordinate distribution and contracts the conjugate momentum distribution, after which the original BFSS Hamiltonian generates the motion. It preserves $SO(9)$ invariance. The parameter $T_0=1/\beta_0$ labels the thermal reference preparation for the subsequent nonequilibrium evolution.

For this calculation we use the direct ensemble-matched ungauged MC central value $R^2=3.707$ in Table~2 of Ref.~\cite{BerkowitzUngauged}, so that
\begin{equation}
 r_{\beta_0}=\frac{R^2}{9}\simeq 0.412,\qquad
 r(0^+)=a_{\rm sq}^2r_{\beta_0}\simeq 0.454,
 \qquad J(0^+)=0.
 \label{eq:quench-initial-radius}
\end{equation}
The two-time calculation in Sec.~\ref{sec:bfssrt-all-irrep-results} uses the smooth-fit radius in Eq.~\eqref{eq:bfssrt-level8-input}. The squeezed preparation uses the direct Table~2 radius at $T=0.5$, so that it is matched to the Table~1--2 energy inputs $(\varepsilon,F^2)$ from the same MC ensemble. These MC central values are held fixed in the SDP. 

It is important to specify the initial slice used for each observable. The radius scan fixes Eq.~\eqref{eq:quench-initial-radius} and the thermal-reference constraints, but leaves the reference energy and four-fermion moments free. The $J$ scan additionally fixes the reference energy densities and the diagonal norms $f_{\mathbf9}$ and $f_{\mathbf{36}}$ of two-fermion rows; their reference values and normalization are specified in Appendix~\ref{app:audit-quench}. To stay consistent with the energy notation of Sec.~\ref{sec:bfss-energy-temperature}, we write $\varepsilon_K=\langle H_K\rangle/N^2$, $\varepsilon_V=\langle H_V\rangle/N^2$ (the bosonic commutator-potential energy density), and $\varepsilon_F=\langle H_F\rangle/N^2$; in particular, $\varepsilon_K=9K$ for the per-direction static objective in Eq.~\eqref{eq:Kobjective}. Using the MC centers and the thermal virial decomposition in Eq.~\eqref{eq:energy-temperature-mc-decomposition}, the reference values are
\begin{equation}
 (\varepsilon_K^{\rm ref},\varepsilon_V^{\rm ref},\varepsilon_F^{\rm ref})
 \simeq(5.293,4.900,-9.013).
 \label{eq:quench-reference-energies}
\end{equation}
They scale as $a_{\rm sq}^{-2}$, $a_{\rm sq}^4$, and $a_{\rm sq}$, respectively, giving
\begin{equation}
 \varepsilon_K(0^+)\simeq 4.801,\qquad
 \varepsilon_V(0^+)\simeq 5.9560,\qquad
 \varepsilon_F(0^+)\simeq-9.4640.
 \label{eq:quench-post-energies}
\end{equation}
The exact virial evolution identities are
\begin{equation}
 \dot J=\frac{2\varepsilon_K-4\varepsilon_V-\varepsilon_F}{9},\qquad
 \dot\varepsilon_K+\dot\varepsilon_V+\dot\varepsilon_F=0.
 \label{eq:quench-virial-evolution}
\end{equation}
In particular, $\dot J(0^+)<0$. The conditioned preparation therefore contracts initially, despite the instantaneous increase of its coordinate extent.

\paragraph{Positivity and exact dynamical elimination.}
At a moving time we impose the equal-time Gram matrices
\begin{equation}
 M^{(R)}_{ij}(t)=\sum_\mu
 \left\langle\tr\bigl[(O^{(R)}_{i;\mu})^\dagger
 O^{(R)}_{j;\mu}\bigr]\right\rangle_{a_{\rm sq}}\succeq0.
 \label{eq:quench-equal-time-gram}
\end{equation}
All entries in an irrep use the same moment coordinates. Algebraic identities, stationarity, Gram positivity, and the matrix-log EEB relaxation~\cite{matrix-log} constrain the thermal reference functional; the squeeze supplies the initial moments for the evolution. At $t>0$, the nonstationary problem imposes Hamiltonian evolution and equal-time Hilbert-space positivity through Eq.~\eqref{eq:quench-equal-time-gram}.

As before, the Heisenberg derivative is generated before applying the cutoff. Generating the Hamiltonian images of every invariant channel and eliminating the auxiliary moments gives the same closed evolution space as the Gram-entry construction. Appendix~\ref{app:audit-quench} summarizes the closure and numerical checks.

\paragraph{Short-time equal-time results and Gaussian comparison.}
\label{sec:bfss-quench-results}

\begin{figure}[htbp]
 \centering
 \safeincludegraphics[width=0.9\textwidth]{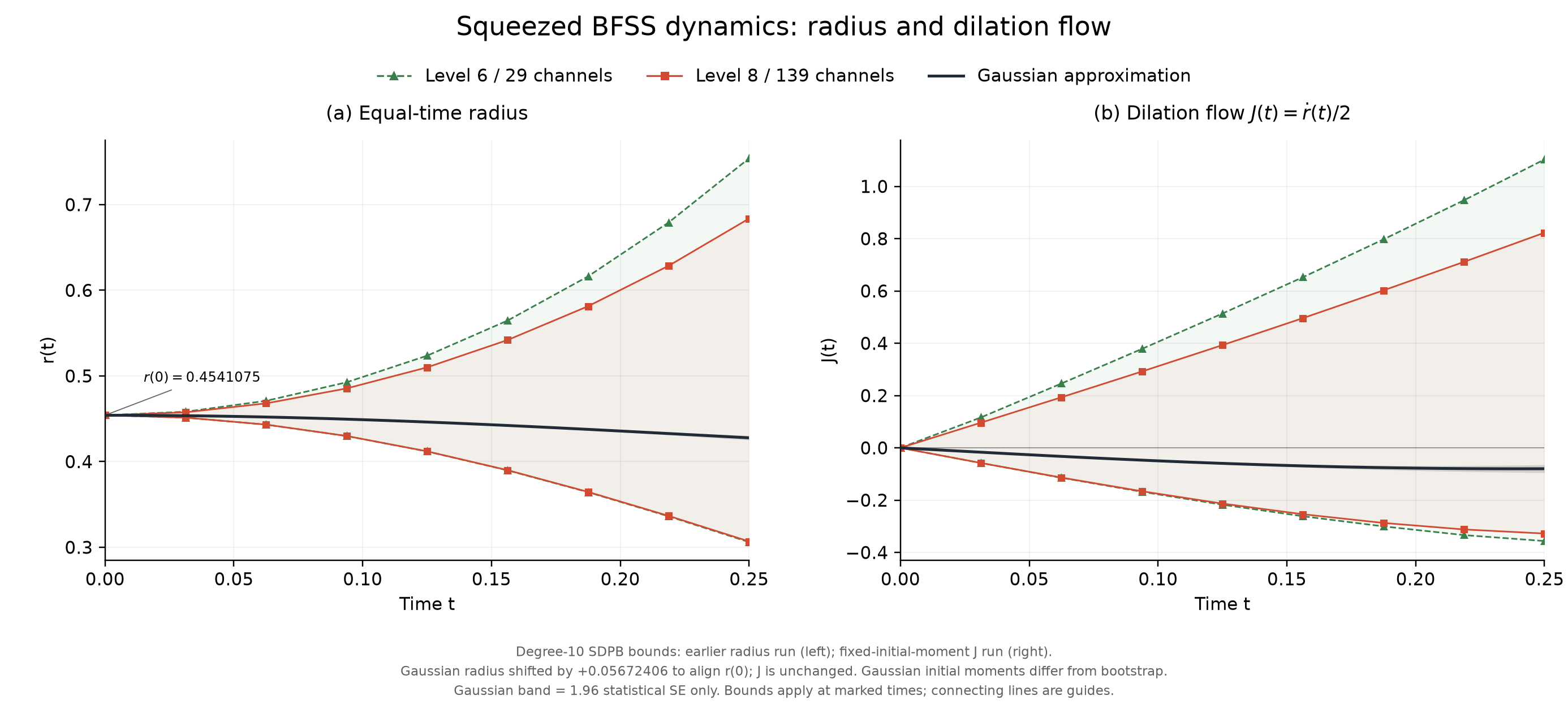}
 \caption{Squeeze evolution with $a_{\rm sq}=1.05$ in large-$N$ ungauged BFSS, compared at Levels~6 (29 channels, green dashed) and~8 (139 channels, red solid). Left: radius relaxation with fixed reference radius; the black Gaussian curve (extrapolated from $N=5,7,9$) is vertically shifted  to align its initial value with $r(0^+)$. Right: conditioned $J$ intervals with fixed initial energy densities and the two four-fermion norms specified in the text. The calculation uses the equal-time Gram positivity and planar-product relaxation of Sec.~\ref{sec:bfss-quench-equal-time}, and is compared against the Gaussian result.}
 \label{fig:quench-radius-J}
\end{figure}

The Level-6 and Level-8 calculations use 29 and 139 source channels, corresponding to the half-cutoffs $\ell(O)\leq3$ and $\ell(O)\leq4$. The counts include multiplicities and ordered-word channels. We optimize both signs at $t_\star=j/32$, $j=1,\ldots,8$, and insert the exact initial values in Eq.~\eqref{eq:quench-initial-radius}. Fig.~\ref{fig:quench-radius-J} compares them with Gaussian evolution. For an approximate trajectory we use the time-dependent Gaussian equations of Buividovich, Hanada, and Sch\"afer~\cite{BuividovichGaussianBFSS}, as given in Eq.~\eqref{eq:app-gaussian-closed-eom}. 

The large-$N$ estimate removes the known $1-1/N^2$ color factor and fits the intercept linearly in $1/N^2$ at $N=5,7,9$, with $N=3$ providing a sensitivity check. The radius estimator uses the known initial ensemble mean and an initial bosonic-energy control variate. We evaluate $J_{\rm G}=\dot r_{\rm G}/2$ analytically, including the derivative of the same control variate. Integrating $2J_{\rm G}$ reproduces the radius change to $5.23\times10^{-10}$. The shaded band shows $1.96$ statistical standard errors; Gaussian-closure and large-$N$ extrapolation errors are separate systematic effects.

The variational Gaussian preparation has $r^{\rm G}_{\beta_0}=0.360438$, so its squeezed initial radius is $0.397383$, instead of Eq.~\eqref{eq:quench-initial-radius}. In the left panel of Fig.~\ref{fig:quench-radius-J}, as in Sec.~\ref{sec:bfssrt-all-irrep-results}, we align the initial radii by applying a constant vertical shift:
\begin{equation}
 r_{\rm G}^{\rm disp}(t)=r_{\rm G}(t)+0.056724,
 \qquad J_{\rm G}^{\rm disp}(t)=J_{\rm G}(t).
 \label{eq:quench-gaussian-display-shift}
\end{equation}
Both curves lie between the plotted endpoints. This compares the shape of the approximate evolution after aligning the initial radii; the Gaussian and conditioned bootstrap preparations retain distinct energy and higher-moment inputs.

\section{Finite-\texorpdfstring{$N$}{N} BFSS ground state bootstrap}
\label{sec:finite N}

We specialize the numerical calculation to the finite-$N$ ground state. Connected multi-trace moments remain independent variables: the planar relation
\begin{equation}
 \vev{\tr A\,\tr B}
 =\vev{\tr A}\vev{\tr B}+O(N^{-2})
 \label{eq:planar-factorization}
\end{equation}
is not imposed at finite $N$. With $\tr=\Tr/N$, we keep the kinetic observable $K$ and radius coordinate $x_2$ defined in Eqs.~\eqref{eq:Kobjective} and \eqref{eq:x2}. For the $SU(3)$ calculation below, let $R^2$ denote the unnormalized-trace radius operator, distinct from the normalized thermal extent used earlier. We use
\begin{equation}
 R^2=\sum_{I=1}^{9}\Tr(X_I X_I),\qquad
 x_2=\frac{\vev{R^2}}{27},\qquad
 r_4:=\frac{\vev{R^4}}{729},\qquad R^4=(R^2)^2 .
 \label{eq:su3-radial-normalization}
\end{equation}
The factors $27$ and $729$ are specific to $N=3$; here $\langle\tr X_I X_I\rangle=\vev{R^2}/3=9x_2$. The fourth radial moment $\vev{R^4}$ is an independent double-trace expectation rather than the square of $\vev{R^2}$. Positivity gives $r_4\geq x_2^2$.

\subsection{The \texorpdfstring{$m=1$}{m=1} organization}
\label{sec:finite-color-positivity}

We briefly review the single-open-word ($m=1$) organization as an analytic finite-color baseline before turning to the component decomposition used in our numerical scans. A moment is labeled by its trace structure and rotation contraction,
\begin{equation}
 \mathfrak{s}=(w_1,\ldots,w_r),\qquad
 m_{\mathfrak{s},a}=\vev{\prod_{q=1}^r\tr w_q}_{a} .
 \label{eq:finite-trace-structure}
\end{equation}
For ordered matrix segments $A,B$, the canonical contraction in Eq.~\eqref{eq:normalized-canonical-algebra} gives
\begin{equation}
 \begin{aligned}
 \mathcal C_{IJ}(A,B)&:=\frac1N\sum_{i,j,k,l}
 \vev{A_{jk}[(X_I)_{ij},(P_J)_{kl}]B_{li}}\\
 &=\ii\delta_{IJ}\left[\vev{\tr A\,\tr B}
       -\frac1{N^2}\vev{\tr(AB)}\right].
 \end{aligned}
 \label{eq:finite-split-join}
\end{equation}
The first contraction splits a color loop and the traceless-projector term joins two segments. Longer words are reduced with the corresponding graded signs and exact canonical contact terms.

A single open fundamental--antifundamental pair carries $\mathbf N\otimes\overline{\mathbf N}=\mathbf1\oplus\mathrm{Adj}$. In each rotation channel the two positive forms are~\cite{thermal-mqm,KazakovaZhengFiniteN}
\begin{align}
 M_{\mathrm{singlet},ij}^{(R)}
 &=\vev{[\tr O_i^{(R)}]^\dagger\,\tr O_j^{(R)}},
 \label{eq:finite-singlet-block}\\
 M_{\mathrm{adjoint},ij}^{(R)}
 &=\vev{\tr[(O_i^{(R)})^\dagger O_j^{(R)}]}
   -M_{\mathrm{singlet},ij}^{(R)},\qquad
 M_{\mathrm{singlet}}^{(R)},M_{\mathrm{adjoint}}^{(R)}\succeq0 .
 \label{eq:finite-adjoint-block}
\end{align}
For example, the spinor rows $\{\psi,\Gamma X\psi,\Gamma\psi X\}$ have a singlet block proportional to the independent double trace
\begin{equation}
 S=\sum_\alpha\vev{[\tr(\Gamma^I X_I\psi)_\alpha]^\dagger
                         \tr(\Gamma^J X_J\psi)_\alpha}\geq0 .
\end{equation}
In the normalization of Eq.~\eqref{eq:l6-upper-block}, the two color matrices are
\begin{equation}
 M_{\rm singlet}^{(N)}=
 \begin{pmatrix}0&0&0\\0&S&S\\0&S&S\end{pmatrix},\qquad
 M_{\rm adjoint}^{(N)}=
 \begin{pmatrix}
 8c_N&18K&-18K\\
 18K&144(x_2-a_N)-S&-S\\
 -18K&-S&144a_N-S
 \end{pmatrix}.
\end{equation}
Here $c_N=1-N^{-2}$, and $a_N$ is the finite-$N$ analogue of the independent four-point coordinate $a_4$ in Eq.~\eqref{eq:l6-upper-block}. Their sum is the full-trace form. In particular, its Level-6 certificate implies $K^2\leq8c_N x_2/9$, or $K^2\leq64x_2/81$ at $N=3$.

Here $m$ counts open color-index pairs, independently of the polynomial level. Closed trace factors multiplying an open word do not change $m$, but can supply additional singlet or adjoint multiplicities. At $m\geq2$, further color representations occur. The numerical curves below use the full component decomposition described next; the earlier $m=1$ numerical scans are not used as comparison curves.

\subsection{Complete component spaces and admissible constraints}
\label{sec:finite-full-color-spin}

\paragraph{Color and rotation resolution.}
We expand the fields in an orthonormal $SU(3)$ component basis and decompose their polynomial spaces under $SU(3)\times\operatorname{Spin}(9)$, following the representation and Weyl--Clifford organization of the public $SU(2)$ implementation~\cite{MichelSU2Code}. The elementary representations are
\begin{equation}
 X_{aI},P_{aI}\in(\mathrm{Adj},\mathbf9),\qquad
 \psi_{a\alpha}\in(\mathrm{Adj},\mathbf{16}) .
 \label{eq:full-color-spin-letters}
\end{equation}
Here $\mathrm{Adj}$ is the color-adjoint representation, with $\dim\mathrm{Adj}=N^2-1$ and $\mathrm{Adj}=\mathbf8$ for $SU(3)$. For content $(n_X,n_P,n_F)$, the associated graded space is
\begin{equation}
 \mathcal U_{n_X,n_P,n_F}=
 \operatorname{Sym}^{n_X}(\mathrm{Adj}\otimes\mathbf9)
 \otimes\operatorname{Sym}^{n_P}(\mathrm{Adj}\otimes\mathbf9)
 \otimes\bigwedge^{n_F}(\mathrm{Adj}\otimes\mathbf{16}) .
 \label{eq:full-color-spin-pbw}
\end{equation}
Highest-weight kernels and their multiplicities are checked against the character inventory. All occurrences of a given color--rotation representation are retained, including mixed Gram entries between different field contents. For an invariant state,
\begin{equation}
 \mathcal U=\bigoplus_\Lambda\mathbb C^{q_\Lambda}\otimes V_\Lambda,
 \qquad
 M_{\Lambda,ij}=\frac1{\dim V_\Lambda}
 \sum_a\vev{(O_{\Lambda,i,a})^\dagger O_{\Lambda,j,a}}\succeq0 .
 \label{eq:full-color-spin-gram}
\end{equation}
Finite-color identities are evaluated in the component algebra. Bosons are stored in Weyl order and fermions as antisymmetric Clifford symbols; for matching component indices at $N$,
\begin{equation}
 x\star p=xp+\frac{\ii}{2N},\qquad
 p\star x=xp-\frac{\ii}{2N},\qquad
 \eta_A\star\eta_B=\eta_A\eta_B+\frac{C_{AB}}{2N} .
 \label{eq:full-color-spin-star}
\end{equation}
Here $x,p$ are commuting Weyl symbols of a matching canonical bosonic pair, and $\eta_A$ is the Grassmann symbol of fermion component $A$. The invariant CAR metric is $C_{AB}=\delta_{AB}$ in an orthonormal basis; the implementation uses its weight-basis form. The resulting contact terms are retained throughout equality generation and Gram assembly.

\paragraph{A concrete $SU(3)$ example.}
The component construction below specializes to $N=3$.
The difference from $SU(2)$ is already visible in the bosonic orbit space relevant to a rotation-singlet wavefunction. At $N=2$, the $9\times3$ real array $X_I^a$ can be reduced to three singular values by $SO(9)\times\mathrm{Ad}(SU(2))$, with a generic continuous stabilizer $SO(6)$. At $N=3$, a generic $9\times8$ array has a discrete stabilizer under $SO(9)\times\mathrm{Ad}(SU(3))$. The respective generic dimensions are therefore
\begin{equation}
 \begin{aligned}
 d_{\rm bos}^{(2)}&=27-(36+3)+15=3,\\
 d_{\rm bos}^{(3)}&=72-(36+8)=28.
 \end{aligned}
 \label{eq:finite-bosonic-orbit-dimensions}
\end{equation}
These local dimensions describe generic bosonic orbits. Fermionic coefficient functions and independent moments have their own representation multiplicities. Since $\mathrm{Ad}(SU(3))$ is a proper subgroup of $SO(8)$, a generic orbit includes invariant data beyond its eight singular values. This enlarged coordinate space motivates the full color--rotation moment construction.

For example, there are $8\times9=72$ components of $X$. Their symmetric quadratic products number $72\cdot73/2=2628$. Using $\operatorname{Sym}^2\mathbf8=\mathbf1\oplus\mathbf8\oplus\mathbf{27}$, $\bigwedge^2\mathbf8=\mathbf8\oplus\mathbf{10}\oplus\overline{\mathbf{10}}$, $\operatorname{Sym}^2\mathbf9=\mathbf1\oplus\mathbf{44}$, and $\bigwedge^2\mathbf9=\mathbf{36}$, one obtains
\begin{equation}
 \operatorname{Sym}^2(\mathbf8\otimes\mathbf9)
 =(\mathbf1\oplus\mathbf8\oplus\mathbf{27})
 \otimes(\mathbf1\oplus\mathbf{44})
 \oplus(\mathbf8\oplus\mathbf{10}\oplus\overline{\mathbf{10}})
 \otimes\mathbf{36}.
 \label{eq:full-color-spin-su3-x2}
\end{equation}
These are nine color--rotation channels, each occurring once in the $X^2$ sector. Their dimensions sum to $(1+8+27)(1+44)+(8+10+10)36=2628$. Thus nine highest-weight rows organize the 2628 operator components. Other field contents with the same channel supply additional rows and mixed entries. 

To illustrate the concrete content of Eq.~\eqref{eq:full-color-spin-su3-x2} and its relation to the $m=1$ hierarchy, we work out the $SU(3)$ quadratic sector $X_{aI}X_{bJ}$ and its equal-time four-point correlator $\vev{X_{aI}X_{bJ}X_{cK}X_{dL}}$ in parallel with the four-fermion example of Ref.~\cite[Sec.~2.6]{LinZhengBFSS}. Consistent with the orthonormal component basis above, write $X_I=X_{aI}\widehat T^a$ with $\widehat T^a=\sqrt{2}\,T^a$, where $T^a$ are the standard Gell-Mann generators satisfying $\Tr(T^aT^b)=\frac12\delta^{ab}$. Then
\begin{equation}
 \Tr(\widehat T^a\widehat T^b)=\delta^{ab},\qquad
 [\widehat T^a,\widehat T^b]=i\sqrt{2}\,f^{abc}\widehat T^c,\qquad
 \{\widehat T^a,\widehat T^b\}=\frac23\delta^{ab}\mathbf 1_3+\sqrt{2}\,d^{abc}\widehat T^c,
 \label{eq:su3-ortho-algebra}
\end{equation}
with $f^{acd}f^{bcd}=3\delta^{ab}$ and $d^{acd}d^{bcd}=\frac53\delta^{ab}$.

On $\mathbf 8\otimes\mathbf 8=(\mathbf 1\oplus\mathbf 8_s\oplus\mathbf{27})\oplus(\mathbf 8_a\oplus\mathbf{10}\oplus\overline{\mathbf{10}})$, the mutually orthogonal color projectors are given explicitly by
\begin{equation}
\begin{aligned}
 P_{\mathbf 1}^{ab;cd}&=\frac18\delta^{ab}\delta^{cd},
 &P_{\mathbf 8_s}^{ab;cd}&=\frac35 d^{abe}d^{cde},\\
 P_{\mathbf{27}}^{ab;cd}&=\frac12(\delta^{ac}\delta^{bd}+\delta^{ad}\delta^{bc})
                  -\frac18\delta^{ab}\delta^{cd}-\frac35d^{abe}d^{cde},\\
 P_{\mathbf 8_a}^{ab;cd}&=\frac13f^{abe}f^{cde},\\
 P_{\mathbf{10}\oplus\overline{\mathbf{10}}}^{ab;cd}
 &=\frac12(\delta^{ac}\delta^{bd}-\delta^{ad}\delta^{bc})-\frac13f^{abe}f^{cde}.
\end{aligned}
 \label{eq:su3-color-projectors}
\end{equation}

To separate the two decuplets, let symmetrization have unit weight and define
\begin{equation}
 \begin{aligned}
 E^{ijk}_{ab}&=\epsilon^{pq(i}(\widehat T^a)^j{}_p(\widehat T^b)^{k)}{}_q,
 &\kappa_{10}&=\frac1{10}\sum_{ab,ijk}|E^{ijk}_{ab}|^2,\\
 P_{\mathbf{10}}^{ab;cd}&=\kappa_{10}^{-1}\sum_{ijk}(E^{ijk}_{ab})^*E^{ijk}_{cd},
 &P_{\overline{\mathbf{10}}}&=P_{\mathbf{10}}^*.
 \end{aligned}
 \label{eq:su3-decuplet-projectors}
\end{equation}
The inner product sums all three fundamental indices. Schur's lemma fixes the normalization by $\Tr P_{\mathbf{10}}=10$; their sum is the last projector in Eq.~\eqref{eq:su3-color-projectors}. All the projectors obey
$P_{r}P_{r'}=\delta_{rr'}P_{r}$ and $\Tr P_{r}=\dim r$. Similarly, on $\mathbf 9\otimes\mathbf 9=\mathbf 1\oplus\mathbf{44}\oplus\mathbf{36}$, the orthogonal $SO(9)$ projectors are
\begin{equation}
 \begin{aligned}
 P_{\mathbf1}^{(9)\,IJ;KL}&=\frac19\delta^{IJ}\delta^{KL},\\
 P_{\mathbf{44}}^{(9)\,IJ;KL}
 &=\frac12(\delta^{IK}\delta^{JL}+\delta^{IL}\delta^{JK})
       -\frac19\delta^{IJ}\delta^{KL},\\
 P_{\mathbf{36}}^{(9)\,IJ;KL}
 &=\frac12(\delta^{IK}\delta^{JL}-\delta^{IL}\delta^{JK}).
 \end{aligned}
 \label{eq:so9-rot-projectors}
\end{equation}
Since the nine product projectors $P_{r}P_{\rho}^{(9)}$ in Eq.~\eqref{eq:full-color-spin-su3-x2} sum to the identity on $\operatorname{Sym}^2(\mathbf 8\otimes\mathbf 9)$, the quadratic operator decomposes explicitly as
\begin{align}
 X_{aI}X_{bJ}
 &=\frac{1}{72}\delta^{ab}\delta^{IJ}\,\mathcal O_{\mathbf 1,\mathbf 1}
  +\frac18\delta^{ab}\,\mathcal O_{\mathbf 1,\mathbf{44}}^{IJ}
  +\frac{1}{15}d^{abe}\delta^{IJ}\,\mathcal O_{\mathbf 8_s,\mathbf 1}^{e}
  +\frac35 d^{abe}\,\mathcal O_{\mathbf 8_s,\mathbf{44}}^{e;IJ}
  +\frac19\delta^{IJ}\,\mathcal O_{\mathbf{27},\mathbf 1}^{ab}\nonumber\\
 &\quad+\mathcal O_{\mathbf{27},\mathbf{44}}^{ab;IJ}
  +\frac13 f^{abe}\,\mathcal O_{\mathbf 8_a,\mathbf{36}}^{e;IJ}
  +\mathcal O_{\mathbf{10},\mathbf{36}}^{ab;IJ}
  +\mathcal O_{\overline{\mathbf{10}},\mathbf{36}}^{ab;IJ},
 \label{eq:su3-x2-operator-expansion}
\end{align}
where each term is a concrete composite operator summarized in Table~\ref{tab:su3-quadratic-channel-operators}. With fundamental and antifundamental indices $i,j,k,l\in\{1,2,3\}$, the color $\mathbf{27}$ channels correspond to the totally symmetric, traceless $(2,2)$ tensor built from $(X_I)^i{}_k(X_J)^j{}_l$. The complex-conjugate $\mathbf{10}$ and $\overline{\mathbf{10}}$ channels are realized by the symmetric $(3,0)$ and $(0,3)$ tensors
\begin{equation*}
 \epsilon^{pq(i}(X_{[I})^j{}_p(X_{J]})^{k)}{}_q,
 \qquad
 \epsilon_{pq(i}(X_{[I})^p{}_j(X_{J]})^q{}_{k)}.
\end{equation*}
The associated unsymmetrized tensors also contain the color-antisymmetric contractions that reduce to the matrix commutator in $\mathbf8_a$.

\begin{table}[htbp]
\centering\small
\setlength{\tabcolsep}{5pt}
\caption{Matrix and fundamental-index realizations of all nine $X^2$ channels in Eq.~\eqref{eq:full-color-spin-su3-x2}, in the convention $X_I=X_{aI}\widehat T^a$. Here $|_{\rm ST}$ denotes the $SO(9)$ symmetric-traceless projection, $[IJ]$ denotes antisymmetrization, and $|_{\rm sym,\,trless}$ denotes symmetrization in $(i,j)$ and $(k,l)$ with all color traces removed.}
\label{tab:su3-quadratic-channel-operators}
\begin{tabular}{@{}crll@{}}
\toprule
$(r,\rho)$ & $\dim$ & Matrix/index realization & Sector\\
\midrule
$(\mathbf 1,\mathbf 1)$ & 1 & $\Tr(X_IX_I)$ & $m=1$\\
$(\mathbf 1,\mathbf{44})$ & 44 & $\Tr(X_IX_J)-\frac19\delta_{IJ}\Tr(X_KX_K)$ & $m=1$\\
$(\mathbf 8_s,\mathbf 1)$ & 8 & $\sqrt{2}\,\Tr(\widehat T^e X_IX_I)$ & $m=1$\\
$(\mathbf 8_s,\mathbf{44})$ & 352 & $\frac{1}{\sqrt 2}\Tr(\widehat T^e\{X_I,X_J\})\big|_{\rm ST}$ & $m=1$\\
$(\mathbf{27},\mathbf 1)$ & 27 & $\bigl[(X_I)^i{}_k(X_I)^j{}_l\bigr]_{\rm sym,\,trless}$ & $m\geq 2$\\
$(\mathbf{27},\mathbf{44})$ & 1,188 & $\bigl[(X_{(I})^i{}_k(X_{J)})^j{}_l\bigr]_{\rm sym,\,trless;\,ST}$ & $m\geq 2$\\
$(\mathbf 8_a,\mathbf{36})$ & 288 & $-\frac{i}{\sqrt 2}\Tr(\widehat T^e[X_I,X_J])$ & $m=1$\\
$(\mathbf{10},\mathbf{36})$ & 360 & $\epsilon^{pq(i}(X_{[I})^j{}_p(X_{J]})^{k)}{}_q$ & $m\geq 2$\\
$(\overline{\mathbf{10}},\mathbf{36})$ & 360 & $\epsilon_{pq(i}(X_{[I})^p{}_j(X_{J]})^q{}_{k)}$ & $m\geq 2$\\
\bottomrule
\end{tabular}
\end{table}

By $SU(3)\times SO(9)$ invariance and Schur's lemma, Eq.~\eqref{eq:full-color-spin-gram}, the equal-time four-boson correlator expands in these nine orthogonal $s$-channel blocks as
\begin{equation}
 \vev{X_{aI}X_{bJ}X_{cK}X_{dL}}
 =\sum_{(r,\rho)} a_{r,\rho}\,P_{r}^{ab;cd}P_{\rho}^{(9)\,IJ;KL},
 \qquad
 a_{r,\rho}=M_{(r,\rho)}\geq 0,
 \label{eq:su3-x4-block-expansion}
\end{equation}
Here $a_{r,\rho}$ is the diagonal Gram entry in an orthonormal representation basis. Table~\ref{tab:su3-quadratic-channel-operators} lists unnormalized tensor representatives; their normalization factors are fixed by the projectors above. Because the equal-time bosonic components $X_{aI}$ are Hermitian and mutually commuting, $\vev{X_{aI}X_{bJ}X_{cK}X_{dL}}$ is real and totally symmetric under permuting all four pairs $(aI,bJ,cK,dL)$. Reality implies $a_{\mathbf{10},\mathbf{36}}=a_{\overline{\mathbf{10}},\mathbf{36}}\equiv a_{\mathbf{10}\oplus\overline{\mathbf{10}},\mathbf{36}}$ in the pure $X^4$ sector (since $(P_{\mathbf{10}}^{ab;cd})^*=P_{\overline{\mathbf{10}}}^{ab;cd}$), leaving eight real channel variables; when operators involving $P$ or $\psi$ enter the same blocks, $\mathbf{10}$ and $\overline{\mathbf{10}}$ remain distinct Hermitian Gram blocks.

Swapping $(b,J)\leftrightarrow(c,K)$ relates the $s$-channel expansion~\eqref{eq:su3-x4-block-expansion} to the $t$-channel expansion,
\begin{equation}
\begin{aligned}
 \sum_{(r_s,\rho_s)} a_{r_s,\rho_s}\,P_{r_s}^{ab;cd}P_{\rho_s}^{(9)\,IJ;KL}
 &=\sum_{(r_t,\rho_t)} a_{r_t,\rho_t}\,P_{r_t}^{ac;bd}P_{\rho_t}^{(9)\,IK;JL},\\
 a_{r_s,\rho_s}
 &=\sum_{(r_t,\rho_t)}\mathbb F^{(SU(3))}_{r_s,r_t}\,\mathbb F^{(SO(9))}_{\rho_s,\rho_t}\,a_{r_t,\rho_t},
\end{aligned}
 \label{eq:su3-x4-crossing}
\end{equation}
where the $SO(9)$ crossing matrix (ordered as $\mathbf 1,\mathbf{44},\mathbf{36}$) and the $SU(3)$ crossing matrix (ordered as $\mathbf 1,\mathbf 8_s,\mathbf{27},\mathbf 8_a,\mathbf{10}\oplus\overline{\mathbf{10}}$) follow directly from Eqs.~\eqref{eq:su3-color-projectors}--\eqref{eq:so9-rot-projectors} and the $SU(3)$ Jacobi and Cayley--Hamilton identities $d^{abe}d^{cde}+d^{ace}d^{bde}+d^{ade}d^{bce}=\frac13(\delta^{ab}\delta^{cd}+\delta^{ac}\delta^{bd}+\delta^{ad}\delta^{bc})$:
\begin{equation}
 \mathbb F^{(SO(9))}=
 \begin{pmatrix}
  \frac19 & \frac{44}{9} & 4\\[3pt]
  \frac19 & \frac{7}{18} & -\frac12\\[3pt]
  \frac19 & -\frac{11}{18} & \frac12
 \end{pmatrix},
 \qquad
 \mathbb F^{(SU(3))}=
 \begin{pmatrix}
  \frac18 & 1 & \frac{27}{8} & 1 & \frac52\\[3pt]
  \frac18 & -\frac{3}{10} & \frac{27}{40} & \frac12 & -1\\[3pt]
  \frac18 & \frac15 & \frac{7}{40} & -\frac13 & -\frac16\\[3pt]
  \frac18 & \frac12 & -\frac98 & \frac12 & 0\\[3pt]
  \frac18 & -\frac25 & -\frac{9}{40} & 0 & \frac12
 \end{pmatrix}.
 \label{eq:su3-so9-crossing-matrices}
\end{equation}
Both matrices satisfy $(\mathbb F^{(SO(9))})^2=\mathbf 1_3$ and $(\mathbb F^{(SU(3))})^2=\mathbf 1_5$, directly analogous to the spinor Fierz matrix in Ref.~\cite[Eq.~(35)]{LinZhengBFSS}.

Solving the crossing equation~\eqref{eq:su3-x4-crossing} eliminates five of the eight real channel variables in terms of three independent $SU(3)\times SO(9)$ invariants. Indeed, for traceless $3\times 3$ matrices, polarizing the Cayley--Hamilton identity $\Tr(M^4)=\frac12(\Tr M^2)^2$ fixes the single traces $s_1=\vev{\Tr(X_I^2X_J^2)}$ and $s_2=\vev{\Tr(X_IX_JX_IX_J)}$ in terms of the two double traces and the commutator potential:
\begin{equation}
\begin{aligned}
 d_1&=\vev{(\Tr X_IX_I)^2},\qquad
 d_2=\vev{\Tr(X_IX_J)\Tr(X_IX_J)},\\
 V&=-\vev{\Tr[X_I,X_J]^2}=2(s_1-s_2),\qquad
 4s_1+2s_2=d_1+2d_2.
\end{aligned}
 \label{eq:su3-ch-identity}
\end{equation}
Expressing every channel norm in Eq.~\eqref{eq:su3-x4-block-expansion} in terms of $(d_1,d_2,V)$ yields the complete set of $X^2$-sector positivity constraints (including mixing of $\mathcal O_{\mathbf 1,\mathbf 1}$ with the identity $\mathbf 1$, where $\vev{\Tr X_IX_I}=9Nx_2=27x_2$ for $N=3$):
\begin{align}
 \begin{pmatrix} 1 & 27x_2 \\ 27x_2 & 72\,a_{\mathbf 1,\mathbf 1} \end{pmatrix}
 &=\begin{pmatrix} 1 & 27x_2 \\ 27x_2 & d_1 \end{pmatrix}\succeq 0,
 &44\,a_{\mathbf 1,\mathbf{44}}&=\frac{9d_2-d_1}{72}\geq 0,\nonumber\\
 8\,a_{\mathbf 8_s,\mathbf 1}&=\frac{-d_1+2d_2+V}{45}\geq 0,
 &352\,a_{\mathbf 8_s,\mathbf{44}}&=\frac{20d_1-4d_2-11V}{90}\geq 0,\nonumber\\
 288\,a_{\mathbf 8_a,\mathbf{36}}&=\frac{V}{6}\geq 0,
 &27\,a_{\mathbf{27},\mathbf 1}&=\frac{3d_1+24d_2-8V}{360}\geq 0,\nonumber\\
 1188\,a_{\mathbf{27},\mathbf{44}}&=\frac{105d_1+111d_2+44V}{360}\geq 0,
 &360\,a_{\mathbf{10},\mathbf{36}}&=360\,a_{\overline{\mathbf{10}},\mathbf{36}}=\frac{3d_1-3d_2-V}{12}\geq 0.
 \label{eq:su3-channel-positivity}
\end{align}
These inequalities are the finite-$N$ $SU(3)\times\operatorname{Spin}(9)$ counterpart of Ref.~\cite[Eqs.~(36)--(39)]{LinZhengBFSS}.

The reduction back to the earlier $m=1$ hierarchy is now completely transparent. For a single open matrix word $(X_IX_J)^i{}_j$, the color carrier is $\mathbf 3\otimes\overline{\mathbf 3}=\mathbf 1\oplus\mathbf 8$, giving
\begin{equation}
 (X_IX_J)^i{}_j=\frac{\delta^i{}_j}{3}\Tr(X_IX_J)+(\widehat T^c)^i{}_j\Tr(\widehat T^c X_IX_J),
 \label{eq:su3-m1-open-word}
\end{equation}
where Eq.~\eqref{eq:su3-ortho-algebra} yields the exact component map
\begin{equation}
 \Tr(X_IX_J)=\delta^{ab}X_{aI}X_{bJ},\qquad
 \Tr(\widehat T^c X_IX_J)=\frac{1}{\sqrt 2}\bigl(d^{cab}+i f^{cab}\bigr)X_{aI}X_{bJ}.
 \label{eq:su3-m1-component-map}
\end{equation}
Comparing Eq.~\eqref{eq:su3-m1-component-map} with Table~\ref{tab:su3-quadratic-channel-operators}, we see that the $m=1$ truncation projects Eq.~\eqref{eq:full-color-spin-su3-x2} onto precisely the five singlet and adjoint channels,
\begin{equation}
 (\mathbf 1,\mathbf 1),\qquad (\mathbf 1,\mathbf{44}),\qquad (\mathbf 8_s,\mathbf 1),\qquad (\mathbf 8_s,\mathbf{44}),\qquad (\mathbf 8_a,\mathbf{36}),
 \label{eq:su3-m1-projection}
\end{equation}
whose Gram blocks reproduce Eqs.~\eqref{eq:finite-singlet-block}--\eqref{eq:finite-adjoint-block} in the $X^2$ sector (and leave out the four $m\geq 2$ channels $(\mathbf{27},\mathbf 1)$, $(\mathbf{27},\mathbf{44})$, $(\mathbf{10},\mathbf{36})$, and $(\overline{\mathbf{10}},\mathbf{36})$, which first arise from combining two open matrix words in $(\mathbf 1\oplus\mathbf 8)\otimes(\mathbf 1\oplus\mathbf 8)$). Even within this pure $X^4$ subproblem, the extra $m\geq 2$ inequalities in Eq.~\eqref{eq:su3-channel-positivity} yield strictly stronger analytic bounds than $m=1$ alone:
\begin{align}
 m=1\text{ only (5 channels):}\qquad
 &\frac19\leq\frac{d_2}{d_1}\leq 5,\qquad
 0\leq\frac{V}{d_1}\leq\frac{16}{9}\simeq 1.778,\nonumber\\
 \text{Full }SU(3)\times SO(9)\text{ (all 9 channels):}\qquad
 &\frac18\leq\frac{d_2}{d_1}\leq 1,\qquad
 0\leq\frac{V}{d_1}\leq\frac{123}{74}\simeq 1.662.
 \label{eq:su3-m1-bounds-vs-full}
\end{align}
In particular, positivity of the $(\mathbf{10},\mathbf{36})$ channel gives $d_2\leq d_1-V/3\leq d_1$. Combining the $(\mathbf8_s,\mathbf{44})$ and $(\mathbf{27},\mathbf1)$ inequalities lowers the upper bound on $V/d_1$ to $123/74$, while the $(\mathbf8_s,\mathbf1)$ and $(\mathbf{27},\mathbf1)$ inequalities raise the lower bound on $d_2/d_1$ to $1/8$.

For a geometric origin of the finite-rank constraint,  write $X_I=X_{aI}\widehat T^a$ in the orthonormal basis of Eq.~\eqref{eq:su3-ortho-algebra}. The $9\times9$ spatial inertia matrix is
\begin{equation}
 \mathsf I_{IJ}(x)=\Tr(X_I X_J)=(A^{\mathsf T}A)_{IJ},
 \qquad A_{aI}=X_{aI},\quad a=1,\ldots,8.
 \label{eq:su3-inertia-rank}
\end{equation}
It is positive semidefinite and has rank at most eight. Applying Cauchy--Schwarz to its nonzero eigenvalues gives
\begin{equation}
 [\operatorname{tr}_9\mathsf I(x)]^2
 \leq8\operatorname{tr}_9[\mathsf I(x)^2],
 \qquad d_1\leq8d_2,
 \label{eq:su3-inertia-bound}
\end{equation}
where $\operatorname{tr}_9$ is the spatial matrix trace and the second inequality follows by taking the coordinate expectation. This recovers the lower bound $d_2/d_1\geq1/8$ from the additional color channels. Rotational invariance instead constrains the averaged matrix, $\langle\mathsf I_{IJ}\rangle=3x_2\delta_{IJ}$, which can have rank nine. The rank restriction acts on each configuration and is carried by the fourth moments $(d_1,d_2)$.

\paragraph{Finite-norm rows and finite expectation forms.}
At a threshold bound state, a formal polynomial row need not have finite norm. We use the finite-norm screening motivated by the public finite-color construction~\cite{MichelSU2Code}. Under the factorized $2+1$ cluster asymptotic ansatz~\cite{LinYinGroundState}, assume a relative radial probability density $\rho_{2+1}(r)\sim r^{-10}$. A row with leading growth $r^e$ then requires
\begin{equation}
 \|O\Omega\|^2_{\rm tail}\sim\int^\infty dr\,r^{2e-10}<\infty,
 \qquad e<\frac92 .
 \label{eq:su3-finite-norm-test}
\end{equation}
This is an integrability test, not a virial scaling law for expectation values. The estimate $e\leq n_X+n_P/2$ is a conservative envelope: fast off-diagonal oscillators have frequency of order the cluster separation, so their coordinate and conjugate-momentum widths scale as $r^{-1/2}$ and $r^{1/2}$, respectively. The momentum conjugate to the slow separation has a different action on the asymptotic wavefunction. These assignments do not require all momenta, or the kinetic and potential expectation values, to scale with those powers.

With integer grade $d=2n_X+4n_P+3n_F=2\ell$, Level 10 has one-sided rows $d\leq10$ and Gram products $d\leq20$. Only the pure $X^5$ rows reach the dangerous leading growth in this row inventory. Their leading map is evaluated on
\begin{equation}
 X_I=r n_I H_{2+1}+\cdots,\qquad
 H_{2+1}=\operatorname{diag}(1,1,-2),\qquad\sum_I n_I^2=1 .
 \label{eq:su3-two-cluster-tail}
\end{equation}
The leading $r^5$ map has rank one in each of eighteen affected color--rotation sectors. We retain its kernels as row combinations, rather than assigning finite values to divergent diagonal moments. The same restriction is applied to scalar expectation forms before equalities are imposed. For example, for a homogeneous ten-$X$ invariant $F$, with $S=\Tr\sum_I X_I X_I$ and $F_*=S^5$, the finite combination
\begin{equation}
 \widehat F=F-\frac{F(H_{2+1}n)}{7776}F_*
 \label{eq:su3-finite-expectation-form}
\end{equation}
cancels the leading $r^{10}$ term. Under the stated cluster expansion its remainder is at most $r^8$; no finite value is assigned separately to $\vev{F_*}$. The three-cluster and overlapping hierarchical escape regions must also satisfy the finite-norm tests. Under the factorized three-cluster ansatz, uniform scaling has relative radial density $R^{-19}$ and row-norm threshold $e<9$. In a hierarchical region $r\geq Cs$, sufficient conditions for row growth $r^\alpha s^\beta$ are $\alpha<9/2$ and $\alpha+\beta<9$. The construction assumes uniform control of the factorized asymptotic expansion and the operator domains needed for the retained Ward operations. Target-form integrability alone is not taken as a proof of Ward admissibility.

\paragraph{The enlarged equality catalog.}
We impose the canonical algebra and finite-color identities together with the admitted supersymmetry Ward, Gauss, rotation, Hamiltonian-annihilator, and stationarity relations. For an admissible odd spinor source $\mathcal O_\alpha$, the supersymmetry relation has the form
\begin{equation}
 \sum_\alpha\vev{\{Q_\alpha,\mathcal O_\alpha\}}=0 .
 \label{eq:su3-admitted-ward}
\end{equation}
For the gauge-singlet, rotation-invariant zero-energy state, the remaining families can be written schematically as
\begin{equation}
 \vev{G_a A}=0,\qquad \vev{J_{IJ}B}=0,\qquad
 \vev{HC}=\vev{CH}=0,\qquad \vev{[H,D]}=0 ,
 \label{eq:su3-admitted-other-families}
\end{equation}
together with Hermitian conjugates. Here $G_a$ and $J_{IJ}$ generate color and spatial rotations, and each test operator is admitted only when the required products lie in the stated domains and their expectation forms exist. The catalog imposes these admitted relations through their supported target grades; it does not multiply an identity by an arbitrary divergent polynomial.

Auxiliary moment coordinates are eliminated jointly with the generated relations. If their affine system is $Aq+Bz+b=0$, only combinations
\begin{equation}
 YB=0,\qquad Y(Aq+b)=0
 \label{eq:su3-auxiliary-projection}
\end{equation}
are consequences involving the retained physical coordinates alone. We do not set $z=0$, drop individual terms from an equation, or assign values to undefined expectations. Operator coefficients are handled over $\mathbb Q(\ii,\sqrt2)$; after Hermitian realification the equations are reduced over $\mathbb Q(\sqrt2)$. Modular pivot selection is followed by exact reconstruction and replay of every admitted input row. The augmented equality rank is $6,294$; eliminating the auxiliary and null directions gives physical rank $6,162$.

For each displayed lower level, we instead select whole admissible equations whose canonical support lies inside that level's moment cutoff, and eliminate them independently. Equations requiring higher or excluded auxiliary moments are quarantined, not shortened by setting those moments to zero. Thus the lower curves do not inherit the Level-10 affine elimination. ``Complete decomposition'' specifies the representation coverage of the selected operator space; it does not assert that every possible finite-$N$ domain identity has been enumerated.

\begin{table}[htbp]
 \centering\small
 \caption{$SU(3)$ model sizes. The first row is quoted after fixing normalization and radius and removing invisible coordinate gauges, before the stated physical equality reduction. Consequently, subtracting the second row from the first gives the third. The lower-level systems use independently selected whole equations; Level 10 uses the enlarged admitted catalog.}
 \label{tab:su3-full-color-spin-sizes}
 \begin{tabular}{@{}lrrrr@{}}
 \toprule
 Quantity & Level 6 & Level 7 & Level 9 & Level 10\\
 \midrule
 Real coordinates before equality reduction & 53 & 146 & 1,833 & 6,650\\
 Independent physical equality rank & 39 & 124 & 1,672 & 6,162\\
 Fixed-radius free real coordinates & 14 & 22 & 161 & 488\\
 Real PSD Gram blocks & 53 & 74 & 202 & 348\\
 \bottomrule
 \end{tabular}
\end{table}

We performed separate fixed-radius minimization and maximization scans for $K$ and $r_4$. The calculations used $512$-bit arithmetic. A native normalized-gap target of $10^{-7}$ guided the selection of numerical candidates. The results reported below constitute the numerical dataset used for the two figures. Appendix~\ref{app:audit-finite} specifies the original-coordinate checks and saved-state selection.

\begin{figure}[htbp]
 \centering
 \safeincludegraphics[width=0.47\textwidth]{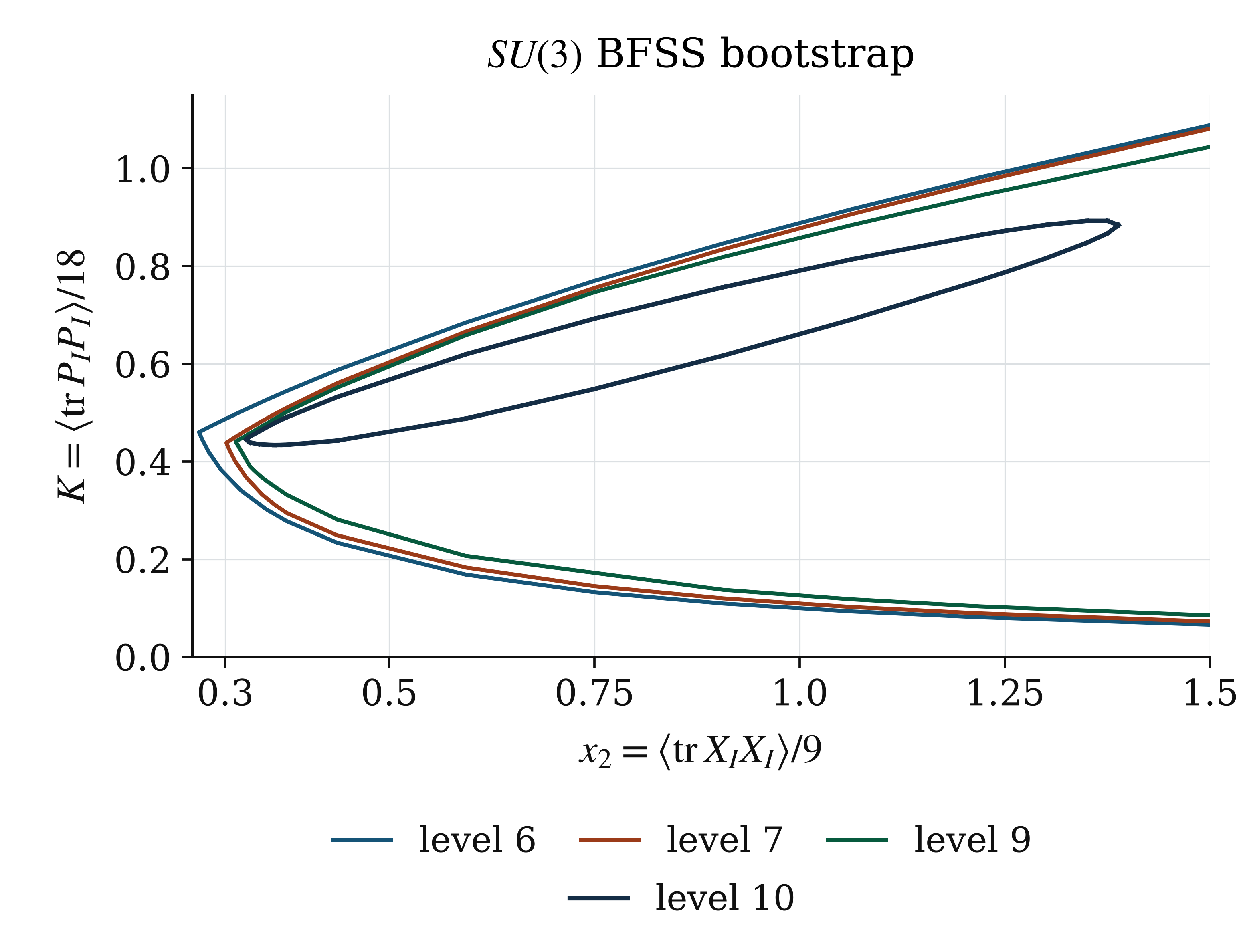}
  \safeincludegraphics[width=0.47\textwidth]{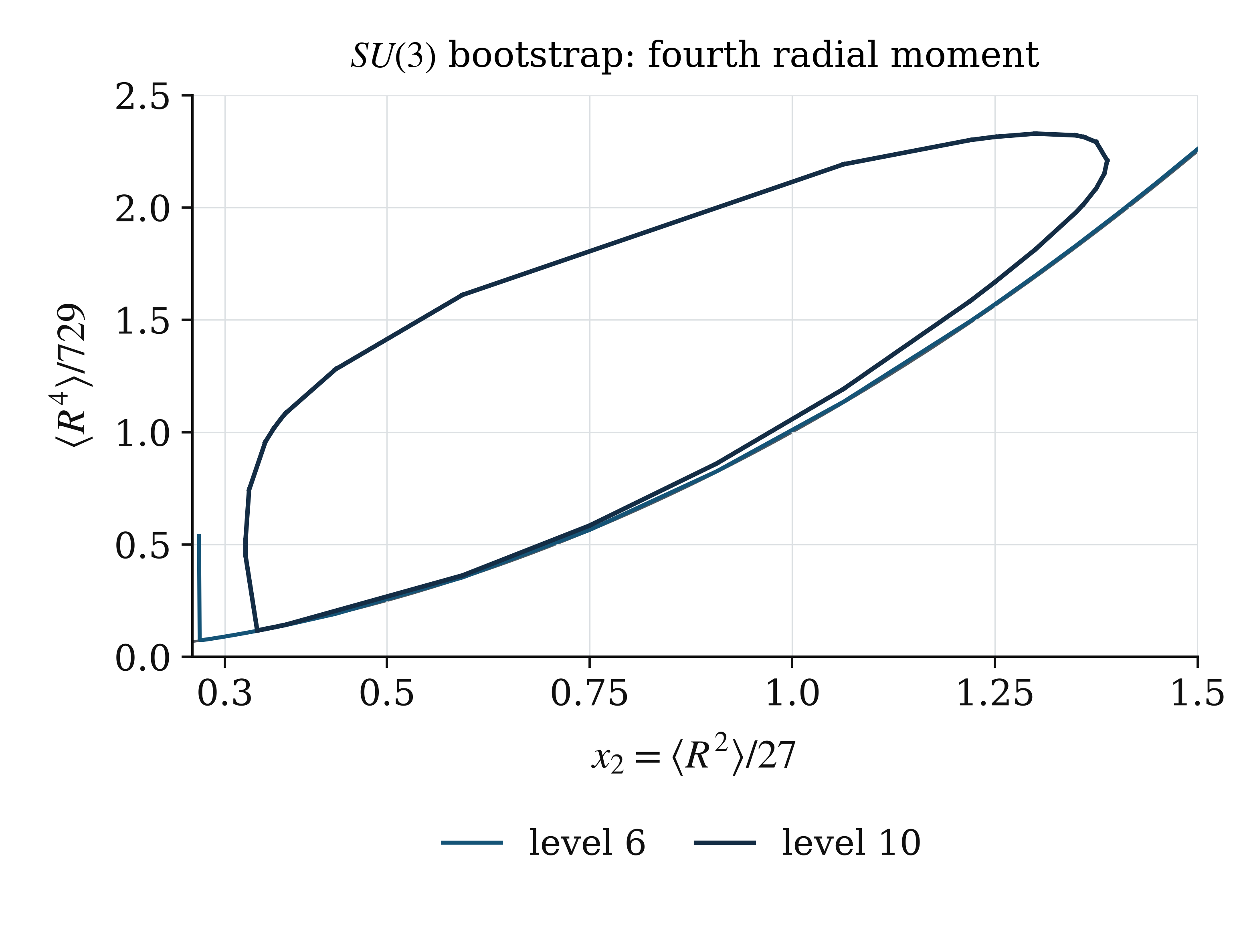}
 \caption{Left: $SU(3)$ kinetic results in the $(x_2,K)$ plane. The labels \texttt{level 6}, \texttt{level 7}, \texttt{level 9}, and \texttt{level 10} refer to the full color--rotation row spaces with the equality selections described in the text. Right: $SU(3)$ fourth radial moment, with $x_2=\vev{R^2}/27$ and vertical coordinate $r_4=\vev{R^4}/729$. The grey curve is the boundary $r_4=x_2^2$ of the elementary moment inequality. Only the Level-6 lower candidates and the closed Level-10 candidate curve are displayed.  }
 \label{fig:finite-rank-comparison}
\end{figure}

The left panel of Fig.~\ref{fig:finite-rank-comparison} presents the completed kinetic scans in the full color--rotation Level-6, Level-7, Level-9, and Level-10 spaces. The minimum-radius candidates are approximately $0.26819150$, $0.30156558$, and $0.31285218$ at Levels 6, 7, and 9. The right panel presents the fourth-moment results with $x_2=\vev{R^2}/27$ and $r_4=\vev{R^4}/729$, showing the Level-6 lower scan and the closed Level-10 candidate boundary.

At each Level-10 endpoint, both panels use the same archived primal vector. The left endpoint gives
\begin{equation}
 x_{2,\min}^{\rm cand}\simeq0.325513,\qquad
 K_{\rm left}^{\rm cand}\simeq0.445103,\qquad
 r_{4,\rm left}^{\rm cand}\simeq0.452740 .
 \label{eq:su3-left-candidate}
\end{equation}
The right endpoint gives
\begin{equation}
 x_{2,\max}^{\rm cand}\simeq1.388529,\qquad
 K_{\rm right}^{\rm cand}\simeq0.884009,\qquad
 r_{4,\rm right}^{\rm cand}\simeq2.209435 .
 \label{eq:su3-right-candidate}
\end{equation}

\section[Membrane polarization and dynamical response of the BFSS supergraviton]{Membrane polarization and dynamical response\\of the BFSS supergraviton}
\label{sec:gefree}
\begingroup
\setlength{\emergencystretch}{2em}

In Matrix theory the $SU(2)$ threshold bound state describes the relative degrees of freedom of two D0-branes in a single supergraviton carrying two units of longitudinal momentum~\cite{BFSS,SanjurjoZikopoulosSU2}. A weak four-form flux polarizes this state. Once the flux has switched off, the absorbed energy can remain in a stable internal excitation or appear as relative motion of two outgoing D0-branes. We determine which supermultiplets the current excites and how the pulse duration controls these two possibilities.

We take $|\Omega\rangle$ to be a normalized, $SO(9)$-invariant zero-energy state of gauged BFSS. The equal-time reduction in Sec.~\ref{sec:gefree-operator} uses $SU(2)$ color identities. The spectral sum rules and pulse bounds apply at finite $N$ whenever the indicated moments exist. We use the same dimensionless matrices $X_I,\psi_\alpha$ and Clifford matrices $\Gamma^I$ as in Eq.~\eqref{eq:Hamiltonian}: $I,J,K=1,\ldots,9$, $\alpha,\beta=1,\ldots,16$, $\{\Gamma^I,\Gamma^J\}=2\delta^{IJ}$, and $\Gamma^{IJK}=\Gamma^{[I}\Gamma^J\Gamma^{K]}$ with unit-weight antisymmetrization. Using the ordinary color trace $\Tr=N\tr$, define the complete current and its two components by
\begin{equation}
 \begin{aligned}
 \mathcal O_{IJK}&=\widehat J_{IJK}-\frac18F_{\psi,IJK},\\
 \widehat J_{IJK}&=-\ii\Tr([X_I,X_J]X_K),\\
 F_{\psi,IJK}&=\ii\Tr\!\left(\psi_\alpha(\Gamma^{IJK})_{\alpha\beta}\psi_\beta\right).
 \end{aligned}
 \label{eq:eik-complete-current}
\end{equation}
For a fixed component we take $(I,J,K)=(1,2,3)$ and suppress these indices, so $\mathcal O=\mathcal O_{123}$, $\widehat J=\widehat J_{123}$, and $F_\psi=F_{\psi,123}$. The symbol $F_\psi$ denotes a fermion bilinear; the spacetime four-form field strength below is $F_4=\dd C_3$. The bosonic zeroth spectral moment is
\begin{equation}
 s_0=\langle\Omega|\widehat J^2|\Omega\rangle
 =\|\widehat J|\Omega\rangle\|^2\geq0.
 \label{eq:eik-source-2}
\end{equation}
The complete current enters the coupling to the supergravity three-form~\cite{TVRMultipleD0}. 

\subsection{Membrane dipole fluctuations in the \texorpdfstring{$SU(2)$}{SU(2)} ground state}
\label{sec:gefree-operator}

\paragraph{DLCQ coordinates and the complete membrane dipole.}\label{sec:eik-light-cone-coordinates-source-charge-and-probe-coupling}
We work directly in eleven-dimensional light-cone coordinates. The null circle and the asymptotic metric are
\begin{equation}
 \begin{gathered}
 \dd s_{11}^2=-2\dd x^+\dd x^-+\sum_{I=1}^9(\dd Y^I)^2,\\
 x^-\sim x^-+2\pi R_-,\qquad P^+=\frac{N}{R_-}.
 \end{gathered}
 \label{eq:eik-source-35}
\end{equation}
The physical evolution time is $x^+$, and $P^-$ is its Hamiltonian. This is the DLCQ identification underlying Matrix theory~\cite{SenDLCQ,SeibergDLCQ}. All prescribed fields below are independent of $x^-$, so the fixed-$P^+$ sector is preserved. We factor out the center-of-mass sector and study the interacting $SU(N)$ state, specializing the numerical example to $N=2$. All response functions below use this light-cone time.

For clarity, we restore the length and energy units before returning to the same dimensionless variables as in Eq.~\eqref{eq:Hamiltonian}. Write $\kappa=2\pi\ell_p^3$, with $\ell_p$ the eleven-dimensional Planck length, and normalize physical matrix positions and canonical fermions by
\begin{equation*}
 L_*=(N\kappa)^{1/3},\qquad E_*=\frac{NR_-}{L_*^2},\qquad
 Y^I=L_*X_I,\qquad \chi_\alpha=\sqrt N\,\psi_\alpha,\qquad t=E_*x^+.
\end{equation*}
These choices turn the flat-space kinetic terms
\begin{equation*}
 \int\dd x^+\Tr\!\left[\frac{(D_+Y)^2}{2R_-}
 +\frac{R_-}{4\kappa^2}[Y^I,Y^J]^2
 +\frac{\ii}{2}\chi_\alpha D_+\chi_\alpha+\cdots\right]
\end{equation*}
into the $N\Tr=N^2\tr$ normalization, with canonical brackets proportional to $1/N$. In particular, $P^-=E_*H$. A dimensionless frequency $\omega$ corresponds to physical frequency $E_*\omega$, and temperature remains denoted by $T$.

To leading order in a weak background and its multipole expansion, the current dictionary gives~\cite{MatrixTheoryCurrents,TVRMultipleD0}
\begin{equation}
 \begin{aligned}
 S_{\rm weak}=\int\dd x^+\sum_{n_{\rm mp}\geq0}\frac1{n_{\rm mp}!}\Bigl[
 &\frac12\partial_{K_1}\cdots\partial_{K_{n_{\rm mp}}}h_{MN}\,
 T^{MN(K_1\cdots K_{n_{\rm mp}})}\\
 &+\partial_{K_1}\cdots\partial_{K_{n_{\rm mp}}}C_{MNP}\,
 J^{MNP(K_1\cdots K_{n_{\rm mp}})}+\cdots\Bigr].
 \end{aligned}
 \label{eq:eik-rev-weak}
\end{equation}
Here $h_{MN}=g_{MN}-\eta_{MN}$ is the weak metric perturbation, and $T^{MN(K_1\cdots K_{n_{\rm mp}})}$ is the corresponding multipole moment of the Matrix-theory stress tensor. Indices $M,N,P\in\{+,-,1,\ldots,9\}$; the membrane current convention absorbs the factorial in the antisymmetric tensor contraction. Its first transverse moment, in the physical units just defined, is
\begin{equation}
 \begin{aligned}
 J^{+IJ(K)}
 &=\frac{\ii}{6\kappa}\Tr([Y^I,Y^J]Y^K)
 +\frac{\ii}{48}\Tr\!\left(\chi_\alpha(\Gamma^{IJK})_{\alpha\beta}\chi_\beta\right)=-\frac N6\mathcal O_{IJK}.
 \end{aligned}
 \label{eq:eik-rev-current}
\end{equation}
Thus the bosonic and fermionic terms in Eq.~\eqref{eq:eik-complete-current} are sourced together. For a finite-rank block, $\Tr[Y^I,Y^J]=0$; the leading three-form coupling is consequently the dipole moment in Eq.~\eqref{eq:eik-rev-current}.

The gauge-invariant field strength is
\begin{equation*}
 F_{+IJK}=\partial_+C_{IJK}-\partial_I C_{+JK}
 +\partial_J C_{+IK}-\partial_K C_{+IJ}.
\end{equation*}
For a spatially uniform component $F_{+123}=\mu(x^+)$, a convenient gauge is $C_{+IJ}=-(\mu/3)\epsilon_{IJK}Y^K$ for $I,J,K\in\{1,2,3\}$, with the remaining components zero and $\epsilon_{123}=1$. Summing the antisymmetric indices in Eq.~\eqref{eq:eik-rev-weak} then gives
\begin{equation}
 \begin{aligned}
 \Delta S_3&=N\int\dd x^+\,\mu(x^+)\mathcal O
             =\int\dd t\,j(t)\mathcal O,\\
 j(t)&=\frac{N}{E_*}\mu(t/E_*),\qquad H_1(t)=-j(t)\mathcal O.
 \end{aligned}
 \label{eq:eik-physical-coupling}
\end{equation}
In this gauge $C_{IJK}=0$, and $F_4=\dd C_3$ gives the time-dependent null flux. Reversing the flux orientation changes $j$ to $-j$ and leaves the quadratic response unchanged. The normalized-trace bosonic current is $J_{IJK}=\widehat J_{IJK}/N$. Both pieces of $\mathcal O_{IJK}$ belong to the same 84-dimensional $SO(9)$ three-form, and their one-point functions vanish in $|\Omega\rangle$. 

\paragraph{Analytic bound.}\label{sec:eik-bosonic-current-and-its-static-upper-bound}
The moment $s_0$ in Eq.~\eqref{eq:eik-source-2} is the expectation of the square of a fixed three-form component. Its proof uses the static equalities, finite-rank color reductions, and Gram-matrix positivity. Products of traces remain independent moments at finite rank. The resulting bound is independent of the radius and follows entirely from the static ground-state relations.

For operators in a fixed representation channel, define
\begin{equation}
G_{ab}=\langle\Omega|O_a^\dagger O_b|\Omega\rangle,\qquad
z^\dagger Gz=\left\|\sum_bz_bO_b|\Omega\rangle\right\|^2\ge0.
 \label{eq:eik-gram}
\end{equation}
We use the realification and row ordering of Eq.~\eqref{eq:static-block-realification}: all real rows precede the imaginary rows.

Let \(M_k\) denote the symmetric realified block with one-based index \(k\) in our Level-7 static operator list. The proof uses six blocks from this static model, summarized in Table~\ref{tab:eik-bosonic-gram}.

\begin{table}[htbp]
\centering
\caption{Realified Gram blocks used in the bosonic certificate.}
\label{tab:eik-bosonic-gram}
\begin{tabular}{@{}lllr@{}}
\toprule
Block & $SO(9)$ representation & Color sector & Real dimension \\
\midrule
\(M_5\) & 36, antisymmetric two-tensor & Singlet & 8 \\
\(M_{13}\) & 1, scalar & Adjoint & 10 \\
\(M_{15}\) & 16, spinor & Adjoint & 22 \\
\(M_{17}\) & 36, antisymmetric two-tensor & Adjoint & 8 \\
\(M_{18}\) & 128, gamma-traceless vector-spinor & Adjoint & 20 \\
\(M_{20}\) & 84, three-form & Adjoint & 4 \\
\bottomrule
\end{tabular}
\end{table}

\paragraph{Ordered operator bases for the current identities.}
For a word $w=A_1\cdots A_n$ and representation $R$, the projection used here is
\begin{equation}
 [w]_{R,a;\mu}=\sum_{i_1\cdots i_n}C^{R,a}_{\mu;i_1\cdots i_n}
 (A_1)_{i_1}\cdots(A_n)_{i_n}.
 \label{eq:current-cg-convention}
\end{equation}
The tensors $C^{R,a}$ are the fixed invariant tensors in
$\operatorname{Inv}(R\otimes R_{A_1}\otimes\cdots\otimes R_{A_n})$,
with representation indices contracted using the invariant Hermitian metrics.
The accompanying exact tensor file specifies every component and multiplicity ordering.
In its unitary weight basis, the two-spinor vector and two-form tensors obey
$\sum_{\mu\alpha\beta}|C^{\mathbf9}_{\mu;\alpha\beta}|^2=144$ and
$\sum_{\mu\alpha\beta}|C^{\mathbf{36}}_{\mu;\alpha\beta}|^2=288$.
These conventions also fix the diagonal norms of the two-fermion rows in the conditioned quench calculation of Appendix~\ref{app:audit-quench}.
The ordered lists in Table~\ref{tab:current-ordered-bases} define the complex rows.
Their singlet and adjoint quadratic forms are Eqs.~\eqref{eq:finite-singlet-block}--\eqref{eq:finite-adjoint-block},
followed by Eq.~\eqref{eq:static-block-realification}, with real rows first.
Thus a complex block of order $n$ has realified row order
$(\Re O_1,\ldots,\Re O_n,\Im O_1,\ldots,\Im O_n)$.
For example, row 5 of $M_{13}$ is the real row of $[\psi\psi]_{\mathbf1,1}$,
and entries $(9,13)$ of $M_{15}$ pair real row 9 with imaginary row 2.

\begin{table}[htbp]
\centering\footnotesize
\caption{Ordered complex operator lists underlying the realified matrices in the bosonic current proof. $R$ is the representation specified in Table~\ref{tab:eik-bosonic-gram}; the subscript after $R$ labels its multiplicity.}
\label{tab:current-ordered-bases}
\begin{tabular}{@{}ll>{\raggedright\arraybackslash}p{12.8cm}@{}}\toprule
Matrix & Color & Ordered complex rows\\\midrule
$M_{5}$ & singlet & $\{[X X]_{R,1},\allowbreak [X \widetilde P]_{R,1},\allowbreak [\widetilde P X]_{R,1},\allowbreak [\psi \psi]_{R,1}\}$\\
$M_{13}$ & adjoint & $\{\mathbf1,\allowbreak [X X]_{R,1},\allowbreak [X \widetilde P]_{R,1},\allowbreak [\widetilde P X]_{R,1},\allowbreak [\psi \psi]_{R,1}\}$\\
$M_{15}$ & adjoint & $\{[\psi]_{R,1},\allowbreak [X \psi]_{R,1},\allowbreak [\widetilde P \psi]_{R,1},\allowbreak [\psi X]_{R,1},\allowbreak [\psi \widetilde P]_{R,1},\allowbreak [X X \psi]_{R,1},\allowbreak [X X \psi]_{R,2},\allowbreak [X \psi X]_{R,1},\allowbreak [X \psi X]_{R,2},\allowbreak [\psi X X]_{R,1},\allowbreak [\psi X X]_{R,2}\}$\\
$M_{17}$ & adjoint & $\{[X X]_{R,1},\allowbreak [X \widetilde P]_{R,1},\allowbreak [\widetilde P X]_{R,1},\allowbreak [\psi \psi]_{R,1}\}$\\
$M_{18}$ & adjoint & $\{[X \psi]_{R,1},\allowbreak [\widetilde P \psi]_{R,1},\allowbreak [\psi X]_{R,1},\allowbreak [\psi \widetilde P]_{R,1},\allowbreak [X X \psi]_{R,1},\allowbreak [X X \psi]_{R,2},\allowbreak [X \psi X]_{R,1},\allowbreak [X \psi X]_{R,2},\allowbreak [\psi X X]_{R,1},\allowbreak [\psi X X]_{R,2}\}$\\
$M_{20}$ & adjoint & $\{[\psi \psi]_{R,1},\allowbreak [X X X]_{R,1}\}$\\
\bottomrule\end{tabular}
\end{table}

The entry \((M_{13})_{55}\) is the squared norm of a projected fermion bilinear in the $SO(9)$-scalar channel, with the Clebsch--Gordan normalization of the Level-7 assembly. It is distinct from the 84-component fermionic three-form current discussed below. Contracting the color indices in $O^\dagger O$ gives a gauge-invariant positive norm for each colored operator.

Define two eight-dimensional real vectors,
\begin{equation}
v=(0,-1,1,-1/\sqrt2,0,0,0,0)^{\mathsf T},\qquad
\boldsymbol e_2=(0,1,0,0,0,0,0,0)^{\mathsf T}.
 \label{eq:eik-source-14}
\end{equation}
The static equalities imply the following five identities exactly:
\begin{equation}
v^{\mathsf T}(M_5+M_{17})v=0,
 \label{eq:eik-source-15}
\end{equation}
\begin{equation}
(M_{15})_{99}=0,\qquad (M_{18})_{77}=0,\qquad (M_{20})_{22}=0,
 \label{eq:eik-source-16}
\end{equation}
\begin{equation}
\begin{aligned}
(M_{13})_{55}-384\left(\frac1{16}-s_0\right)
={}&-\frac83\boldsymbol e_2^{\mathsf T}(M_5+M_{17})v
+\frac49(M_{15})_{9,13}\\
&+\frac4{7\sqrt3}(M_{18})_{7,11}
+\frac4{21\sqrt3}(M_{20})_{2,3}.
\end{aligned}
 \label{eq:eik-source-17}
\end{equation}
They are reconstructed linear combinations of the ground-state equalities. The coefficients are rational numbers multiplied by square roots of rational numbers. The five combinations use respectively 84, 59, 59, 2, and 109 nonzero equality coefficients. 

Positivity supplies the remaining step. For any real symmetric \(M\succeq0\),
\begin{equation}
u^{\mathsf T}Mu=\|M^{1/2}u\|^2=0\ \Longrightarrow\ Mu=0,
\qquad |M_{ij}|^2\le M_{ii}M_{jj}.
 \label{eq:eik-source-19}
\end{equation}
Applying the first statement to Eq.~\eqref{eq:eik-source-15} eliminates the first term on the right of Eq.~\eqref{eq:eik-source-17}. In fact, each summand is nonnegative, so \(M_5v=M_{17}v=0\) separately. The second statement makes the rows and columns with the zero diagonal entries in Eq.~\eqref{eq:eik-source-16} vanish, and hence
\begin{equation}
(M_{15})_{9,13}=(M_{18})_{7,11}=(M_{20})_{2,3}=0.
 \label{eq:eik-source-20}
\end{equation}
All cross terms in Eq.~\eqref{eq:eik-source-17} disappear. We obtain
\begin{equation}
0\le(M_{13})_{55}=24-384s_0,
\qquad 0\le s_0\le 0.0625.
 \label{eq:eik-bosonic-certificate}
\end{equation}
The integers 24 and 384 follow from exact combinations of the operator identities. 

\paragraph{Comparison with the published Level-14 interval.}
We use the independently reported ground-state moment intervals of Bajaj and Lin~\cite{BajajLinSU2}. Their Table~2 compares nine numerical wavefunction moments with Level-14 bootstrap intervals. The published intervals provide external numerical input for the response estimates in this section. The wavefunction values supply central estimates.

The same single-component moment $s_0$ in Eq.~\eqref{eq:eik-source-2} can be constrained more tightly using the external higher-level result. Write $X_I=x_I^a\sigma_a/\sqrt2$ and $M_{ab}=\sum_{I=1}^9 x_I^a x_I^b$. The equal-time color algebra and the Cauchy--Binet identity give
\begin{equation}
 \widehat J_{IJK}=\sqrt2\,\epsilon_{abc}x_I^a x_J^b x_K^c,
 \qquad \sum_{I<J<K}\widehat J_{IJK}^{\,2}=2\det M,
 \qquad s_0=\frac{\langle\det M\rangle}{42}.
 \label{eq:eik-current-detM}
\end{equation}
Rotational invariance gives equal variance to all 84 independent components. If $u_1,u_2,u_3$ are the singular values of the $9\times3$ matrix $(x_I^a)$, then $\det M=u_1^2u_2^2u_3^2$. A rank-two configuration can have nonzero commutator energy while every scalar triple product in Eq.~\eqref{eq:eik-current-detM} vanishes. The dipole variance therefore probes configurations spanning all three color directions~\cite{MuramatsuResponse}. It measures a fluctuation in a rotational singlet with zero net membrane charge. The same observable is sensitive both to a fuzzy sphere and to anisotropic rank-three configurations.

Bajaj and Lin~\cite{BajajLinSU2} use $g_{\rm YM}=1$. Denote their position matrices by $X_{\rm BL}$. Our dimensionless variables at $\lambda_{\rm tH}=N g_{\rm YM}^2=1$ obey $X=2^{-1/3}X_{\rm BL}$ for $N=2$, so that $\det M=\tfrac14\det M_{\rm BL}$. Consequently,
\begin{equation}
 s_0=\frac{\langle\det M_{\rm BL}\rangle}{168},\qquad
 \langle J_{123}^2\rangle=\frac{s_0}{4}.
 \label{eq:eik-literature-conversion}
\end{equation}
Using $\langle\det M_{\rm BL}\rangle\in[9.9790178,9.9791790]$ gives
\begin{equation}
s_0\in[0.059398915,\,0.059399875].
 \label{eq:eik-literature-bosonic-interval}
\end{equation}
These converted intervals inherit the numerical status of the published bootstrap calculation.

\paragraph{The fermion contribution to the dipole.}

For the current in Eq.~\eqref{eq:eik-complete-current}, let \(s_F=\langle F_\psi^2\rangle\) and \(m_{\widehat J F_\psi}=\langle\widehat J F_\psi\rangle\). The mixed moment is real because the equal-time coordinates commute with the fermions. In this subsection all expectation values are taken in \(|\Omega\rangle\).

The conversion to the complete current uses the bosonic, fermionic, and mixed moments of the same zero-energy state. We augment the Level-7 static model by a three-form source space whose norms extend through weighted level 8. This is a source-specific extension, with ordered complex rows $\{[\psi \psi]_{R,1},\allowbreak [X X X]_{R,1},\allowbreak [X X \widetilde P]_{R,1},\allowbreak [X \widetilde P X]_{R,1},\allowbreak [\widetilde P X X]_{R,1},\allowbreak [X \psi \psi]_{R,1},\allowbreak [X \psi \psi]_{R,2}\}$. Here $R=\mathbf{84}$ and the projection convention is Eq.~\eqref{eq:current-cg-convention}. The realification of its color-adjoint Gram matrix is denoted by $M_{63}$; the ordered rows above fix its definition. For $SU(2)$, the adjoint part of the first row $[\psi\psi]_{\mathbf{84},1}$ vanishes by the CAR and the traceless color projection, so the corresponding realified rows and columns (1 and 8) are zero. In particular, \((M_{63})_{11}=0\).

The static equalities, together with the row relations forced by zero Gram norms, reduce the adjoint norm to
\begin{equation}
(M_{63})_{11}=\frac{21}{2}+2016s_0-\frac{63}{4}s_F.
 \label{eq:eik-adjoint-norm}
\end{equation}
Setting this norm to zero fixes \(s_F\) in terms of \(s_0\). The same retained ground-state system fixes the mixed moment. The resulting two relations are
\begin{equation}
s_F=\frac23+128s_0,\qquad m_{\widehat J F_\psi}=-\frac1{12}.
 \label{eq:eik-joint-moments}
\end{equation}

Substitution of Eq.~\eqref{eq:eik-joint-moments} into the complete current variance gives
\begin{equation}
\langle\mathcal O^2\rangle
=s_0+\frac1{48}+\frac1{64}\left(\frac23+128s_0\right)
=3s_0+\frac1{32}.
 \label{eq:eik-variance-reduction}
\end{equation}

Our static certificate in Eq.~\eqref{eq:eik-bosonic-certificate} already gives a bound on the complete current without using the published interval:
\begin{equation}
\frac1{32}\le V_O\equiv\langle\mathcal O^2\rangle\le\frac7{32}.
\label{eq:eik-joint-bootstrap-certificate}
\end{equation}

Applying the sharper external interval in Eq.~\eqref{eq:eik-literature-bosonic-interval} to the same increasing affine function instead yields
\begin{equation}
V_O\equiv\langle\mathcal O^2\rangle
 \in[0.209446745,\,0.209449625].
 \label{eq:eik-joint-certificate}
\end{equation}
For comparison, the wavefunction estimate $\langle\det M_{\rm BL}\rangle\simeq9.979125$ in Ref.~\cite{BajajLinSU2} gives $s_0\simeq0.05939955$ and $V_O\simeq0.20944866$. We use the bootstrap column of their Table~2 for the intervals below. The determinant moment thus fixes the total transition strength $V_O=\|\mathcal O|\Omega\rangle\|^2$ of one flux polarization. For an impulse of integrated strength $\mathcal A$, the probability to leave the ground state at quadratic order is $\mathcal A^2 V_O$ (Sec.~\ref{sec:eikonal-probe-example}). Resolving the final state requires the supermultiplet content of this vector.

\subsection{Supersymmetric sum rules and polarizability at finite \texorpdfstring{$N$}{N}}
\label{sec:eik-fermionic-current-and-the-combined-variance-bound}

We now allow arbitrary finite $N$ and assume finite $x_2$, $K$ and $V_O$. We use the ground-state identities on the common quadratic-form domain. Let $\dd\mathsf P_H(\omega)$ be the spectral measure of $H$, and define
\begin{equation}
 \begin{aligned}
 \dd\rho_O(\omega)&=\langle\Omega|\mathcal O\,\dd\mathsf P_H(\omega)\,\mathcal O|\Omega\rangle,\\
 V_O&=\int_{[0,\infty)}\dd\rho_O(\omega),\qquad
 S_O:=s_1[\mathcal O]=\int_{[0,\infty)}\omega\,\dd\rho_O(\omega).
 \end{aligned}
 \label{eq:current-general-spectral-moments}
\end{equation}
The symbol $s_0$ in Eq.~\eqref{eq:eik-source-2} refers to the bosonic component alone. The energy-weighted sum rule for the complete current is $S_O=\tfrac12\langle[\mathcal O,[H,\mathcal O]]\rangle$. Since $[H,\widehat J]=[H_K,\widehat J]$ involves only $X,P$ and $[H,F_\psi]=[H_F,F_\psi]$ only $X,\psi$, both mixed double commutators vanish. Thus
\begin{equation}
 \langle\Omega|\widehat J H F_\psi + F_\psi H\widehat J|\Omega\rangle=0 .
\end{equation}
The interference term contributes to the equal-time norm but integrates to zero in the energy-weighted sum.

For the bosonic part, we have
\begin{equation}
 [\widehat J,[H_K,\widehat J]]
 =-\frac1N\Tr\!\left([X_1,X_2]^2+[X_2,X_3]^2+[X_3,X_1]^2\right).
 \label{eq:current-bosonic-fsum-operator}
\end{equation}
Combining the stationary virial identity~\eqref{eq:energy-temperature-virial} with $\langle H\rangle=0$ gives $\langle H_V\rangle=\langle H_K\rangle=9N^2K$, and $SO(9)$ invariance therefore fixes $-\langle\Tr[X_1,X_2]^2\rangle=NK/2$. Consequently $s_1[\widehat J]=3K/4$.

For the fermionic term, write $F_\psi=\tfrac12\psi^T\mathcal F\psi$ and $H_F=\sum_I H_{F,I}=\tfrac12\sum_I\psi^T\mathcal H_I\psi$, where
\[
 \mathcal F=2\ii\,\mathbf 1_{\rm adj}\otimes\Gamma^{123},\qquad
 \mathcal H_I=-\ii N M_I\otimes\Gamma^I,\qquad
 (M_I)_{ab}=f^{acb}x_I^c .
\]
The product $\Gamma^{123}$ commutes with $\Gamma^I$ for $I=1,2,3$ and anticommutes for $I=4,\ldots,9$. Since $(\Gamma^{123})^2=-\mathbf1_{16}$, the double commutator $[\Gamma^{123},[\Gamma^{123},\Gamma^I]]$ equals $-4\Gamma^I$ in the latter six directions. The canonical anticommutators then give
\begin{equation}
 [F_\psi,[H_F,F_\psi]]=-\frac{16}{N^2}\sum_{I=4}^9 H_{F,I}.
 \label{eq:current-fermionic-fsum-operator}
\end{equation}
Since $\langle H_F\rangle=-18N^2K$, this yields $s_1[F_\psi]=96K$. Thus
\begin{equation}
 S_O=s_1[\widehat J]+\frac1{64}s_1[F_\psi]
       =\frac34K+\frac32K=\frac94K.
 \label{eq:current-general-fsum}
\end{equation}
The fermion bilinear supplies two thirds of the energy-weighted strength at every finite rank.

\paragraph{Inverse-energy moments from the BMN supercharges.}
At constant dimensionless source $j=N\widehat\mu$, the BMN deformation~\cite{BMNPlaneWave} in our conventions is
\begin{equation}
 \begin{aligned}
 H_j&=H-j\mathcal O+j^2\mathcal Q,\\
 \mathcal Q&=\frac1{2N}\Tr\!\left[\frac19\sum_{a=1}^3X_a^2
                          +\frac1{36}\sum_{b=4}^9X_b^2\right],
 \qquad \langle\mathcal Q\rangle=\frac{x_2}{4}.
 \end{aligned}
 \label{eq:current-bmn-positive-family}
\end{equation}
Its Hermitian supercharges are $Q_\alpha(j)=Q_\alpha+j\mathcal R_\alpha$, with
\begin{equation}
 \mathcal R_\alpha=-\Tr\!\left[
 \left(\frac13\sum_{a=1}^3X_a\Gamma^a+
       \frac16\sum_{b=4}^9X_b\Gamma^b\right)
       \Gamma^{123}\psi\right]_\alpha.
 \label{eq:current-bmn-supercharge-slope}
\end{equation}
On the gauge-singlet quadratic-form domain, tracing the superalgebra over its sixteen spinor components removes the rotation terms and gives
\begin{equation}
 H_j=\frac1{16}\sum_\alpha Q_\alpha(j)^2\succeq0,
 \quad -\mathcal O=\frac1{16}\sum_\alpha\{Q_\alpha,\mathcal R_\alpha\},
 \quad \mathcal Q=\frac1{16}\sum_\alpha\mathcal R_\alpha^2.
 \label{eq:current-bmn-squares}
\end{equation}

The quadrupole relation derived in Ref.~\cite{MuramatsuResponse} can be seen directly in the present conventions. Define
\begin{equation}
 \mathcal W=\frac16\Tr\sum_{a=1}^3X_a^2
           -\frac1{12}\Tr\sum_{b=4}^9X_b^2,
 \qquad G=\Gamma^{123}.
 \label{eq:current-quadrupole-generator}
\end{equation}
The weights of $\mathcal W$ sum to zero, so it is a component of the $SO(9)$ symmetric-traceless representation $\mathbf{44}$ and $\langle\mathcal W\rangle=0$. The canonical brackets give the infinitesimal BMN mass-flow relation~\cite{ChangEtAlBMNMassFlow}
\begin{equation}
 \mathcal R_\alpha=\ii G_{\alpha\beta}[\mathcal W,Q_\beta].
 \label{eq:current-quadrupole-mass-flow}
\end{equation}
For a fixed $\alpha$, set $Q'_\alpha=\sum_\beta G_{\alpha\beta}Q_\beta$. Since $G^T=-G$, $GG^T=\mathbf1$, and $G_{\alpha\alpha}=0$, the physical BFSS superalgebra implies
\begin{equation}
 Q_\alpha^2=(Q'_\alpha)^2=H,\qquad
 \{Q_\alpha,Q'_\alpha\}=0.
 \label{eq:current-quadrupole-clifford}
\end{equation}
The rotation terms in the linear BMN superalgebra annihilate the $SO(9)$-singlet ground state. Equations~\eqref{eq:current-bmn-supercharge-slope} and \eqref{eq:current-quadrupole-mass-flow} then give
\begin{equation}
 Q_\alpha\mathcal R_\alpha|\Omega\rangle=-\mathcal O|\Omega\rangle,
 \qquad
 \mathcal O|\Omega\rangle=\ii Q_\alpha Q'_\alpha\mathcal W|\Omega\rangle.
 \label{eq:current-quadrupole-state-identity}
\end{equation}
On the positive-energy subspace, $\mathsf U_\alpha=\ii Q_\alpha Q'_\alpha/H$ is a Hermitian unitary commuting with $H$. Applying this relation first in a finite positive-energy spectral window yields
\begin{equation}
 \dd\rho_O(\omega)=\omega^2\dd\rho_W(\omega),\qquad\omega>0,
 \quad
 \dd\rho_W=\langle\Omega|\mathcal W\,\dd\mathsf P_H\,\mathcal W|\Omega\rangle.
 \label{eq:current-quadrupole-spectral-identity}
\end{equation}
Finite $\langle\mathcal W^2\rangle$ and the common supercharge graph domain allow the spectral windows to exhaust $(0,\infty)$. Consequently,
\begin{equation}
 B_O=s_{-1}[\mathcal O]=\langle\mathcal W H\mathcal W\rangle=\frac{x_2}{4},
 \qquad
 T_O:=s_{-2}[\mathcal O]
 =\|\mathsf P_{H>0}\mathcal W\Omega\|^2\leq\langle\mathcal W^2\rangle.
 \label{eq:current-inverse-moment-sumrules}
\end{equation}

The first equality also follows directly from the bosonic sum rule: writing $\mathcal W=\sum_Iw_I\Tr X_I^2$, one has $\sum_Iw_I^2=1/8$ and
\begin{equation}
 \frac12\langle[\mathcal W,[H,\mathcal W]]\rangle
 =\frac2N\sum_Iw_I^2\langle\Tr X_I^2\rangle=\frac{x_2}{4}.
 \label{eq:current-quadrupole-fsum}
\end{equation}

\paragraph{Superspin selected by the current.}
Equation~\eqref{eq:current-quadrupole-state-identity} also identifies which members of a positive-energy supermultiplet carry the response. In a bounded spectral interval $I$ separated from zero, the operators $q_\alpha=H^{-1/2}Q_\alpha$ generate a Clifford algebra. Write the physical Hilbert space in the interval as~\cite[Sec.~3.1]{BajajLinSU2}
\begin{equation*}
 \mathcal H_I=S\otimes\mathcal M_I,\qquad
 S=\mathbf{44}\oplus\mathbf{84}\oplus\mathbf{128}.
\end{equation*}
The $q_\alpha$ act on $S$ alone. Rotations act on both factors. Each irreducible $\operatorname{Spin}(9)$ representation $R$ in the multiplicity space $\mathcal M_I$ labels a superspin. The total rotation representation $J$ therefore need not coincide with $R$.

Consider the highest-weight quadrupole $Z=\Tr[(X_1+\ii X_2)^2]$ and $v=\mathsf P_H(I)Z|\Omega\rangle$. Under rotations in the $12$ plane, $Z$ has weight $2$. Each of the eight complex supercharges $Q^{(+)}$ of weight $+1/2$ gives a commutator $[Q^{(+)},Z]$ linear in $\Tr(X_i\psi_\beta)$. Such operators have weight at most $3/2$, whereas the commutator would have weight $5/2$. It vanishes. Since $Q_\alpha|\Omega\rangle=0$, all eight $q^{(+)}$ annihilate $v$.

In $S$ these eight Clifford generators act as fermion creation operators. Their common kernel is the fully occupied line, the highest-weight line of the $\mathbf{44}$ with weight $(2,0,0,0)$. Thus a nonzero $v$ factors as $|\mathbf{44},{\rm hw}\rangle_S\otimes|\mu\rangle$. The total raising operators annihilate $v$, and their $S$ parts already annihilate the first factor. Hence $|\mu\rangle$ is a highest-weight vector of weight zero and has $R=\mathbf1$. Rotating $Z$ spans the quadrupole representation containing $\mathcal W$. Acting with $\mathsf U_\alpha$ preserves the superspin, so for every such $I$,
\begin{equation}
 \mathsf P_H(I)\mathcal W|\Omega\rangle\ \in\ \mathbf{44}_S\otimes\mathcal M_I^{\mathbf1},
 \qquad
 \mathsf P_H(I)\mathcal O|\Omega\rangle\ \in\ \mathbf{84}_S\otimes\mathcal M_I^{\mathbf1},
 \label{eq:current-superspin}
\end{equation}
where $\mathcal M_I^{\mathbf1}$ denotes the invariant subspace. This selection rule uses the relative coefficient of the bosonic and fermionic terms in Eq.~\eqref{eq:eik-complete-current}.

\paragraph{Static polarization and tidal response.}
For a source coupled as $-j(t)A$, define the retarded susceptibility by $\delta\langle A\rangle(z)=\chi_A(z)j(z)$ at linear order. With the Fourier convention $e^{\ii zt}$ its spectral representation is
\begin{equation}
 \chi_A(z)=2\int_{(0,\infty)}\frac{\omega}{\omega^2-z^2}\,\dd\rho_A(\omega),
 \qquad \Imm z>0,\qquad A=\mathcal O,\mathcal W .
 \label{eq:current-retarded}
\end{equation}
The state identity~\eqref{eq:current-quadrupole-state-identity} excludes a zero-energy component of $\mathcal O|\Omega\rangle$. On the positive spectrum, the $\mathbf{84}$ dipole and the $\mathbf{44}$ quadrupole excite the same energy support with different weights. Inserting Eq.~\eqref{eq:current-quadrupole-spectral-identity} and writing $\omega^3/(\omega^2-z^2)=\omega+z^2\omega/(\omega^2-z^2)$ gives~\cite{MuramatsuResponse}
\begin{equation}
 \chi_O(z)=\frac{x_2}{2}+z^2\chi_W(z),\qquad
 \chi_O(0)=2B_O=\frac{x_2}{2}.
 \label{eq:current-polarization-ward}
\end{equation}
Thus the mean squared radius fixes the static Myers polarizability. The induced dipole is linear in the applied flux, $\delta\langle\mathcal O\rangle=jx_2/2$ to first order. For the matched BMN deformation the second-order energy coefficient vanishes,
\begin{equation}
 \delta E_{\rm stat}^{(2)}
 =j^2\left(\langle\mathcal Q\rangle-\tfrac12\chi_O(0)\right)
 =j^2\left(\frac{x_2}{4}-B_O\right)=0 .
 \label{eq:current-bmn-cancellation}
\end{equation}
The local metric contribution cancels the decrease in energy from dipole polarization. The first-order change of the state itself can have nonzero norm, with squared norm per unit $j^2$ equal to $T_O$~\cite{MuramatsuResponse}.

A traceless tidal field couples to the second transverse moment of the longitudinal momentum density~\cite{MatrixTheoryCurrents}. The operator $\mathcal W$ selects the deformation of the first three directions relative to the other six. Whenever $\chi_W(0)$ is finite, Eq.~\eqref{eq:current-polarization-ward} gives
\begin{equation}
 \lim_{\xi\downarrow0}\frac{\chi_O(0)-\chi_O(\ii\xi)}{\xi^2}
 =\chi_W(0).
 \label{eq:current-tidal-curvature}
\end{equation}
The first frequency correction to the dipole response therefore measures a static shape susceptibility in this polarization. Matching it to a gravitational tidal coefficient further requires the normalization of the external metric source.

\paragraph{Bounds from static moments.}
Cauchy--Schwarz applied to $\omega^{\pm1/2}$ in the current measure gives
\begin{equation}
 V_O^2\leq B_OS_O,\qquad
 V_O\leq\frac34\sqrt{x_2K}.
 \label{eq:current-general-variance-cap}
\end{equation}

To express the inverse-square moment bound through static invariants, let $\mathsf I_{IJ}=\Tr(X_IX_J)$ and define $D_1=\langle(\operatorname{Tr}_{9}\mathsf I)^2\rangle$, $D_2=\langle\operatorname{Tr}_{9}\mathsf I^2\rangle$. $SO(9)$ invariance gives
\begin{equation}
 \langle\mathsf I_{IJ}\mathsf I_{KL}\rangle
 =a\delta_{IJ}\delta_{KL}+b(\delta_{IK}\delta_{JL}+\delta_{IL}\delta_{JK}),
 \qquad
 \langle\mathcal W^2\rangle=\frac{9D_2-D_1}{3168}.
 \label{eq:current-quadrupole-inertia}
\end{equation}
For $SU(2)$, put $R_{\rm BL}=\Tr\sum_I X_{{\rm BL},I}^2$ in the $g_{\rm YM}=1$ units of Ref.~\cite{BajajLinSU2}. The color identities $V_{\rm BL}=(R_{\rm BL}^2-\operatorname{Tr}_9\mathsf I_{\rm BL}^2)/2$ and $\Tr X_{\rm BL}^8=R_{\rm BL}^4/8$, together with $X=2^{-1/3}X_{\rm BL}$, imply
\begin{equation}
 \langle\mathcal W^2\rangle
 =\frac{8\langle R_{\rm BL}^2\rangle-18\langle V_{\rm BL}\rangle}
        {3168\,2^{4/3}}.
 \label{eq:current-su2-quadrupole-variance}
\end{equation}
H\"older's inequality gives $\langle R_{\rm BL}^2\rangle^3\leq\langle R_{\rm BL}\rangle^2\langle R_{\rm BL}^4\rangle$. Using the radius, potential and eighth-order intervals from Table~2 of Ref.~\cite{BajajLinSU2}, we find $T_O\leq T_\star=0.036319010$. The other inputs are
\begin{equation}
 \begin{aligned}
 x_2&\in[0.28257785,\,0.28258192], & K&\in[0.37727954,\,0.37728634],\\
 S_O&\in[0.84887898,\,0.84889427], & B_O&\in[0.07064446,\,0.07064548].
 \end{aligned}
 \label{eq:current-su2-moment-intervals}
\end{equation}
Here $x_2=\langle R_{\rm BL}\rangle/(18\,2^{2/3})$ and $K=\langle V_{\rm BL}\rangle/(36\,2^{1/3})$ by the zero-energy virial relation. In particular, $\chi_O(0)\in[0.14128892,\,0.14129096]$.

\subsection{Mean excitation energy and half-response frequency for \texorpdfstring{$SU(2)$}{SU(2)}}
\label{sec:current-energy-scales}

For $SU(2)$, the scattering states at fixed positive energy decompose as $\bigoplus_{\ell=0,2,\ldots}S\otimes[\ell]$, with $[\ell]$ the rank-$\ell$ symmetric traceless representation~\cite[Eq.~(3.24)]{BajajLinSU2}. Equation~\eqref{eq:current-superspin} selects $[\ell]=[0]$, hence the eigenphase $\delta_0$ in the polarization basis of that work. The label $\ell$ refers to superspin in this basis. A state of definite eigenphase can mix orbital partial waves in the original basis.

The distinction has a direct consequence for spectroscopy. Bajaj and Lin assign six of the nine positive-energy bound multiplets in their Table~4 to $R=\mathbf{84}$ and three to $R=\mathbf{128}$~\cite{BajajLinSU2}. With these assignments, every member of all nine multiplets has zero transition amplitude from $|\Omega\rangle$ under one insertion of $\mathcal O$. The $\mathbf{84}$ of the current in Eq.~\eqref{eq:current-superspin} is carried by $S$. The additional bound states with $J=(3,3,0,0)$ in their Fig.~7 also lie outside $S\otimes\mathbf1$.

Two resonances in Table~3 of Ref.~\cite{BajajLinSU2} have $R=\mathbf1$. Converting both pole energies and widths by $E=2^{-1/3}E_{\rm BL}$~\cite[Eq.~(4.9)]{MuramatsuResponse}, their central values in units of $\lambda_{\rm tH}^{1/3}$ are
\begin{equation*}
 (E_r,\Gamma)\simeq(2.0690,0.5864),\qquad (6.7746,0.5930).
\end{equation*}
These finite-width resonances belong to the scattering continuum. Their contribution to $\chi_O$ depends on the current form factor. The same channel determines the mean excitation energy and the frequency dependence of the polarizability.

\paragraph{Energy per excitation.}
A short weak impulse prepares the normalized excited component $|\Phi_O\rangle=\mathcal O|\Omega\rangle/\sqrt{V_O}$ up to an overall phase. Its mean excitation energy is
\begin{equation}
 \overline E_O=\langle\Phi_O|H|\Phi_O\rangle
 =\frac{S_O}{V_O}=\frac{9K/4}{3s_0+1/32}
 \in[4.0529028,\,4.0530316].
 \label{eq:current-mean-energy}
\end{equation}
The endpoints follow from $S_-/V_+$ and $S_+/V_-$, with the signs denoting the endpoints in Eqs.~\eqref{eq:eik-joint-certificate} and~\eqref{eq:current-su2-moment-intervals}. Thus $4.053$ is the mean energy transferred per excitation by a sudden weak pulse. It averages over transition strengths throughout the superspin singlet channel, including any resonant enhancement of the continuum.

The corresponding positive-energy quadrupole state has mean $\overline E_W=B_O/T_O$. In the two-body units of Ref.~\cite{MuramatsuResponse}, the quadrupole $K_A^{(Z)}$ for $A=(123)$ equals $6\mathcal W$. By rotational invariance its normalized energy distribution also agrees with that of the off-diagonal quadrupole used in their Table~2. Combining their bound $\overline E_W\leq 2.4147$ with Eq.~\eqref{eq:current-mean-energy} gives
\begin{equation}
 \frac{\overline E_O}{\overline E_W}
 \geq \frac{4.0529028}{2.4147}>1.6784 .
 \label{eq:current-quadrupole-energy-ratio}
\end{equation}
Both probes select the same superspin. The factor $\omega^2$ in Eq.~\eqref{eq:current-quadrupole-spectral-identity} shifts weight towards higher energies within this channel, raising the mean by at least $67.8\%$ for the unfiltered current excitation relative to the quadrupole.

\paragraph{Frequency dependence of the polarizability.}
Let $\xi_{1/2}$ be the positive imaginary-frequency scale at which $\chi_O(\ii\xi_{1/2})=\chi_O(0)/2$~\cite{MuramatsuResponse}. Normalize the contribution of each energy interval to the static susceptibility by
\begin{equation}
 \dd\nu(\omega)=\frac{\dd\rho_O(\omega)}{B_O\omega},\qquad
 m=\int\omega\,\dd\nu=\frac{V_O}{B_O},\qquad
 q=\int\omega^2\,\dd\nu=\frac{S_O}{B_O}.
 \label{eq:current-susceptibility-measure}
\end{equation}
The response fraction $R(\xi)=\chi_O(\ii\xi)/\chi_O(0)$ decreases continuously from one to zero, so $\xi_{1/2}$ is unique. For $\xi>0$,
\begin{equation}
 \frac{m^2}{q+\xi^2}\ \leq\
 R(\xi)=\int\frac{\omega^2}{\omega^2+\xi^2}\,\dd\nu(\omega)
 \ \leq\ \frac{m}{2\xi}.
 \label{eq:current-susceptibility-bracket}
\end{equation}
The lower estimate follows by applying Cauchy--Schwarz to $\omega/\sqrt{\omega^2+\xi^2}$ and $\sqrt{\omega^2+\xi^2}$, and the upper estimate follows from $\omega^2+\xi^2\geq2\omega\xi$. At half response we obtain
\begin{equation}
 \sqrt{\max(0,2m^2-q)}\leq\xi_{1/2}\leq m,
 \qquad
 2.3586\leq\xi_{1/2}\leq2.9649 .
 \label{eq:current-half-frequency}
\end{equation}
We use $m\geq V_-/B_+$ and $q\leq S_+/B_-$ on the left and $m\leq V_+/B_-$ on the right. The interval for $\xi_{1/2}$ measures how rapidly the induced dipole response falls along the imaginary frequency axis. The continuum extends to zero energy, and resolving a resonance in the real-frequency response requires additional spectral information. Table~\ref{tab:current-energy-comparison} shows how the determinant moment sharpens both estimates.

\begin{table}[!ht]
 \centering\small
 \caption{Two-D0 response at $\lambda_{\rm tH}=1$. The first two rows are from Table~2 and Appendix~F.1 of Ref.~\cite{MuramatsuResponse}, the second using fidelity data from Ref.~\cite{MichelScheinpflugYinSU2}. The last combines the determinant interval~\cite{BajajLinSU2} with Eq.~\eqref{eq:eik-variance-reduction}.}
 \label{tab:current-energy-comparison}
 \begin{tabular}{@{}lccc@{}}
 \toprule
 Input & $\overline E_O$ & Lower bound on $\overline E_O/\overline E_W$ & $\xi_{1/2}$\\
 \midrule
 Bootstrap and H\"older bound & $[3.4664,6.1778]$ & $1.43556$ & $[1.945,3.47]$\\
 With trial-state fidelity & $[3.4664,5.1970]$ & $1.43556$ & $[2.31,3.47]$\\
 With the determinant moment & $[4.0529028,4.0530316]$ & $1.6784$ & $[2.3586,2.9649]$\\
 \bottomrule
 \end{tabular}
\end{table}

\subsection{Response to a Gaussian pulse of null four-form flux}
\label{sec:eikonal-probe-example}

We now choose a prescribed eleven-dimensional background that is compatible with the null circle in Eq.~\eqref{eq:eik-source-35}. The probe begins in the unperturbed gauged $SU(N)$ BFSS state $|\Omega\rangle$ at $x^+\to-\infty$. A weak pulse excites its complete current, and the background returns to flat space at $x^+\to+\infty$. The observable is the internal response to an external source, with the center-of-mass sector factored out.

\paragraph{Null flux and its metric backreaction.}
Consider the plane-wave ansatz with no fermionic excitation
\begin{equation}
 \begin{aligned}
 \dd s_{11}^2&=-2\dd x^+\dd x^-+\sum_{I=1}^9(\dd Y^I)^2
 -\mu(x^+)^2\mathcal V(Y)(\dd x^+)^2,\\
 \mathcal V(Y)&=\frac19\sum_{a=1}^3(Y^a)^2
                    +\frac1{36}\sum_{b=4}^9(Y^b)^2,\\
 F_4&=\mu(x^+)\,\dd x^+\wedge\dd Y^1\wedge\dd Y^2\wedge\dd Y^3.
 \end{aligned}
 \label{eq:probe-example-pulse}
\end{equation}
For constant $\mu$, this is the eleven-dimensional plane wave underlying the BMN matrix model~\cite{BMNPlaneWave}, with $x^-$ rescaled to our $-2\dd x^+\dd x^-$ convention. For a smooth time-dependent $\mu$, the same bosonic ansatz solves the supergravity equations. Indeed, $\dd F_4=0$, $F_4\wedge F_4=0$, and the Maxwell equation holds because the flux is null and independent of the transverse coordinates. The nontrivial Einstein equation reduces to
\begin{equation*}
 R_{++}=\frac{\mu^2}{2}\,\Delta_Y\mathcal V
       =\frac{\mu^2}{2}
       =\frac1{12}F_{+IJK}F_+{}^{IJK},
 \qquad \Delta_Y\mathcal V=1.
\end{equation*}
The field equation is algebraic in the instantaneous flux $\mu(x^+)^2$. Maximal supersymmetry is a property of the constant-flux solution, while the pulse construction uses the bosonic field equations above. The metric and flux are independent of $x^-$ throughout. 

Let $\widehat\mu(t)=\mu(t/E_*)/E_*$. At the orders needed for the weak response, the matched internal Hamiltonian is
\begin{equation}
 H(t)=H_{\rm BFSS}-j(t)\mathcal O+j(t)^2\mathcal Q,\qquad j=N\widehat\mu.
 \label{eq:probe-example-strength}
\end{equation}
The mass operator is defined in Eq.~\eqref{eq:current-bmn-positive-family}. Its expectation follows from the $SO(9)$ invariance of the initial state and Eq.~\eqref{eq:x2}. In physical units the quadratic metric term is $\mu^2\Tr\mathcal V(Y)/(2R_-)$ in $P^-$. Thus the current source is first order in the flux, whereas the required metric backreaction is second order. The state whose moments we use remains the BFSS ground state: the response is expanded perturbatively around $\mu=0$.

\paragraph{Gaussian profile and the response function.}
Choose a Gaussian with dimensionless width $\sigma_t>0$ and integrated source strength $\mathcal A$:
\begin{equation}
 \begin{gathered}
 j(t)=\frac{\mathcal A}{\sqrt{2\pi}\sigma_t}
                \exp\!\left[-\frac{t^2}{2\sigma_t^2}\right],
 \qquad \int_{-\infty}^{\infty}j(t)\,\dd t=\mathcal A,\\
 \widetilde j(\omega)=\int_{-\infty}^{\infty}\dd t\,e^{\ii\omega t}j(t)
             =\mathcal A e^{-\sigma_t^2\omega^2/2}.
 \end{gathered}
 \label{eq:probe-pulse-fourier}
\end{equation}
Its physical width is $\Delta_+=\sigma_t/E_*$, and the corresponding spacetime flux is
\begin{equation*}
 \mu(x^+)=\frac{\mathcal A}{N\sqrt{2\pi}\Delta_+}
          e^{-(x^+)^2/(2\Delta_+^2)},\qquad
 \int\mu(x^+)\,\dd x^+=\frac{\mathcal A}{N}.
\end{equation*}
Both the flux and its metric backreaction vanish at early and late light-cone times. Small $\mathcal A$ at fixed $\sigma_t$ defines the response expansion. A sufficient dimensionless weak-source regime keeps $|\mathcal A|/\sigma_t\ll1$ and the metric phase $\mathcal A^2x_2/\sigma_t\ll1$, together with a small excitation probability. The sudden limit of a quadratic response coefficient is consequently taken after the weak-source limit. In physical units, $\mu_{\max}\ell_p\ll1$ controls the curvature scale. A ten-dimensional D0-brane effective-action interpretation additionally keeps pulse frequencies below the open-string cutoff measured in that D0 frame. Written in light-cone time this is $\Delta_+\Lambda_{\rm str}^{(+)}\gg1$, where $\Lambda_{\rm str}^{(+)}$ is the corresponding excitation energy conjugate to $x^+$. Converting this cutoff to string units uses a regulated spacelike compactification and its boost~\cite{SenDLCQ,SeibergDLCQ}; the null radius $R_-$ alone does not specify the spacelike IIA circle.

We use the same one-component measure as in Eq.~\eqref{eq:current-general-spectral-moments}. Its normalization and its first energy moment fix the response to an impulse.

At order $\mathcal A^2$, the insertion $j(t)^2\mathcal Q$ contributes to the ground-state survival amplitude through the pure phase
\begin{equation}
 \exp\!\left[-\ii\frac{x_2}{4}\int j(t)^2\,\dd t\right]
 =\exp[\ii\Phi_{\rm met}^{(2)}],\qquad
 \Phi_{\rm met}^{(2)}=-\frac{\mathcal A^2x_2}{8\sqrt\pi\,\sigma_t}.
 \label{eq:probe-metric-local-phase}
\end{equation}
The metric insertion produces excited-state amplitudes at order $\mathcal A^2$ and direct excitation probabilities at order $\mathcal A^4$. In an $SO(9)$-invariant initial state, the cubic interference with one current insertion vanishes because $\mathcal O$ transforms in the $\mathbf{84}$ and $\mathcal Q$ in $\mathbf1\oplus\mathbf{44}$. Two current insertions supply the dispersive part of the survival phase. More generally, if $|\psi\rangle=|\Omega\rangle+\mathcal A|\psi_1\rangle+\mathcal A^2|\psi_2\rangle+\cdots$, then $H|\Omega\rangle=0$ gives
\begin{equation}
 \Delta E^{(2)}=\mathcal A^2\langle\psi_1|H|\psi_1\rangle.
 \label{eq:current-quadratic-response-protection}
\end{equation}
Any additional Hermitian interaction of order $\mathcal A^2$ therefore leaves the quadratic excitation and deposited-energy coefficients unchanged. Its interference with $\psi_1$ can contribute at order $\mathcal A^3$; for the displayed metric insertion that interference vanishes by the $SO(9)$ representation selection rule, so its first contribution to these observables is fourth order.

After the pulse, the first-order excited component in the interaction picture is
\begin{equation}
 |\delta\Psi_\sigma^{(1)}\rangle
 =\ii\mathcal A\,e^{-\sigma^2H^2/2}\mathcal O|\Omega\rangle,
 \qquad \sigma=\sigma_t .
 \label{eq:current-gaussian-vector}
\end{equation}
The Gaussian reweights the energies in the superspin singlet. The squared norm of this vector and its quadratic form with $H$ give
\begin{equation}
 \begin{aligned}
 P_{\rm exc}^{(2)}
 &=\mathcal A^2\int_0^\infty e^{-\sigma_t^2\omega^2}\,\dd\rho_O(\omega),\\
 \Delta E^{(2)}
 &=\mathcal A^2\int_0^\infty\omega e^{-\sigma_t^2\omega^2}\,\dd\rho_O(\omega).
 \end{aligned}
 \label{eq:probe-example-absorptive}
\end{equation}
The first quantity measures loss from the internal ground-state channel. The second gives the absorbed light-cone energy in units of $E_*$. For $SU(2)$, the only proper cluster partition is $1+1$. The scattering theorem of Ref.~\cite[Theorem~3.1]{QiBFSSScattering} identifies the outgoing two-body subspace with the orthogonal complement of the pure point subspace. Let $\Pi_{1+1}^{\rm out}$ project onto the former and $\Pi_{\rm b}$ onto the positive-energy normalizable eigenstates. Since Eq.~\eqref{eq:current-gaussian-vector} has no zero-energy component,
\begin{equation}
 \begin{aligned}
 P_{\rm diss}^{(2)}&=\|\Pi_{1+1}^{\rm out}\delta\Psi_\sigma^{(1)}\|^2,\qquad
 P_{\rm b}^{(2)}=\|\Pi_{\rm b}\delta\Psi_\sigma^{(1)}\|^2,\\
 P_{\rm exc}^{(2)}&=P_{\rm diss}^{(2)}+P_{\rm b}^{(2)} .
 \end{aligned}
 \label{eq:current-probability-split}
\end{equation}
A resonance that eventually decays into two D0-branes contributes to $P_{\rm diss}^{(2)}$. A stable excited state contributes to $P_{\rm b}^{(2)}$ only if it has superspin $\mathbf1$. The bounds below apply to the inclusive response at each finite width.

\paragraph{Two-sided envelopes from joint spectral moments.}
Write $\mathcal P_\sigma=P_{\rm exc}^{(2)}/\mathcal A^2$ and $\mathcal E_\sigma=\Delta E^{(2)}/\mathcal A^2$. For any finite $T_\star\geq T_O$, elementary kernel maxima give
\begin{align}
 \mathcal P_\sigma&\leq
 \min\!\left(V_O,\frac{B_O}{\sigma\sqrt{2e}},\frac{T_\star}{e\sigma^2}\right),\nonumber\\
 \mathcal E_\sigma&\leq
 \min\!\left(S_O,\frac{V_O}{\sigma\sqrt{2e}},
                    \frac{B_O}{e\sigma^2},
                    \left(\frac3{2e}\right)^{3/2}\frac{T_\star}{\sigma^3}\right).
 \label{eq:probe-example-absorptive-bound}
\end{align}
We sharpen these estimates by using all four moment restrictions on one positive measure:
\begin{equation}
 \mathfrak M=\left\{\dd\rho\geq0:\quad
 \begin{aligned}
 V_-&\leq\int\dd\rho\leq V_+,&
 B_-&\leq\int\omega^{-1}\dd\rho\leq B_+,\\
 S_-&\leq\int\omega\dd\rho\leq S_+,&
 &\int\omega^{-2}\dd\rho\leq T_\star
 \end{aligned}\right\},\qquad\omega>0.
 \label{eq:current-joint-moment-measures}
\end{equation}
Here $V_\pm$, $B_\pm$, and $S_\pm$ are the interval endpoints for $V_O$, $B_O$, and $S_O$. Minimizing and maximizing the two kernels in Eq.~\eqref{eq:probe-example-absorptive} over $\mathfrak M$ gives their simultaneous lower and upper envelopes.

The corresponding dual problem has only four coefficients. For either nonnegative response kernel $f(\omega)$ and $\eta=\pm1$, define
\begin{equation}
 \begin{aligned}
 \mathcal U_\eta[f]
 &=\inf_{\alpha,c\geq0,\,a,b\in\mathbb R}
       \bigl(\alpha T_\star+aB_a+bV_b+cS_+\bigr),\\
 &\hspace{-0.3cm}\text{subject to}\quad
 \frac{\alpha}{\omega^2}+\frac a\omega+b+c\omega
       \geq\eta f(\omega)\quad(\omega>0),\\
 B_a&=\begin{cases}B_+,&a\geq0,\\B_-,&a<0,\end{cases}
 \qquad
 V_b=\begin{cases}V_+,&b\geq0,\\V_-,&b<0.\end{cases}
 \end{aligned}
 \label{eq:current-response-four-coefficient-dual}
\end{equation}
Every feasible choice gives a bound after integration, and hence
\begin{equation}
 -\mathcal U_{-1}[f]\leq\int f\,\dd\rho_O\leq\mathcal U_{+1}[f],
 \qquad
 f=e^{-\sigma^2\omega^2}\ \text{or}\ \omega e^{-\sigma^2\omega^2}.
 \label{eq:current-response-joint-bounds}
\end{equation}
The negative coefficient of $\omega^{-1}$ in the large-width lower certificates uses $B_->0$; its competition with the positive $\omega^{-2}$ coefficient implements the low-frequency restriction. This yields a much stronger lower envelope than optimizing the first and zeroth moments alone. Figure~\ref{fig:current-response-envelopes} compares three successive stages: (I) elementary moment envelopes; (II) joint optimization using the zeroth, first, and inverse-first moment constraints; and (III) the additional inverse-square moment bound in Eq.~\eqref{eq:current-response-four-coefficient-dual}. The lower and upper enclosures include the large-width region on logarithmic axes. 

\begin{figure}[htbp]
\centering
\safeincludegraphics[width=0.95\textwidth]{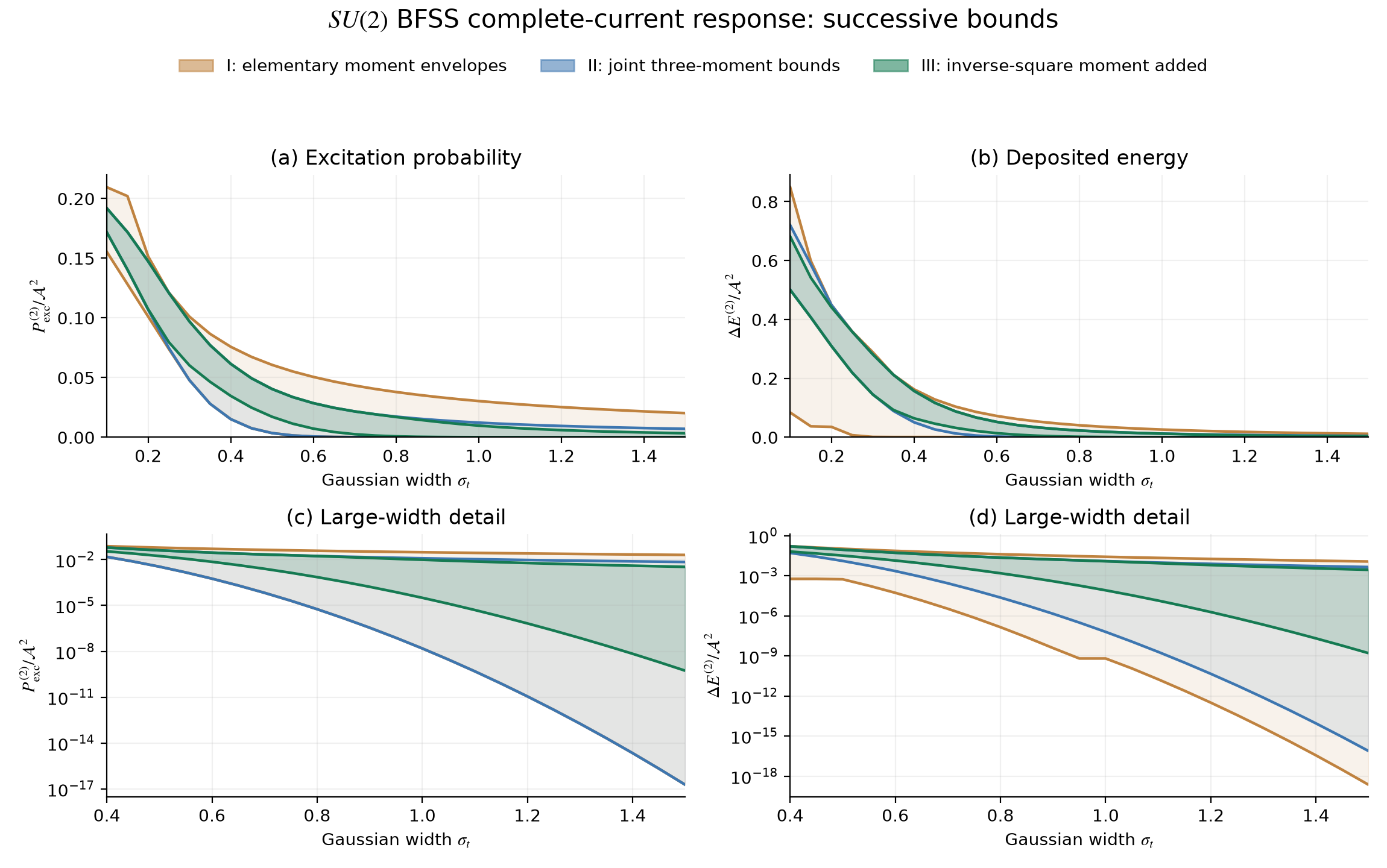}
\caption{Successive bounds on the inclusive quadratic response to a weak Gaussian null-flux pulse in the $SU(2)$ ground state. The left column gives $P_{\rm exc}^{(2)}/\mathcal A^2$ and the right column $\Delta E^{(2)}/\mathcal A^2$. The lower panels use logarithmic axes to resolve the large-width improvement. Coincident curves represent equal bounds.}
\label{fig:current-response-envelopes}
\end{figure}

At fixed $\mathcal A$, the excitation coefficient decreases monotonically with the pulse width, since
\begin{equation*}
 \frac{\partial}{\partial\sigma_t}\left(\frac{P_{\rm exc}^{(2)}}{\mathcal A^2}\right)
 =-2\sigma_t\int_0^\infty\omega^2 e^{-\sigma_t^2\omega^2}\,\dd\rho_O(\omega)\leq0.
\end{equation*}
The sudden limits of the quadratic coefficients are
\begin{equation}
 \lim_{\sigma_t\to0}\mathcal P_{\sigma_t}=V_O,\qquad
 \lim_{\sigma_t\to0}\mathcal E_{\sigma_t}=S_O=\frac94K.
 \label{eq:current-sudden-response-limits}
\end{equation}
Both coefficients tend to zero for long pulses. Their ratio resolves the characteristic energy of the excitations that remain.

\subsection{The two-D0 threshold and the long-pulse limit}
\label{sec:current-threshold}

The pulse width controls the energy range that contributes to an excitation. For the Gaussian source, the conditional mean energy to leading order in the source strength is
\begin{equation}
 \overline E_{\rm exc}(\sigma)=
 \frac{\Delta E^{(2)}}{P_{\rm exc}^{(2)}}=
 \frac{\mathcal E_\sigma}{\mathcal P_\sigma},
 \qquad
 \lim_{\sigma\downarrow0}\overline E_{\rm exc}(\sigma)=\overline E_O .
 \label{eq:current-conditional-energy}
\end{equation}
We now specialize to $N=2$. At large $\sigma$ the Gaussian probes energies $\omega$ of order $1/\sigma$ and below. At these energies the two D0-branes can separate with arbitrarily small relative momentum. Which part of the inclusive response in Eq.~\eqref{eq:current-probability-split} survives at leading order depends on the spectral weight of any stable states near threshold.

\paragraph{From the ground-state tail to the current spectrum.}
At large separation $r$, the leading slow part of the ground-state wavefunction has the form $B_{\rm can} r^{-9}\mathcal Y(\hat r)$ in the canonical radial convention of Ref.~\cite{MuramatsuResponse}. Here $\mathcal Y$ includes the angular and fermionic wavefunction in the asymptotic channel, with the fast modes in their ground state~\cite{LinYinGroundState}. Multiplication by $\mathcal W$ changes $r^{-9}$ into $r^{-7}$. In nine relative dimensions the corresponding small-momentum amplitude scales as $|k|^{-2}$, so the radial measure $|k|^8\dd |k|$ gives a strength proportional to $\omega^{3/2}\dd\omega$ for $\omega\propto |k|^2$.

For the interacting Hamiltonian we use the cumulative threshold laws of Ref.~\cite[Eqs.~(4.19) and (4.20)]{MuramatsuResponse}. Write $F_A(\epsilon)=\rho_A((0,\epsilon])$, $A=W,O$. In our normalization,
\begin{equation}
 F_W(\epsilon)=C_W\epsilon^{5/2}+o(\epsilon^{5/2}),\qquad
 C_W=\frac{a_K}{36},\qquad a_K=\frac{2|B_{\rm can}|^2}{55125\pi}.
 \label{eq:current-quadrupole-threshold}
\end{equation}
The factor $1/36$ follows from $K_A^{(Z)}=6\mathcal W$ at the same energy scale. Using the cumulative measure avoids any assumption of a smooth spectral density. Integration by parts in Eq.~\eqref{eq:current-quadrupole-spectral-identity} gives
\begin{equation}
 \begin{aligned}
 F_O(\epsilon)
 &=\epsilon^2 F_W(\epsilon)-2\int_0^\epsilon u F_W(u)\,\dd u\\
 &= C_O\epsilon^{9/2}+o(\epsilon^{9/2}),
 \qquad C_O=\frac59 C_W .
 \end{aligned}
 \label{eq:current-dipole-threshold}
\end{equation}
Supersymmetry suppresses the low-energy dipole strength by two extra powers of energy. The tail coefficient has been related to the eleven-dimensional three-graviton coupling through scattering and wavefunction calculations~\cite{SanjurjoZikopoulosSU2,BajajLinSU2}. In comparing conventions, the canonical radius here is the largest singular value of the canonical coordinate matrix, whereas the separation used for the radial density in Ref.~\cite{BajajLinSU2} is $\sqrt{2}$ times that singular value.

\paragraph{Separating stable excitations from dissociation.}
Equation~\eqref{eq:current-superspin} excludes the stable multiplets identified in Ref.~\cite{BajajLinSU2}. Further levels could occur in the superspin singlet, which also contains scattering states. To quantify their contribution, define
\begin{equation*}
 F_{A,{\rm b}}(\epsilon)=
 \|\Pi_{\rm b}\mathsf P_H((0,\epsilon])|\eta_A\rangle\|^2,\qquad
 |\eta_W\rangle=\mathcal W|\Omega\rangle,\quad
 |\eta_O\rangle=\mathcal O|\Omega\rangle .
\end{equation*}

\begin{proposition}[Bound-state weight at the two-D0 threshold]
\label{prop:current-bound-weight}
Let $|\Omega\rangle$ be a normalized, rotationally invariant BPS state of gauged $SU(2)$ BFSS. For the quadrupole~\eqref{eq:current-quadrupole-generator} and the complete current~\eqref{eq:eik-complete-current}, the cumulative weights of all normalizable positive-energy eigenstates satisfy, as $\epsilon\downarrow0$,
\begin{equation}
 F_{W,{\rm b}}(\epsilon)=O(\epsilon^{8/3}),\qquad
 F_{O,{\rm b}}(\epsilon)
 =\int_{(0,\epsilon]}\omega^2\,\dd F_{W,{\rm b}}(\omega)
 \leq\epsilon^2 F_{W,{\rm b}}(\epsilon)=O(\epsilon^{14/3}).
 \label{eq:current-bound-weight}
\end{equation}
\end{proposition}

Appendix~\ref{app:two-d0-point-weight} proves the proposition by comparing the time evolution of the quadrupole tail with free relative motion. The bound allows discrete levels to accumulate at zero and holds even if $B_{\rm can}=0$. Since $14/3>9/2$, the outgoing channel carries the entire coefficient of $\epsilon^{9/2}$ in Eq.~\eqref{eq:current-dipole-threshold}.

\paragraph{Probability and energy of the outgoing pair.}
Figure~\ref{fig:current-response-envelopes} bounds the inclusive response at finite width. To extract its large-width limit, we first apply the Gaussian filter to the total measure in Eq.~\eqref{eq:current-dipole-threshold}. For $p=0,1$, integration by parts against $F_O$ followed by $u=\sigma\omega$ yields
\begin{equation}
 \int_{(0,\infty)}\omega^p e^{-\sigma^2\omega^2}\,\dd\rho_O(\omega)
 =\frac94 C_O\,\Gamma\!\left(\frac94+\frac p2\right)
   \sigma^{-9/2-p}+o(\sigma^{-9/2-p}) .
 \label{eq:current-threshold-transform}
\end{equation}
For any fixed positive energy cutoff the part above it is exponentially suppressed. Below it the rescaled integral is controlled by $F_O(\epsilon)=O(\epsilon^{9/2})$, so only the leading threshold coefficient survives in the scaled limit. For a nonzero leading tail this gives
\begin{equation}
 \mathcal P_\sigma\sim C_O\Gamma\!\left(\frac{13}{4}\right)\sigma^{-9/2},
 \qquad
 \mathcal E_\sigma\sim\frac94 C_O\Gamma\!\left(\frac{11}{4}\right)\sigma^{-11/2}.
 \label{eq:current-long-pulse}
\end{equation}
The absolute strengths retain the tail normalization. It cancels in their ratio,
\begin{equation}
 \lim_{\sigma\to\infty}\sigma\,\overline E_{\rm exc}(\sigma)
 =\frac{\Gamma(11/4)}{\Gamma(9/4)}
 \simeq 1.4195543 .
 \label{eq:current-long-conditional}
\end{equation}
\begin{corollary}[Dissociation by a long Gaussian pulse]
\label{cor:current-dissociation}
Under the hypotheses of Proposition~\ref{prop:current-bound-weight}, suppose $B_{\rm can}\ne0$. For the Gaussian source~\eqref{eq:probe-pulse-fourier}, take the weak-source limit first and then let $\sigma\to\infty$ at fixed pulse area in the quadratic response. The probability of producing two outgoing D0-branes satisfies
\begin{equation}
 P_{\rm diss}^{(2)}\sim
 \mathcal A^2 C_O\Gamma\!\left(\frac{13}{4}\right)\sigma^{-9/2},
 \qquad
 \lim_{\sigma\to\infty}
 \frac{P_{\rm diss}^{(2)}}{P_{\rm exc}^{(2)}}=1.
 \label{eq:current-dissociation-fraction}
\end{equation}
\end{corollary}

\begin{proof}
Proposition~\ref{prop:current-bound-weight} and integration by parts give
\begin{equation*}
 \frac{P_{\rm b}^{(2)}}{\mathcal A^2}
 =2\int_0^\infty u e^{-u^2}F_{O,{\rm b}}(u/\sigma)\,\dd u
 =O(\sigma^{-14/3}).
\end{equation*}
The measure has finite total mass, so the bound on $F_{O,{\rm b}}$ extends to all positive arguments after increasing its constant. Dividing by Eq.~\eqref{eq:current-long-pulse} gives $P_{\rm b}^{(2)}/P_{\rm exc}^{(2)}=O(\sigma^{-1/6})$ since $C_O>0$. Scattering completeness~\cite[Theorem~3.1]{QiBFSSScattering} gives the two-channel decomposition~\eqref{eq:current-probability-split}, which proves the claim.
\end{proof}

At fixed pulse area, the excitation probability vanishes, but conditional on excitation the probability of observing two separated D0-branes tends to one. The bound on the correction leaves its coefficient and the onset of the scaling regime undetermined.

An extra factor of $\omega$ in the Gaussian integral bounds the energy deposited in stable excitations by $O(\mathcal A^2\sigma^{-17/3})$. To resolve the energy distribution of the outgoing pair, define $F_{O,{\rm diss}}=F_O-F_{O,{\rm b}}$. For each $u>0$, $\sigma^{9/2}F_{O,{\rm diss}}(u/\sigma)\to C_Ou^{9/2}$. Weighting the corresponding measure by $e^{-u^2}$ and normalizing gives the limiting conditional density and its first moment,
\begin{equation}
 u=\sigma\omega,\qquad
 p_{\rm diss}(u)=\frac{2u^{7/2}e^{-u^2}}{\Gamma(9/4)},\quad u>0,
 \qquad
 \lim_{\sigma\to\infty}\sigma\,\overline E_{\rm diss}
 =\frac{\Gamma(11/4)}{\Gamma(9/4)} .
 \label{eq:current-outgoing-distribution}
\end{equation}
Here $\overline E_{\rm diss}$ is the mean dimensionless energy conditional on dissociation. The Gaussian controls the large-$u$ tail of both integrals, so convergence of the cumulative weights suffices.

In Matrix theory the pulse supplies light-cone energy while conserving $P^+$. The initial supergraviton carries $2/R_-$ and each outgoing supergraviton carries $1/R_-$. In the transverse center-of-mass frame the two momenta are $\pm\boldsymbol k_\perp$. The massless dispersion relation then gives
\begin{equation}
 P^-_{\rm rel}=R_-|\boldsymbol k_\perp|^2=E_*\omega,\qquad
 u=\Delta_+P^-_{\rm rel},\qquad
 \langle P^-_{\rm rel}\rangle_{\rm diss}\sim
 \frac{1.4195543\ldots}{\Delta_+}.
 \label{eq:current-relative-energy}
\end{equation}
Thus the short-pulse value $4.053\,E_*$ measures the inclusive mean energy per excitation, whereas the long-pulse coefficient in Eq.~\eqref{eq:current-long-conditional} measures the mean relative kinetic energy of the fragments in units of $1/\Delta_+$. Both limits refer to the quadratic response obtained by taking the weak-source limit first.
\endgroup

\section{Discussion}
\label{sec:conclusion}

We have studied static moments and short-time dynamics of gauged and ungauged BFSS using positive-semidefinite constraints. The large-$N$ construction reproduces the Level-6 through Level-9 bounds and extends the representation inventory through Level $10^+$. At finite $N$, the $m=1$ organization explains the separate singlet and adjoint positivity constraints. Instead, our finite-color calculation used full $SU(N)$ component spaces. The $K$ and $R^4$ datasets give closed Level-10 numerical candidate regions. The thermal and dynamical applications of bootstrap use ungauged reference states with the specified radius or energy inputs; one may also relax that requirement and bootstrap the initial value at the same time.

Flat directions organize the infrared interpretation of the static hierarchy. High moments probe configurations with separated clusters~\cite{PolchinskiMTheory}, making the allowed region sensitive to the truncation and the limiting prescription. Lin and Zheng discuss how these tails affect factorization and motivate taking $N\to\infty$ at fixed small BMN mass before removing the regulator~\cite{LinZhengBFSS}. Following the allowed region as both truncation and regulator change would relate the moment bounds more directly to the normalizable threshold state. At finite $N$, high-degree polynomial moments can diverge even in a normalizable ground state. Section~\ref{sec:finite-full-color-spin} treats this issue by restricting Gram rows to the finite-norm tail kernels and rebuilding variables and equalities from finite expectation forms, under explicit cluster-asymptotic and domain assumptions. This restriction is separate from numerical conditioning and from any large-$N$ factorization limit. 

For the two-D0 bound state, the determinant of the color Gram matrix fixes the impulse excitation probability through Eq.~\eqref{eq:eik-variance-reduction}. Together with the kinetic energy it determines the mean energy deposited per excitation. The complete current selects the superspin singlet, excluding the nine positive-energy bound multiplets identified in Ref.~\cite{BajajLinSU2}. Proposition~\ref{prop:current-bound-weight} controls the combined weight of any additional stable levels near threshold. For a nonzero leading ground-state tail, Corollary~\ref{cor:current-dissociation} shows that the outgoing D0 pair accounts for the leading excitation probability of a long weak Gaussian pulse. Equation~\eqref{eq:current-outgoing-distribution} gives its conditional energy distribution. At intermediate energies, a natural target for the frequency-domain bootstrap of Appendix~\ref{app:frequency sdp} is the current spectral weight near the two $\delta_0$ resonances.

Another direction is the thermal gauged model. In the gauged theory, we permit gauge transformations of the form $X_I(t)\mapsto g(t)X_I(t)g(t)^\dagger$. Gauge covariance at unequal times is implemented by temporal parallel transport. With a temporal Wilson line transforming as $U(t,0)\mapsto g(t)U(t,0)g(0)^\dagger$, its gauge-invariant completion is
\begin{equation}
 G_I^{\rm line}(t)=\left\langle\tr\!\left[
X_I(t)U(t,0)X_I(0)U(0,t)\right]\right\rangle_{\beta,\rm gauged},
 \quad U(0,t)=U(t,0)^\dagger.
 \label{eq:bfssrt-wilson-line-completion}
\end{equation}
By choosing temporal gauge we set this line to the identity locally, but singlet projection and thermal holonomy still distinguish the gauged ensemble from the ungauged trace used here. In particular, because color-covariant source operators do not commute with the singlet projector $P_{\mathbf 1}$ (even though $[P_{\mathbf 1}, e^{-\beta H}]=0$), the ungauged EEB inequalities cannot be applied directly to non-singlet source blocks; one must restrict to gauge-invariant source algebras or incorporate the thermal holonomy. Another choice is a correlator of composite single-trace operators that are separately gauge invariant at each time, for example $\Tr X_{(I}X_{J)}$ or a supergravity current. Such a local composite correlator and Eq.~\eqref{eq:bfssrt-wilson-line-completion} are different observables. Biggs and Maldacena~\cite{BiggsMaldacenaQNM} compute quasinormal frequencies for specified gauge-invariant single-trace operator channels in the gauged strong-coupling regime. They have the form
\begin{equation}
 \omega_n=2\pi T\alpha_n,
 \label{eq:independent-qnm-scaling}
\end{equation}
where the complex numbers $\alpha_n$ depend on the channel. These are late-time relaxation data. The Witten-diagram calculation of Biggs and Herderschee~\cite{BiggsHerderscheeCorrelators}, including their 2026 revision, supplies further two- and three-point information in the non-conformal holographic regime. It provides targets for a future bootstrap of those operators. 

Appendix~\ref{app:numerical-audits} specifies the verification conditions for each calculation. Computational material is collected in the accompanying supplement and in \href{https://github.com/luoshu040629-design/bfss-bootstrap-public}{the BFSS bootstrap code repository}.

\section*{Acknowledgments}
The author thanks Zechuan Zheng, Henry W.\ Lin, Kabir Bajaj, Ning Su, and Xinran Su for helpful discussions, and is particularly grateful for the guidance and support of Zhenbin Yang. This work made significant use of AI tools, including ChatGPT 6.1 (Sol), ChatGPT 6 (Astra), and Gemini Neon. The work is supported by NSFC Grants No.\ 12447108 and 12342501, and by Tsinghua University Dushi Program No.\ 20261080110.

\appendix

\section{Quartic MQM benchmarks and frequency-domain bootstrap}\label{app:correlator}

This appendix collects the quartic-MQM complex-time benchmark of the framework in Sec.~\ref{sec:bfssrt-framework}, followed by the thermal frequency-domain construction and its quartic-MQM application. Numerical audit details are collected separately in Appendix~\ref{app:audit-quartic}.

\subsection{Complex-time bootstrap result of quartic MQM ground state}
\label{app:quartic-complex-time}
We apply the Gram-kernel and projected-EOM construction of Sec.~\ref{sec:bfssrt-framework} to the planar ground state of quartic MQM. In this example we use exact zero-time moment data. The model is
\begin{equation}
 H=N\Tr\left[\frac12P^2+\frac12X^2+\frac14X^4\right].
 \label{eq:model}
\end{equation}
The target is
\begin{equation}
 G_0(t-i\tau)=\langle\Omega|\Tr X(t-i\tau)X(0)|\Omega\rangle,
 \qquad \tau>0.
 \label{eq:qm-complex-target}
\end{equation}
Introduce \(\Pi=-iP\), so that
\begin{equation}
 [\Pi,X]=-1,
 \qquad [H,X]=\Pi,
 \qquad [H,\Pi]=X+X^3.
 \label{eq:canonicalcommutators}
\end{equation}
Every word is reduced using
\begin{equation}
 \Pi X=X\Pi-1
 \label{eq:normalordering}
\end{equation}
to a canonical monomial \(O_{mn}=X^m\Pi^n\). The weighted degree is
\begin{equation}
 w(O_{mn})=m+2n.
 \label{eq:weight}
\end{equation}
At level \(L=6\), the Gram basis uses \(w\leq L/2=3\):
\begin{equation}
 \mathcal O_6=\{1,X,X^2,\Pi,X^3,X\Pi\}.
 \label{eq:level6basis}
\end{equation}
We use the factor \(1/2\) because the degree of \(O_i^\dagger O_j\) can be twice that of a basis operator. Parity divides the six operators into two blocks of sizes \(3+3\).

This ground-state calculation takes $\beta\to\infty$. The value $\tau=1$ marks the end of the plotted Euclidean-time window. We use the grid
\begin{equation}
 t\in\{0,0.75,1.5,2.25,3\},
 \qquad
 \tau\in\{0,0.25,0.5,0.75,1\}.
 \label{eq:mqm-complex-grid}
\end{equation}
The numerical validation of the complex-time grid is given in Appendix~\ref{app:audit-quartic}.

Figure~\ref{ground} shows the result, with the lower surface in blue and the upper surface in red. 
\begin{figure}[htbp]
 \centering
 \IfFileExists{mqm_ground_complex_level6_d2_grid25_mosek_surfaces_bold.png}{
 \safeincludegraphics[width=\textwidth]{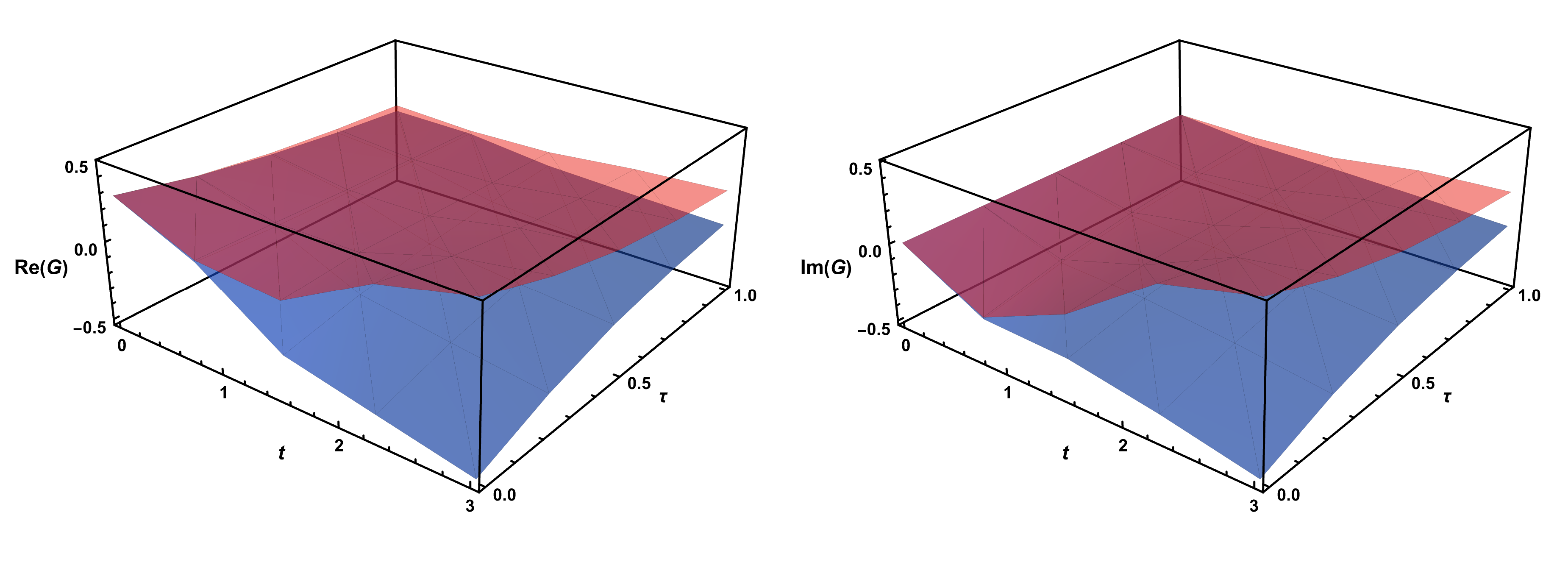}
 }{
 \fbox{\parbox{0.92\textwidth}{The quartic-MQM complex-time surface
 plot is not included in the present source directory.}}
 }
 \caption{The complex-time bootstrap result for the ground state of planar quartic MQM.}
 \label{ground}
\end{figure}

\subsection{Thermal frequency-domain bootstrap: generic framework}
\label{app:frequency sdp}

In a zero-temperature ground state, a two-point correlator admits a nonnegative spectral measure supported on $[0,\infty)$ (as used in Sec.~\ref{sec:eikonal-probe-example}). Here we formulate the complementary finite-temperature frequency-domain bootstrap and benchmark it on planar quartic MQM. This supplies a frequency-space counterpart to the time-domain framework used for BFSS in Sec.~\ref{sec:bfss-thermal-realtime}. The quartic benchmark checks the shared static and dynamical moment construction and the controlled Fourier reconstruction. The static constraints of Sec.~\ref{sec:bfssrt-framework}, specialized to the chosen Hamiltonian and thermal state, define the feasible set $\mathfrak S_L$. When nonlinear static relations need convex outer envelopes, we use that chosen relaxation for $\mathfrak S_L$. Throughout the calculation, we optimize the static and frequency variables together.

\paragraph{Operator space, thermal kernel, and KMS reflection.}
Take a Hamiltonian $H$ and a positive thermal functional $\langle\cdot\rangle_\beta$ with the appropriate KMS condition. As in Eq.~\eqref{eq:bfssrt-generator}, choose a finite adjoint-closed ambient space that contains the source operators and their exact Hamiltonian images. The static variables $y\in\mathfrak S_L$ give the boundary matrices $M^{(0)}=M(0)$ and $M^{(\beta)}=M(\beta)$. We define
\begin{equation}
 M_{ij}(\tau)=\langle O_i^\dagger(\tau)O_j\rangle_\beta,
 \qquad
 \mathsf F_n=\frac1\beta\int_0^\beta
 e^{-i\nu_n\tau}M(\tau)\,d\tau,
 \qquad \nu_n=\frac{2\pi n}{\beta}.
 \label{eq:quartic-frequency-F}
\end{equation}
For matrix-valued operators, the expectation includes the normalized color trace. The integer modes belong to the bosonic thermal kernel. Twisted or fermionic operators require a sector and boundary map consistent with their own KMS condition.

The Euclidean kernel is Hermitian and positive semidefinite at each $\tau$, so $\mathsf F_{-n}=\mathsf F_n^\dagger$. Define Hermitian matrices $A_n=(\mathsf F_n+\mathsf F_n^\dagger)/2$ and $S_n=(\mathsf F_n-\mathsf F_n^\dagger)/(2i)$, with $S_0=0$. If $O_j^\dagger=\sum_i O_i(\mathsf U_\dagger)_{ij}$, ordinary bosonic KMS gives
\begin{equation}
 M(\beta-\tau)=\mathcal K(M(\tau)),\qquad
 \mathcal K(Z)=\mathsf U_\dagger^T Z^T\overline{\mathsf U_\dagger},\qquad
 \mathsf F_n=\mathcal K(\mathsf F_{-n}).
 \label{eq:general-frequency-KMS}
\end{equation}
Thus $A_n=\mathcal K(A_n)$ and $S_n=-\mathcal K(S_n)$. These linear relations act on the complete ambient matrix, including its source--ambient cross entries. A real symmetric basis gives a convenient specialization when compatible with the operator symmetries.

\paragraph{Frequency-domain equations and endpoint contact terms.}
Let $[H,O_{\rm source}]=O_{\rm ambient}D$, let $I$ be the source-index set, and set $\Delta=(M^{(\beta)}-M^{(0)})/\beta$. Integration by parts converts the source-column and source-row Hamiltonian equations into
\begin{equation}
 -\mathsf F_nD=\Delta_{:,I}+i\nu_n\mathsf F_{n,:,I},\qquad
 -D^\dagger \mathsf F_n=\Delta_{I,:}+i\nu_n\mathsf F_{n,I,:}.
 \label{eq:quartic-frequency-eom}
\end{equation}
For real $D$, $D^\dagger=D^T$. Bosonic imaginary-time ordered correlators have periodic extensions, but their one-sided endpoint limits can differ by an equal-time commutator:
\begin{equation}
 M_{ij}(0^+)-M_{ij}(\beta^-)
 =\langle[O_i^\dagger,O_j]\rangle_\beta.
 \label{eq:frequency-endpoint-commutator}
\end{equation}
Periodicity relates $G_E(\beta^-)$ to $G_E(0^-)$, while the Fourier boundary term compares it with $G_E(0^+)$. The $XX$ entry has equal endpoint limits, but mixed entries can jump. We must therefore keep $\Delta$ in the Matsubara equations. If a Hamiltonian image falls outside the ambient space, we either enlarge that space or impose only the cutoff-safe source equations.

\paragraph{Fourier positivity.}
Throughout this section, positivity means positive semidefiniteness. At finite cutoff, these are necessary conditions on a thermal kernel. For the Fourier polynomial $f(\tau)=\sum_{a=0}^{N_f}e^{-i\nu_a\tau}c_a$, pointwise positivity of $M(\tau)$ gives
\begin{equation}
\sum_{a,b=0}^{N_f}c_a^\dagger \mathsf F_{b-a}c_b
 =\frac1\beta\int_0^\beta f(\tau)^\dagger M(\tau)f(\tau)\,d\tau\geq0.
 \label{eq:thermal-frequency-display-1}
\end{equation}
Thus the finite block Toeplitz matrix satisfies
\begin{equation}
 \mathcal T_{N_f}=(\mathsf F_{b-a})_{a,b=0}^{N_f}\succeq0.
 \label{eq:quartic-frequency-toeplitz}
\end{equation}
This condition relates the full complex Fourier matrices. Positivity is imposed on their joint moment matrices, with the adjoint relations fixing the connection between positive and negative frequencies.

The thermal spectral construction uses a matrix measure for the whole operator space. Replacing the thermal trace by the expectation in \(|\Omega\rangle\) recovers the ground-state spectral measure on $[0,\infty)$ (such as $\dd\rho_O$ in Eq.~\eqref{eq:current-general-spectral-moments} for the complete current $\mathcal O$, whose one-point function vanishes). In the thermal trace, both signs of the transition energy can contribute. With $Z_\beta=\Tr e^{-\beta H}$, its single matrix-measure definition is
\begin{equation}
 \begin{aligned}
 (dR_\beta)_{ij}(\omega)
 &=\frac1{Z_\beta}\sum_{a,b}e^{-\beta E_a}
   \langle a|O_i^\dagger|b\rangle\langle b|O_j|a\rangle
   \,\delta_{E_b-E_a}(d\omega),\\
 M(\tau)&=\int_{\mathbb R}e^{-\tau\omega}\,dR_\beta(\omega),
 \qquad \int_{\mathbb R}dR_\beta=M^{(0)}.
 \end{aligned}
 \label{eq:frequency-matrix-wightman-measure}
\end{equation}
The normalized color trace is included for matrix-valued operators. As in the ground-state case, this is a positive matrix measure, including any discrete spectral contributions. Boltzmann weights enter the thermal state average.

Integrating the Euclidean representation yields
\begin{equation}
\mathsf F_n=\frac1\beta\int_{\mathbb R}
       \frac{1-e^{-\beta\omega}}{\omega+i\nu_n}dR_\beta(\omega).
 \label{eq:frequency-spectral-fourier}
\end{equation}
For $n=0$ the removable zero-frequency value of this kernel is one; for $n\ne0$ it is zero. Taking the Hermitian part gives
\begin{equation}
 A_n=\frac1\beta\int_{\mathbb R}
 \frac{\omega(1-e^{-\beta\omega})}{\omega^2+\nu_n^2}
 \,dR_\beta(\omega)\succeq0\qquad(n>0).
 \label{eq:general-frequency-cosine-positive}
\end{equation}
We note that the sign works on both halves of the real axis. For $\omega>0$, both numerator factors are positive; for $\omega<0$, both are negative. Their product is nonnegative in either case. Positivity of $dR_\beta$ then gives $c^\dagger A_nc\geq0$ for every $c$. The kernel vanishes at zero frequency, so conserved directions can be null. Conserved directions lie in its null space. Also, $A_0=\mathsf F_0\succeq0$ follows from its positive spectral kernel, or directly by integrating $M(\tau)\succeq0$.

We use $I$ for the source indices, $\mathsf R_{N_f}$ for the omitted-frequency matrix, and $\mathsf C$ for the source contact matrix. These are distinct from the Toeplitz matrix $\mathcal T_{N_f}$ and scalar Euclidean correlator $C_O$. With the required endpoint limits and finite source transfer moments, Fourier endpoint convergence and the spectral EOM give
\begin{align}
 \mathsf R_{N_f}
 &=\frac{M^{(0)}+M^{(\beta)}}2
        -A_0-2\sum_{n=1}^{N_f}A_n
   =2\sum_{n>N_f}A_n\succeq0,\nonumber\\
 \mathsf C
 &:=-\Delta_{I,:}D
   =\frac1\beta\int_{\mathbb R}
      \omega(1-e^{-\beta\omega})(dR_\beta)_{I,I}
   =\mathsf C^\dagger\succeq0,\nonumber\\
 A_{n,I,I}&\preceq\frac{\mathsf C}{\nu_n^2},\qquad
 0\preceq\mathsf R_{N_f,I,I}\preceq c_{N_f}\mathsf C,\nonumber\\
 c_{N_f}&=2\sum_{n>N_f}\frac1{\nu_n^2}
 =\frac{\beta^2}{2\pi^2}
 \left(\frac{\pi^2}{6}-\sum_{n=1}^{N_f}\frac1{n^2}\right).
 \label{eq:quartic-frequency-tail}
\end{align}
The equations for $D$ give $(dR_\beta)_{I,:}D=\omega(dR_\beta)_{I,I}$. To obtain the upper bound, we replace $(\omega^2+\nu_n^2)^{-1}$ by $\nu_n^{-2}$ in the positive integral and sum the omitted modes. We retain the remainder as a positive bounded matrix.

For an exactly conserved source combination $q$, $Dq=0$. Embedding these combinations as ambient columns $Q$ gives $\mathsf F_nQ=0$ for $n>0$ and $\mathsf R_{N_f}Q=0$. We impose these relations and compress the PSD matrices to the complement of the known null directions. The finite Toeplitz, cosine, and tail conditions define a moment relaxation of a continuous thermal kernel.

\paragraph{Constraints that couple Fourier coefficients to moments.}
For a Hermitian source $O=\sum_i c_iO_i$, use the scalar projection $dR_{\beta,O}=c^\dagger dR_\beta c$, with $C_O=c^\dagger Mc$ and $\mathsf F_{O,n}=c^\dagger \mathsf F_nc$. The same scalar measure determines the Wightman and Euclidean transforms. The new thermal relation is
\begin{equation}
 dR_{\beta,O}(-\omega)=e^{-\beta\omega}dR_{\beta,O}(\omega)
 \qquad(\omega>0).
 \label{eq:Rbeta-detailed-balance}
\end{equation}
The scalar Fourier transform is the projection of Eq.~\eqref{eq:frequency-spectral-fourier}. The moment convention is the same as in the main text, now on the full real axis:
\begin{equation}
 s_k[O]=\int_{\mathbb R}\omega^k\,dR_{\beta,O}(\omega),\qquad
 s_{a+b}[O]=\langle V_a^\dagger V_b\rangle_\beta,
 \quad V_a=\operatorname{ad}_H^aO.
 \label{eq:quartic-frequency-spectral}
\end{equation}
The second relation follows from stationarity. The Hankel matrices $\mathcal H_O=(s_{a+b}[O])_{a,b}$ are therefore endpoint Gram compressions; only indices with descendants are used. The $s_k$ are moments of this positive Wightman measure.

Write $w_O=R_{\beta,O}(\{0\})$. A zero-frequency atom is allowed. Define the folded measures by
\begin{align}
 d\nu_O(\omega)&=(1+e^{-\beta\omega})dR_{\beta,O}(\omega)
 \qquad(\omega>0),\nonumber\\
 d\mu_O(\omega)&=\omega(1-e^{-\beta\omega})dR_{\beta,O}(\omega)
 \qquad(\omega>0),\nonumber\\
 \nu_O(\{0\})&=w_O,\qquad\mu_O(\{0\})=0.
 \label{eq:joint-spectral-folded-measures}
\end{align}
The zero atom is included once.

Detailed balance gives
\begin{align}
 s_{2j}[O]&=\int_{[0,\infty)}\omega^{2j}\,d\nu_O,
 \qquad s_{2j+1}[O]=\int_{(0,\infty)}\omega^{2j}\,d\mu_O,\nonumber\\
 \mathsf F_{O,n}&=\frac{2}{\beta}\int_{(0,\infty)}
            \frac{d\mu_O}{\omega^2+\nu_n^2}\quad(n>0),\nonumber\\
 \mathsf F_{O,0}&=w_O+\frac{2}{\beta}\int_{(0,\infty)}
       \frac{1-e^{-\beta\omega}}{\omega}\,dR_{\beta,O}(\omega).
 \label{eq:joint-spectral-moment-kernels}
\end{align}
The even and odd moments therefore constrain measures related by $d\mu_O=\omega\tanh(\beta\omega/2)\,d\nu_O$. We would lose this relation if we optimized the two moment lists separately.

A finite geometric identity gives the exact, signed remainder
\begin{equation}
 \frac2\beta\sum_{j=0}^{n_{\rm tail}}
 \frac{(-1)^j s_{2j+1}[O]}{\nu_n^{2j+2}}-\mathsf F_{O,n}
 =\frac{2(-1)^{n_{\rm tail}}}{\beta\nu_n^{2n_{\rm tail}+2}}
 \int_{(0,\infty)}\frac{\omega^{2n_{\rm tail}+2}}{\omega^2+\nu_n^2}\,d\mu_O,
 \qquad n>0.
 \label{eq:quartic-frequency-remainder}
\end{equation}
Even $n_{\rm tail}$ gives an upper bound and odd $n_{\rm tail}$ a lower bound on $\mathsf F_{O,n}$. This uses the available moments without replacing the omitted spectrum by a truncated asymptotic series.

At the endpoint, define the exact scalar omitted-mode weight
\begin{equation}
 t_{O,N_f}:=c^\dagger\mathsf R_{N_f}c
 =2\sum_{n>N_f}\mathsf F_{O,n}.
\end{equation}
Multiplying the signed bound from Eq.~\eqref{eq:quartic-frequency-remainder} by two and summing over $n>N_f$ uses
\begin{equation}
 \sum_{n>N_f}\nu_n^{-2j-2}
 =\left(\frac\beta{2\pi}\right)^{2j+2}
   \zeta(2j+2,N_f+1).
\end{equation}
It follows that $(-1)^{n_{\rm tail}}[U_{O,n_{\rm tail}}^{(N_f)}-t_{O,N_f}]\geq0$, where
\begin{equation}
 U_{O,n_{\rm tail}}^{(N_f)}=
 \frac4\beta\sum_{j=0}^{n_{\rm tail}}(-1)^j s_{2j+1}[O]
 \left(\frac\beta{2\pi}\right)^{2j+2}
 \zeta(2j+2,N_f+1).
 \label{eq:quartic-frequency-summed-tail}
\end{equation}
The scalar leading-contact sum is
\begin{equation}
 c_{N_f}^O(\tau)=\frac{4s_1[O]}\beta\sum_{n>N_f}\frac{\cos(\nu_n\tau)}{\nu_n^2}.
 \label{eq:thermal-frequency-display-5}
\end{equation}
Even $n_{\rm tail}$ therefore gives an upper bound on $t_{O,N_f}$ and odd $n_{\rm tail}$ a lower bound. In the inverse-Fourier runs these are endpoint-tail constraints; unlike $c_{N_f}^O(\tau)$, they constrain the tail at the thermal endpoint. In particular, $U_{O,0}^{(N_f)}=c_{N_f}^O(0)$ is the leading contact upper bound on the endpoint tail. These inequalities constrain the omitted modes through alternating upper and lower envelopes. Their scalar nonnegativity constraints are $1\times1$ PSD cones and are included in the same program below. To specify the run precisely, let $\mathcal I_O$ contain the nonnegative integers $n_{\rm tail}$ for which all moments $s_1[O],s_3[O],\ldots,s_{2n_{\rm tail}+1}[O]$ are included. Set $\mathcal I_O^{\rm freq}=\mathcal I_O$ for the spectral-moment and inverse-Fourier runs, and let $\mathcal I_O^{\rm tail}=\mathcal I_O$ only for the inverse-Fourier runs; the corresponding sets are empty otherwise. Thus the basic Matsubara run uses neither family. As in the complete time-domain primal, a lower bound on a real linear objective $\mathcal L$ is written as a joint minimization:
\begingroup\small
\begin{equation}
\begin{aligned}
 p^{\rm low}_{\mathcal L}
 =\inf_{y,\,A_0,\ldots,A_{N_f},\,S_1,\ldots,S_{N_f}}
 \quad&\mathcal L(y,\mathsf F)\\
 \mathrm{subject\ to}\quad
 &y\in\mathfrak S_L,\\
 &M^{(0)}=M^{(0)}(y),\quad
   M^{(\beta)}=\mathcal K(M^{(0)}),\quad
   M^{(0)},M^{(\beta)}\succeq0,\\
 &A_n=A_n^\dagger,\quad S_n=S_n^\dagger,\quad S_0=0,\\
 &\mathsf F_n=A_n+iS_n,\quad \mathsf F_{-n}=\mathsf F_n^\dagger,\quad
   \mathsf F_n=\mathcal K(\mathsf F_{-n}),\\
 &(\mathsf F_n)_{ij}=0\quad\text{for opposite symmetry-parity sectors},\\
 &\Delta=(M^{(\beta)}-M^{(0)})/\beta,\\
 &-\mathsf F_nD=\Delta_{:,I}+i\nu_n\mathsf F_{n,:,I},\\
 &-D^\dagger \mathsf F_n=\Delta_{I,:}+i\nu_n\mathsf F_{n,I,:},\\
 &\mathsf F_{0,\mathbf1\mathbf1}=1,\quad
   \mathsf F_nQ=0\quad(1\leq n\leq N_f),\\
 &\mathcal T_{N_f}=(\mathsf F_{b-a})_{a,b=0}^{N_f}\succeq0,
   \quad A_n\succeq0\quad(0\leq n\leq N_f),\\
 &\mathsf R_{N_f}=(M^{(0)}+M^{(\beta)})/2
       -A_0-2\sum_{n=1}^{N_f}A_n,\\
 &\mathsf R_{N_f}Q=0,\qquad\mathsf R_{N_f}\succeq0,\\
 &\mathsf C=-\Delta_{I,:}D=\mathsf C^\dagger\succeq0,
   \quad c_{N_f}\mathsf C-\mathsf R_{N_f,I,I}\succeq0,\\
 &s_{a+b}[O]=\langle V_a^\dagger V_b\rangle_y,\quad
   V_a=\operatorname{ad}_H^aO,\quad\mathcal H_O\succeq0,\\
 &(-1)^{n_{\rm tail}}\!\left[\frac2\beta\sum_{j=0}^{n_{\rm tail}}
       \frac{(-1)^j s_{2j+1}[O]}{\nu_n^{2j+2}}-\mathsf F_{O,n}\right]\geq0,
   \quad n_{\rm tail}\in\mathcal I_O^{\rm freq},\quad1\leq n\leq N_f,\\
 &(-1)^{n_{\rm tail}}\!\left[U_{O,n_{\rm tail}}^{(N_f)}
       -c^\dagger\mathsf R_{N_f}c\right]\geq0,
   \quad n_{\rm tail}\in\mathcal I_O^{\rm tail}.
\end{aligned}
\label{eq:frequency-complete-finite-primal}
\end{equation}
\endgroup
We impose the $D$ equations only for cutoff-safe source images, and the static and spectral equalities only for retained moments. The relation $Dq=0$ makes the contact matrix vanish on conserved source directions. Endpoint Gram positivity already implies the displayed Hankel cones, and supplies them through the endpoint matrices. The final two rows collect the finite-frequency and omitted-mode inequalities with the run-dependent index sets specified above. For Euclidean reconstruction, the uniform allowance $\epsilon_{N_f}^O$ in Eq.~\eqref{eq:quartic-frequency-reconstruction} is applied to the optimized objective; it accounts for the omitted tail.

\paragraph{Joint optimization and Euclidean reconstruction.}
We use the joint program in Eq.~\eqref{eq:frequency-complete-finite-primal} for the retained Fourier sum and its contact correction. Its static input consists of the moment identities, Gram positivity, and product envelopes.

For a Hermitian bosonic source $O$, $\mathsf F_{O,n}$ is real and even in $n$. The contact contribution is fixed by the equal-time algebra, rather than introduced as an independent fit parameter. Thermal stationarity and the spectral definition give
\begin{equation}
s_1[O]=\langle O[H,O]\rangle_\beta
       =\frac12\langle[O,[H,O]]\rangle_\beta,
 \qquad
 C_O'(0^+)=-s_1[O],\quad C_O'(\beta^-)=s_1[O].
 \label{eq:thermal-frequency-display-2}
\end{equation}
The normalized color trace is understood for matrix-valued sources. The equality $C_O(0^+)=C_O(\beta^-)$ makes the periodic correlator continuous, while its first derivative has a jump of $-2s_1[O]$ across the thermal seam. The distributional second derivative therefore contains $-2s_1[O]\delta_\beta(\tau)$, with $\delta_\beta$ the periodic delta function. This derivative contact contribution gives, after two integrations by parts for $n\ne0$,
\begin{equation}
\mathsf F_{O,n}=\frac{2s_1[O]}{\beta\nu_n^2}
 -\frac1{\beta\nu_n^2}\int_0^\beta
 e^{-i\nu_n\tau}C_O''(\tau)\,d\tau,
 \label{eq:thermal-frequency-display-3}
\end{equation}
where $C_O''$ inside the integral is the ordinary interior derivative. Equivalently, this is the leading part of the folded kernel in Eq.~\eqref{eq:joint-spectral-moment-kernels}. With finite $s_3[O]$, its leading term is $2s_1[O]/(\beta\nu_n^2)$ and the correction is of order $\nu_n^{-4}$. Only the leading contribution of the omitted modes is summed into $c_{N_f}^O$. Using
\begin{equation}
\sum_{n=1}^{\infty}\frac{\cos(2\pi nv)}{n^2}
 =\pi^2 B_2(v),\qquad B_2(v)=v^2-v+\frac16,
 \quad0\leq v\leq1,
 \label{eq:thermal-frequency-display-4}
\end{equation}
the leading-contact sum in Eq.~\eqref{eq:thermal-frequency-display-5} has the closed form
\begin{equation}
 c_{N_f}^O(\tau)=\beta s_1[O]B_2(\tau/\beta)
 -\frac{4s_1[O]}\beta\sum_{n=1}^{N_f}
 \frac{\cos(\nu_n\tau)}{\nu_n^2}.
 \label{eq:quartic-frequency-contact}
\end{equation}
The omitted-frequency tail is the sum of the contact term and a remainder. Subtracting the leading term from the exact positive-measure integral gives
\begin{equation}
\begin{aligned}
 \delta \mathsf F_{O,n}&:=\mathsf F_{O,n}-\frac{2s_1[O]}{\beta\nu_n^2}
 =-\frac2{\beta\nu_n^2}\int_{(0,\infty)}
       \frac{\omega^2}{\omega^2+\nu_n^2}\,d\mu_O,\\
 -\frac{2s_3[O]}{\beta\nu_n^4}&\leq\delta \mathsf F_{O,n}\leq0.
 \end{aligned}
 \label{eq:thermal-frequency-display-6}
\end{equation}
Thus $r_{N_f}^O(\tau):=2\sum_{n>N_f}\cos(\nu_n\tau)\delta \mathsf F_{O,n}$ is an absolutely convergent residual tail. If $s_3[O]\leq s_3^+[O]$ throughout the chosen feasible set, then
\begin{equation}
|r_{N_f}^O(\tau)|
 \leq\frac{4s_3^+[O]}\beta\sum_{n>N_f}\nu_n^{-4}
 =\frac{4s_3^+[O]}\beta
   \left(\frac\beta{2\pi}\right)^4\zeta(4,N_f+1),
 \label{eq:thermal-frequency-display-7}
\end{equation}
uniformly for $0\leq\tau\leq\beta$, where $\zeta(p,q)=\sum_{\ell=0}^{\infty}(\ell+q)^{-p}$ is the Hurwitz zeta function. This gives the reconstruction bound
\begin{equation}
 \left|C_O(\tau)-\mathsf F_{O,0}
 -2\sum_{n=1}^{N_f}\cos(\nu_n\tau)\mathsf F_{O,n}
 -c_{N_f}^O(\tau)\right|\leq\epsilon_{N_f}^O,
 \quad
 \epsilon_{N_f}^O=\frac{4s_3^+[O]}\beta
 \left(\frac{\beta}{2\pi}\right)^4\zeta(4,N_f+1).
 \label{eq:quartic-frequency-reconstruction}
\end{equation}
We optimize the sum and contact term jointly, then subtract or add the uniform allowance. The coefficients with $n\leq N_f$ are full Fourier variables; the contact sum $c_{N_f}^O$ covers $n>N_f$. The allowance bounds the omitted corrections uniformly and decreases as $N_f^{-3}$ at fixed $\beta$ and $s_3^+[O]$. These estimates control Fourier truncation on the Euclidean thermal circle. Finite-real-time Wightman bounds additionally use direct real-time constraints to control analytic continuation~\cite{JarrellGubernatis}.

\paragraph{Continuous-support spectral weights and joint moment bounds.}
The window objectives use the restriction of $R_{\beta,O}$ to $[0,\infty)$. Their moment constraints use the folded kernels in Eq.~\eqref{eq:joint-spectral-moment-kernels}, keeping the zero atom separate from the positive-frequency continuum.

We divide $[0,\infty)$ into finite windows and a final infinite tail. In each window we keep local moments, their Hankel and support-localizing PSD matrices, and a spectral-mass variable. Upper and lower bounds on the monotone thermal factors link the two moment sequences to this mass. For example, on $I_r=[a_r,b_r]$, each $j$ obeys
\begin{equation}
 a_r\tanh(\beta a_r/2)\int_{I_r}\omega^{2j}d\nu_O
 \ \leq\ \int_{I_r}\omega^{2j}d\mu_O
 \ \leq\ b_r\tanh(\beta b_r/2)\int_{I_r}\omega^{2j}d\nu_O.
 \label{eq:joint-spectral-thermal-envelopes}
\end{equation}
For $b_r=\infty$, we keep only the lower inequality. The zero atom is treated separately. A positive-measure lift and local polynomial enclosures, with bounded remainders, handle the rational Fourier kernels.

These constraints give a finite-moment relaxation of the common spectral measure, with continuous support in each window and an explicit infinite tail.

For a fixed window $I$, minimize and maximize its mass over this joint relaxation to obtain $L(I)\leq R_{\beta,O}(I)\leq U(I)$. The plotted quantity for a finite window is
\begin{equation}
 \overline R_{\beta,O}^{\,I}:=\frac{R_{\beta,O}(I)}{|I|},
 \qquad
 \mathcal W_{\beta,O}(\Omega):=R_{\beta,O}([0,\Omega]).
 \label{eq:joint-spectral-bin-cumulative}
\end{equation}
The first quantity averages the weight over a bin; the second is the unnormalized cumulative positive-frequency weight. Positivity lets us combine lower bounds from subsets and upper bounds from supersets without interpolation. We can also subtract an upper cover of the complementary tail from a total-weight lower bound to improve a cumulative lower bound. Between cumulative knots, monotonicity makes the left lower endpoint and right upper endpoint valid bounds.

Each spectral mass is optimized separately. Joint spectral-shape information is obtained by optimizing combinations of these masses over one common moment assignment.

\subsection{Quartic MQM specialization of frequency bootstrap}
\label{subsubsec:quartic-frequency-results}

\paragraph{Model and operator substitution.}
For the numerical example, we use ungauged planar quartic MQM with $V(X)=X^2/2+gX^4$ and $\beta=g=1$. Here the coefficient of $X^4$ is one, whereas the ground-state complex-time example in Eq.~\eqref{eq:model} uses coefficient $1/4$. The two examples therefore use different coupling and state inputs. Using $\Pi=-iP$, the Hamiltonian images are
\begin{equation}
 [H,X]=\Pi,\qquad [H,\Pi]=X+4gX^3.
 \label{eq:quartic-frequency-H-images}
\end{equation}
This fixes the matrix $D$ in the general frequency equations. The weighted source cutoff uses $w(X)=1$, $w(\Pi)=2$, and $w(O)\leq L/2$. At Level 6,
\begin{equation}
 \mathcal S_6=\{1,X,X^2,\Pi,X^3,X\Pi,\Pi X\},
 \label{eq:quartic-frequency-source}
\end{equation}
and we add $X^4,X^2\Pi,X\Pi X,\Pi X^2,\Pi^2$ to the ambient list. We reduce these ordered matrix words with planar contact identities; their canonical contractions reflect the matrix color-loop structure. We use the same static constraints and product envelopes as before, and assemble both endpoint matrices from those moments, with $M^{(\beta)}=B$ and $B_{ij}=\langle O_jO_i^\dagger\rangle_\beta$. We use $x_{2j}=\langle\tr X^{2j}\rangle_\beta$, in particular $x_4$ and $x_6$.

In this real adjoint-parity basis, $A_n,S_n$ are real symmetric, opposite-parity blocks vanish, and Eq.~\eqref{eq:general-frequency-KMS} reduces to
\begin{equation}
 A_n=\mathsf U_\dagger^TA_n\mathsf U_\dagger,\qquad S_n=-\mathsf U_\dagger^TS_n\mathsf U_\dagger.
 \label{eq:quartic-frequency-KMS}
\end{equation}
We eliminate exact row relations before assembly. Level 6 uses the existing lift of $x_2^2$, and Level 8 also uses the lift of $x_2x_4$. Convex outer envelopes relate the lifted products to the static moments. The frequency cutoff $N_f$ counts the retained positive Matsubara modes.

For $O=X$, substitution into the general Wightman identities gives
\begin{align}
 s_0&=x_2,&s_1&=\tfrac12,&s_2&=x_2+4gx_4,
 &s_3&=\tfrac12+4gx_2,\nonumber\\
 s_4&=x_2+8gx_4+16g^2x_6,
 &s_5&=\tfrac12+8gx_2+16g^2x_4+24g^2x_2^2.
 \label{eq:quartic-frequency-low-s}
\end{align}
We evaluate the lifted static products consistently with the chosen outer relaxation. For $X,X^2,X^3$, we impose every available instance of Eq.~\eqref{eq:quartic-frequency-remainder}.

\paragraph{Fourier coefficients and Wightman-moment bounds.}
We obtain the Level-6, $N_f=4$ intervals in Table~\ref{tab:quartic-frequency-F} by optimizing each component independently. The 12-word ambient Toeplitz matrix has order $60$. All 96 parity-allowed real and imaginary upper-triangle source components at $n=0,1,2$ have finite two-sided bounds. The three diagonal imaginary parts displayed in the table vanish.
\begin{table}[htbp]
\centering\small
\caption{Thermal quartic-MQM Fourier bounds at $\beta=g=1$; $\mathsf F_n=\beta^{-1}\int_0^\beta e^{-i\nu_n\tau}M(\tau)d\tau$. Endpoints are rounded outward.}
\label{tab:quartic-frequency-F}
\begin{tabular}{@{}cccc@{}}
\toprule
$n$ & $\Ree \mathsf F_n[X,X]$ & $\Ree \mathsf F_n[X^2,X^2]$
    & $\Ree \mathsf F_n[\Pi,\Pi]$\\
\midrule
0 & $[0.266132,0.305181]$ & $[0.174998,0.200349]$ & $1$\\
1 & $[0.022978,0.023174]$ & $[0.011844,0.014219]$
  & $[0.085153,0.092861]$\\
2 & $[0.0061746,0.0061879]$ & $[0.003849,0.004367]$
  & $[0.022856,0.024953]$\\
\bottomrule
\end{tabular}
\end{table}
The separately optimized equal-time intervals are
\begin{equation}
 x_2\in[0.337615,0.380166],\quad
 x_4\in[0.222771,0.237834],\quad
 \langle\tr P^2\rangle_\beta\in[1.248574,1.316150].
 \label{eq:quartic-frequency-static-bounds}
\end{equation}

Table~\ref{tab:quartic-frequency-spectral} shows the Level-8 Fourier and spectral-weight moment bounds. We note that canonical commutation fixes $s_1[X]$ exactly. At $N_f=2$, we also obtain $s_0[X^2]\in[0.22275123,0.23618244]$ and $s_0[X^3]\in[0.17007382,0.19490481]$. The upper objectives for $s_6[X^2]$, $s_4[X^3]$, and $s_8[X]$ remain unbounded. Increasing the cutoff from $N_f=2$ to $N_f=4$ reduces the $s_0[X]$ interval width by about 25\%.

\begin{table}[htbp]
\centering\small
\caption{Selected numerical outer bounds on $s_k[X]$ at Level 8. The highest retained even moment has an unbounded upper objective.}
\label{tab:quartic-frequency-spectral}
\begin{tabular}{@{}ccc@{}}
\toprule
$k$ & $N_f=2$ & $N_f=4$\\
\midrule
0 & $[0.33986045,0.36236090]$ & $[0.34453573,0.36135707]$\\
1 & $0.50000000$ & $0.50000000$\\
2 & $[1.23086532,1.30200107]$ & $[1.25044023,1.30087321]$\\
3 & $[1.85943760,1.94945114]$ & $[1.87813435,1.94543335]$\\
4 & $[4.85292588,5.36074325]$ & $[4.94973634,5.34196647]$\\
5 & $[9.55497559,10.31007044]$ & $[9.73168563,10.28194425]$\\
6 & $[33.47315159,38.92749968]$ & $[34.12693320,38.64425905]$\\
7 & $[140.81959025,155.39716843]$
  & $[143.70269073,154.82733695]$\\
8 & $[777.28487218,\infty)$ & $[800.95452310,\infty)$\\
\bottomrule
\end{tabular}
\end{table}

The numerical validation of the frequency-domain optimizations and the diagnostic component scan is collected in Appendix~\ref{app:audit-quartic}.

\paragraph{Comparison with the Euclidean time-domain bootstrap.}
\label{subsubsec:quartic-frequency-time-compare}
For a direct comparison, we use the \emph{same} Level-6 matrix-word algebra, $\beta=g=1$, and the common input intervals
\begin{equation}
 \begin{aligned}x_2&\in[0.33759528256133436,\,0.38018587194796216],\\
 x_4&\in[0.22275123249530418,\,0.23785372951709540].\end{aligned}
 \label{eq:quartic-frequency-input-intervals}
\end{equation}
Each endpoint is obtained from the separate static optimization by adding an outward allowance $2\times10^{-5}$ (subtracting it at the lower end). These wider inputs define the same product envelopes in both comparison methods. We set $O=X$ in Eqs.~\eqref{eq:quartic-frequency-contact}--\eqref{eq:quartic-frequency-reconstruction} and keep $N_f=2,4,8$ positive modes. The model identities give $s_1[X]=1/2$ and $s_3^+[X]=1/2+4u$, where $u=0.38018587194796216$ is the common upper input for $x_2$. We obtain the leading contact term $\mathsf F_n[X,X]\sim(\beta\nu_n^2)^{-1}$, and the contact sum becomes
\begin{equation}
 c_{N_f}^{X}(\tau)=\frac{\beta}{2}B_2(\tau/\beta)
 -\frac{2}{\beta}\sum_{n=1}^{N_f}
 \frac{\cos(\nu_n\tau)}{\nu_n^2}.
 \label{eq:quartic-frequency-contact-X}
\end{equation}
We also impose the available alternating finite-frequency inequalities for $X,X^2,X^3$. Each endpoint in Table~\ref{tab:quartic-frequency-time-compare} is optimized \emph{jointly} over one static assignment and Fourier variables, then enlarged by the uniform remainder in Eq.~\eqref{eq:quartic-frequency-reconstruction}.

The frequency reconstruction result and its comparison to the direct time-domain bootstrap at four Euclidean nodes are shown in Table~\ref{tab:quartic-frequency-time-compare}. For the time-domain comparison, we solve a separate Euclidean dual SDP on $[0,\beta/2]$. It uses the same static cones and product envelope, full ambient KMS reflection, the matrix ODE from Eq.~\eqref{eq:quartic-frequency-eom}, and piecewise polynomial matrix-SOS positivity. We put the target time at an interval knot. Degree-six and degree-eight multipliers are optimized separately, and we report the stronger accepted endpoint at each time.

\begin{table}[htbp]
\centering\small
\caption{Numerically checked Level-6 bounds on the same thermal Euclidean correlator $C(\tau)$, using joint Fourier reconstruction and the independent time-domain matrix-SOS dual.}
\label{tab:quartic-frequency-time-compare}
\begin{tabular}{@{}ccccc@{}}
\toprule
$N_f$ & $\tau$ & Fourier lower & Fourier upper
      & time-domain SOS interval\\
\midrule
2 & 0.125 & 0.29156834 & 0.32227646 & $[0.29173771,0.32212314]$\\
2 & 0.250 & 0.25591337 & 0.28682303 & $[0.25600291,0.28657999]$\\
2 & 0.375 & 0.23529469 & 0.26636874 & $[0.23537228,0.26611513]$\\
2 & 0.500 & 0.22847735 & 0.25960861 & $[0.22862810,0.25943202]$\\
4 & 0.125 & 0.29171311 & 0.32216647 & $[0.29173771,0.32212314]$\\
4 & 0.250 & 0.25597904 & 0.28662831 & $[0.25600291,0.28657999]$\\
4 & 0.375 & 0.23535616 & 0.26616908 & $[0.23537228,0.26611513]$\\
4 & 0.500 & 0.22860193 & 0.25947591 & $[0.22862810,0.25943202]$\\
8 & 0.125 & 0.29173168 & 0.32213816 & $[0.29173771,0.32212314]$\\
8 & 0.250 & 0.25599730 & 0.28659957 & $[0.25600291,0.28657999]$\\
8 & 0.375 & 0.23536669 & 0.26613203 & $[0.23537228,0.26611513]$\\
8 & 0.500 & 0.22862246 & 0.25944947 & $[0.22862810,0.25943202]$\\
\bottomrule
\end{tabular}
\end{table}

At the four comparison nodes, the largest Fourier/time-SOS endpoint difference decreases from $2.54\times10^{-4}$ at $N_f=2$ to $5.40\times10^{-5}$ at $N_f=4$ and $1.96\times10^{-5}$ at $N_f=8$. The corresponding uniform Fourier remainders are $1.03\times10^{-4}$, $1.85\times10^{-5}$, and $2.80\times10^{-6}$ (Fig.~\ref{fig:l12}). Both the independent method comparison and the decreasing analytic remainder support the stability of these finite-cutoff intervals.

\begin{figure}[htbp]
\centering
 \safeincludegraphics[width=0.95\textwidth]{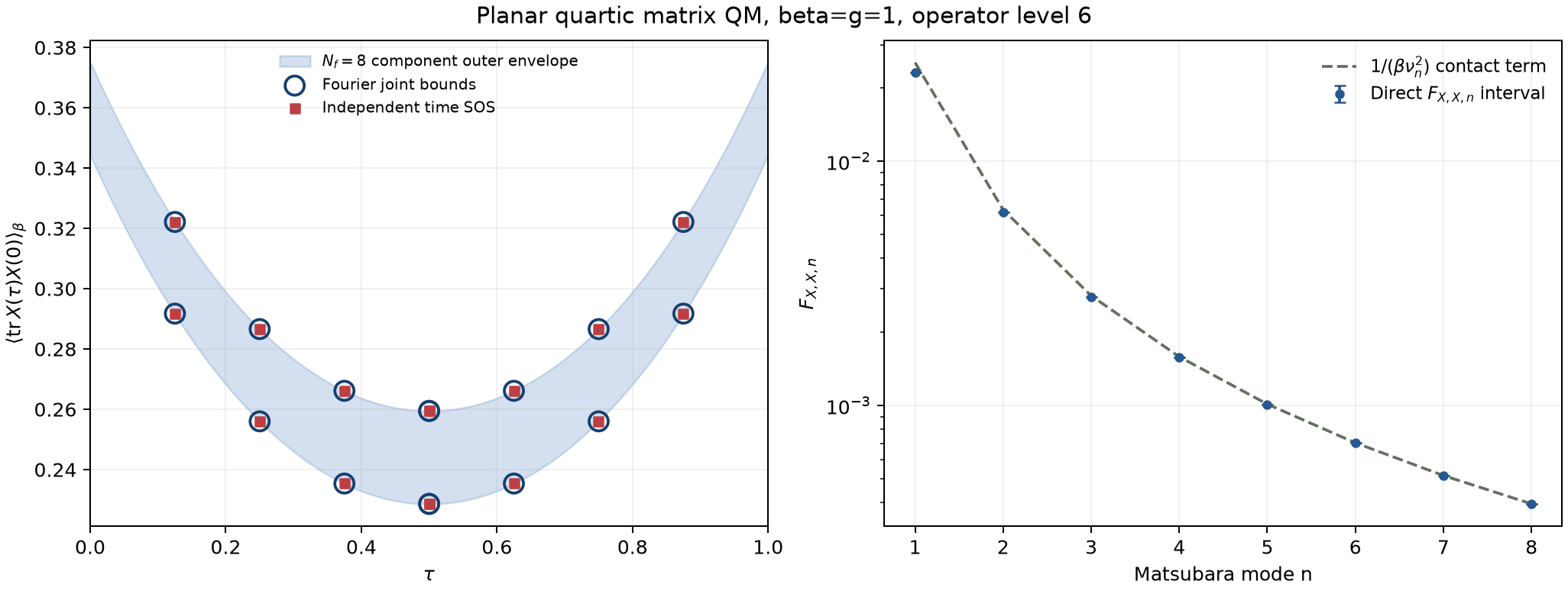}
\caption{Level-6 Euclidean time-domain and frequency-domain bounds for planar quartic MQM at $\beta=g=1$. Left: large open blue circles are the joint Fourier-reconstruction endpoints and small filled red squares are the independent SOS endpoints from the $N_f=8$ rows of Table~\ref{tab:quartic-frequency-time-compare}; the blue shaded envelope uses the Fourier intervals, the omitted-mode contact sum $c_8^X(\tau)=2\sum_{n>8}\cos(\nu_n\tau)/(\beta\nu_n^2)$, and the residual allowance $\pm\epsilon_8^X$ from Eq.~\eqref{eq:quartic-frequency-reconstruction}; its thermal endpoints use separate equal-time bounds. Right: error bars show the full $\mathsf F_n[X,X]$ intervals for $n=1,\ldots,8$, and the dashed line shows their algebraically fixed leading contact term $1/(\beta\nu_n^2)$, whose omitted-mode inverse Fourier sum supplies the left-panel correction.}
\label{fig:111}
\end{figure}

\begin{figure}[htbp]
\centering
 \safeincludegraphics[width=0.95\textwidth]{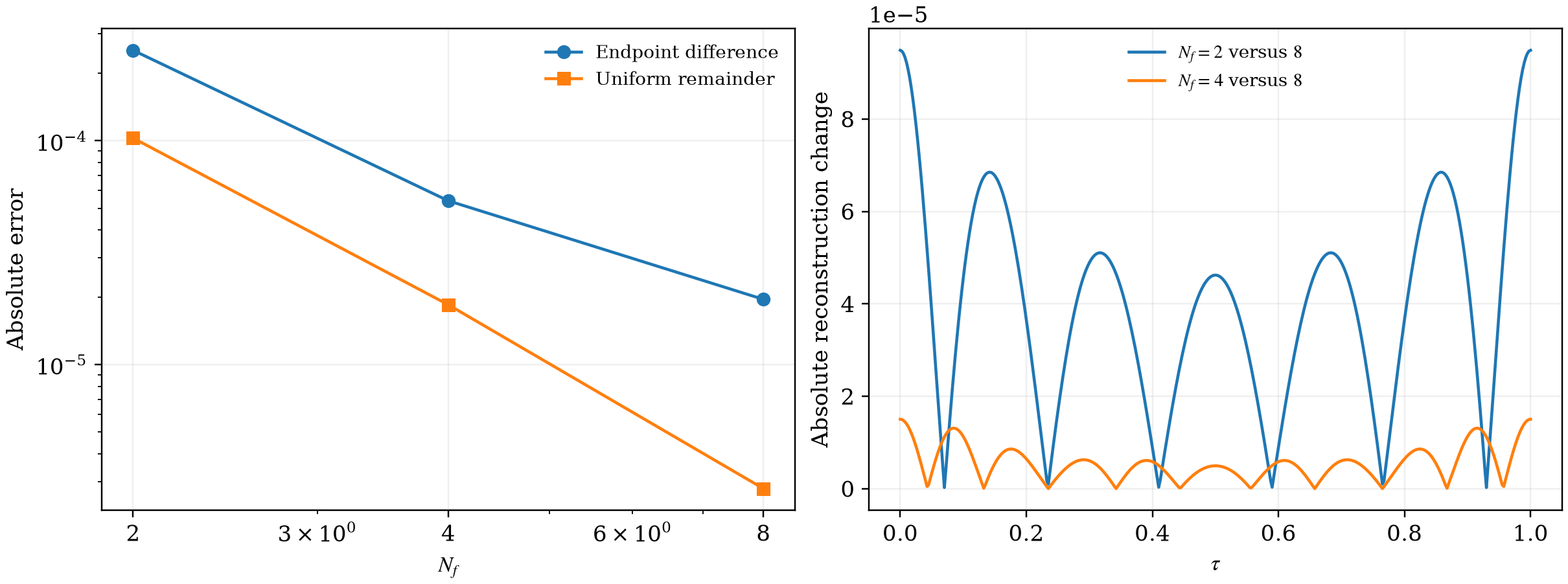}
\caption{Convergence with the positive Matsubara frequency cutoff $N_f$ for Level-6 planar quartic MQM at $\beta=g=1$. Left: largest endpoint discrepancy between joint Fourier reconstruction and the time-domain SOS dual, alongside the uniform inverse-Fourier remainder bound $\epsilon_{N_f}^X$. Right: difference in the contact-corrected reconstruction of a single joint feasible solution between $N_f=2,4$ and $N_f=8$.}
\label{fig:l12}
\end{figure}

Figure~\ref{fig:111} compares the reconstruction including the contact correction with the optimized Fourier coefficients. For $O=X$, the equal-time algebra fixes $s_1[X]=1/2$, so the leading high-frequency coefficient is $1/(\beta\nu_n^2)$. The dashed line in the right panel displays this coefficient for each mode, whereas its error bars are bounds on the full $\mathsf F_n[X,X]$. The left panel uses the full optimized coefficients through $N_f=8$ and adds only the leading contribution of the omitted modes:
\begin{equation}
 \begin{aligned}
 c_8^X(\tau)&=2\sum_{n>8}
       \frac{\cos(\nu_n\tau)}{\beta\nu_n^2},\\
 C_X(\tau)&=\mathsf F_0[X,X]
       +2\sum_{n=1}^{8}\cos(\nu_n\tau)\mathsf F_n[X,X]
       +c_8^X(\tau)+r_8^X(\tau),
 \end{aligned}
\end{equation}
with $|r_8^X(\tau)|\leq\epsilon_8^X\simeq2.80\times10^{-6}$. The right-panel contact curve and left-panel contact correction are the frequency and time representations of the same leading contribution. The latter sums only $n>8$, with the remainder bounding its higher-order corrections; the optimized low modes keep their full Fourier values.

The large open blue circles in the left panel are the jointly optimized Fourier-reconstruction endpoints, including the contact correction and the uniform residual allowance. The small filled red squares are the independent time-domain SOS endpoints. Both use the $N_f=8$ comparison rows of Table~\ref{tab:quartic-frequency-time-compare}; the reflected points follow from $C_X(\beta-\tau)=C_X(\tau)$. Their endpoint differences are only about $5.6\times10^{-6}$ to $2.0\times10^{-5}$, so the different marker sizes make both methods visible without shifting any coordinates. The blue shaded band is a different, generally weaker outer envelope constructed from separately optimized coefficient intervals. At $\tau=0,\beta$ we use the separately optimized equal-time bounds. The right panel of Fig.~\ref{fig:l12} tracks the cutoff sensitivity of a single joint feasible reconstruction across $N_f=2,4,8$.

\section{Gaussian-state dynamics and its short-time comparison with the bootstrap}
\label{app:gaussian-bfss}

We use the Gaussian-state approximation of Ref.~\cite{BuividovichGaussianBFSS} and extend it to the unequal-time correlator in Eq.~\eqref{eq:bfssrt-target}. The equal-time dynamics and initial-state prescription follow that reference; the two-time propagation below is an additional approximation used in this work.

\subsection{Canonical variables and the Gaussian closure}

We use Hermitian $SU(N)$ generators $T^a$, normalized by
\begin{equation}
 \Tr(T^aT^b)=\delta^{ab},\qquad
 f^{abc}=-\ii\Tr(T^a[T^b,T^c]),\qquad
 f^{abc}f^{dbc}=2N\delta^{ad}.
 \label{eq:app-gaussian-color}
\end{equation}
These generators correspond to $\widehat T^a$ in Sec.~\ref{sec:finite-full-color-spin}. The structure constants in this appendix are consequently $\sqrt2$ times those defined using $\Tr(T^aT^b)=\delta^{ab}/2$ there. Indices $a=1,\ldots,g$ run over $g=N^2-1$ color components. We distinguish the canonical color momentum $\Pi_I^a$, with $[X_I^a,\Pi_J^b]=\ii\delta_{IJ}\delta^{ab}$, from rescaled matrix momenta used elsewhere. In the conventions of the reference, the bosonic kinetic term is $\Pi_I^a\Pi_I^a/(2N)$. The variables
\begin{equation}
 y_I^a=\sqrt N X_I^a,\qquad
 \pi_I^a=\Pi_I^a/\sqrt N,\qquad
 [y_I^a,\pi_J^b]=\ii\delta_{IJ}\delta^{ab}
 \label{eq:app-gaussian-scaled-variables}
\end{equation}
have unit mass. This choice leaves the observable normalization unchanged: $\Tr X_I^2/N=\sum_a(y_I^a)^2/N^2$. We set the 't~Hooft coupling to one and keep $d=9$ spatial directions.

For a collective index $A=(I,a)$, define the means and centered covariances within one Gaussian component. Here $\delta y_A=y_A-\mu_A$ and $\delta\pi_A=\pi_A-\nu_A$, and the brackets below denote the quantum expectation in that component:
\begin{align}
 \mu_A&=\langle y_A\rangle,\qquad
 \nu_A=\langle\pi_A\rangle,\nonumber\\
 {\Sigma^{xx}}_{AB}&=\langle\delta y_A\delta y_B\rangle,\qquad
 {\Sigma^{xp}}_{AB}=\tfrac12\langle\{\delta y_A,\delta\pi_B\}\rangle,\nonumber\\
 {\Sigma^{pp}}_{AB}&=\tfrac12\langle\{\delta\pi_A,\delta\pi_B\}\rangle.
 \label{eq:app-gaussian-moments}
\end{align}
The ensemble has vanishing one-point functions, while an individual Gaussian component can have nonzero $\mu$ and $\nu$. For example, the displaced one-coordinate Gaussian wave packet
\begin{equation*}
 \Psi(y)\propto\exp\!\left[-\frac{(y-\mu)^2}{4q}+\ii\nu y\right]
\end{equation*}
has $\langle y\rangle=\mu$, $\langle\pi\rangle=\nu$, and position variance $q$. Our thermal approximation averages over displaced Gaussian components. Inversion symmetry acts on the ensemble, ensuring vanishing averaged means, while individual components can have nonzero centers.

For the fermions, $\psi_r$ denotes a canonically normalized Hermitian Majorana color component, with $r=(a,\alpha)$:
\begin{equation*}
 \psi_r^\dagger=\psi_r,\qquad \{\psi_r,\psi_s\}=\delta_{rs}.
\end{equation*}
These components should be distinguished from the rescaled matrix entries used in the moment bootstrap. Fermion parity makes their one-point functions, and mixed correlators containing an odd number of fermions, vanish in the states considered here. Thus $\delta\psi_r=\psi_r$, and the fermionic second moment is written as
\begin{equation}
 \langle\psi_r\psi_s\rangle=\tfrac12\delta_{rs}+\ii {\Sigma^{\psi\psi}}_{rs},
 \qquad {\Sigma^{\psi\psi}}_{rs}\in\mathbb R,\qquad {\Sigma^{\psi\psi}}^T=-\Sigma^{\psi\psi}.
 \label{eq:app-gaussian-fermion-covariance}
\end{equation}
We note that Hermiticity requires $\langle\psi_r\psi_s\rangle^*=\langle\psi_s\psi_r\rangle$, while the anticommutator fixes their sum to $\delta_{rs}$. These two facts give precisely the decomposition above: $\ii \Sigma^{\psi\psi}$ is Hermitian, even though its off-diagonal entries are imaginary. The product of two distinct Hermitian Majorana operators is anti-Hermitian, so its expectation need not be real.

The symmetrized covariance and the state-dependent antisymmetric part are
\begin{align*}
 V^F_{rs}&=\tfrac12\langle\{\delta\psi_r,\delta\psi_s\}\rangle
          =\tfrac12\delta_{rs},\\
 {\Sigma^{\psi\psi}}_{rs}&=\frac{1}{2\ii}\langle[\delta\psi_r,\delta\psi_s]\rangle.
\end{align*}
In particular, $\operatorname{Var}(\psi_r)=1/2$ is fixed by the canonical algebra. The CAR fixes this variance throughout the evolution. The remaining fermionic two-point information is carried by $\Sigma^{\psi\psi}$. The real symmetric $SO(9)$ matrices $\Gamma^I$ satisfy $\{\Gamma^I,\Gamma^J\}=2\delta_{IJ}\mathbf1_{16}$.

The exact Heisenberg equations give an infinite hierarchy of moments. Within each Gaussian component, Wick's theorem replaces higher moments by means and pair contractions. For example,
\begin{align}
 \langle y_Ay_By_C\rangle
 &=\mu_A\mu_B\mu_C+\mu_A{\Sigma^{xx}}_{BC}+\mu_B{\Sigma^{xx}}_{AC}+\mu_C{\Sigma^{xx}}_{AB},\nonumber\\
 \langle\delta y_A\delta y_B\delta y_C\delta y_D\rangle
 &={\Sigma^{xx}}_{AB}{\Sigma^{xx}}_{CD}+{\Sigma^{xx}}_{AC}{\Sigma^{xx}}_{BD}+{\Sigma^{xx}}_{AD}{\Sigma^{xx}}_{BC}.
 \label{eq:app-gaussian-wick}
\end{align}
The approximation discards independent connected moments above second order within a component. 

\subsection{Self-consistent bosonic and fermionic equations}

The bosonic potential in the scaled variables is
\begin{equation}
 V_B(y)=\frac1{4N}\sum_{I,J,a}
 \bigl(f^{abc}y_I^by_J^c\bigr)^2.
 \label{eq:app-gaussian-potential}
\end{equation}
Let $V_{,AB}$ denote derivatives of this potential, evaluated at $\mu$. For a quartic potential its Gaussian expectation is exactly
\begin{equation}
 \langle V_B\rangle_{\rm G}
 =V_B(\mu)+\tfrac12V_{,AB}(\mu){\Sigma^{xx}}_{AB}
 +\tfrac18V_{,ABCD}{\Sigma^{xx}}_{AB}{\Sigma^{xx}}_{CD},
 \label{eq:app-gaussian-mean-potential}
\end{equation}
where repeated collective indices are summed. The curvature entering the fluctuation equations is
\begin{equation}
 {\mathsf H_{xx}}_{AB}(t)=\langle V_{,AB}\rangle_{\rm G}
 =V_{,AB}(\mu(t))+\tfrac12V_{,ABCD}{\Sigma^{xx}}_{CD}(t).
 \label{eq:app-gaussian-curvature-matrix}
\end{equation}
Thus $\mathsf H_{xx}(t)$ follows the evolving means and covariances self-consistently.

At a given center $\mu$, the fermionic Hamiltonian is quadratic:
\begin{equation}
 H_F=\tfrac12\psi_r h_{rs}(\mu)\psi_s,\qquad
 h=\ii \mathsf L_\psi,\qquad
 {\mathsf L_\psi}_{a\alpha,b\beta}(\mu)
 =\frac1{\sqrt N}f^{acb}\mu_I^c(\Gamma^I)_{\alpha\beta}.
 \label{eq:app-gaussian-fermion-hamiltonian}
\end{equation}
Since $\mathsf L_\psi$ is real antisymmetric, its contribution to the energy is
\begin{equation}
 E_F=-\tfrac12\sum_{r,s}{\mathsf L_\psi}_{rs}{\Sigma^{\psi\psi}}_{rs}.
 \label{eq:app-gaussian-fermion-energy}
\end{equation}
The closed equations, equivalent to Eqs.~(9) and (13) of Ref.~\cite{BuividovichGaussianBFSS} after the rescaling, are
\begin{align}
 \dot\mu_A&=\nu_A,\nonumber\\
 \dot\nu_A&=-V_{,A}(\mu)-\tfrac12V_{,ABC}(\mu){\Sigma^{xx}}_{BC}
 +\tfrac12\sum_{r,s}\frac{\partial {\mathsf L_\psi}_{rs}}{\partial\mu_A}{\Sigma^{\psi\psi}}_{rs},\nonumber\\
 \dot \Sigma^{xx}&=\Sigma^{xp}+{\Sigma^{xp}}^T,\qquad
 \dot \Sigma^{xp}=\Sigma^{pp}-\Sigma^{xx}\mathsf H_{xx},\nonumber\\
 \dot \Sigma^{pp}&=-\mathsf H_{xx}\Sigma^{xp}-{\Sigma^{xp}}^T\mathsf H_{xx},\qquad
 \dot \Sigma^{\psi\psi}=\mathsf L_\psi\Sigma^{\psi\psi}-\Sigma^{\psi\psi}\mathsf L_\psi.
 \label{eq:app-gaussian-closed-eom}
\end{align}
Fermions contribute directly to the bosonic force and, through the means, to the covariance evolution. Independent connected boson--fermion correlations are closed within this Gaussian approximation.

These equations conserve the Gaussian expectation of the Hamiltonian,
\begin{equation}
 E_{\rm G}=\tfrac12(\nu^T\nu+\Tr \Sigma^{pp})
 +\langle V_B\rangle_{\rm G}
 -\tfrac12\sum_{r,s}{\mathsf L_\psi}_{rs}{\Sigma^{\psi\psi}}_{rs},
 \label{eq:app-gaussian-conserved-energy}
\end{equation}
and preserve the purity conditions for an initially pure component. These equations describe the ungauged Gaussian ensemble.

\subsection{Thermal initial conditions}

Following Ref.~\cite{BuividovichGaussianBFSS}, $\sigma_{xx}^0$ and $\sigma_{pp}^0$ are the position and momentum variances within a Gaussian component, while $\sigma_{xx}^c$ and $\sigma_{pp}^c$ are the variances of the random component centers, in the unscaled canonical variables. Define
\begin{equation}
 q=N\sigma_{xx}^{0},\quad c=N\sigma_{xx}^{c},\quad
 k_0=\sigma_{pp}^{0}/N=\frac1{4q},\quad
 k_c=\sigma_{pp}^{c}/N\geq0,\quad k=k_0+k_c.
 \label{eq:app-gaussian-initial-widths}
\end{equation}
We initialize each bosonic component with $\Sigma^{xx}(0)=q\mathbf1$, $\Sigma^{pp}(0)=k_0\mathbf1$, $\Sigma^{xp}(0)=0$ and draw independent centers with
\begin{equation}
 \mathbb E[\mu_A(0)\mu_B(0)]=c\delta_{AB},\qquad
 \mathbb E[\nu_A(0)\nu_B(0)]=k_c\delta_{AB}.
 \label{eq:app-gaussian-center-distribution}
\end{equation}
Here $\mathbb E$ averages over the specified positive initial probability distribution. The centers are sampled from a zero-mean distribution, so
\begin{equation*}
 \mathbb E[\mu_A(0)]=\mathbb E[\nu_A(0)]=0.
\end{equation*}
Rotational symmetry sets the ensemble one-point functions to zero, while individual Gaussian components have fluctuating centers. A finite sample can have statistical residuals around zero. We obtain the total second moments by averaging both the within-component covariances and the centers:
\begin{align*}
 \langle y_Ay_B\rangle_{\rm ensemble}
 &=\mathbb E[{\Sigma^{xx}}_{AB}]+\mathbb E[\mu_A\mu_B],\\
 \tfrac12\langle\{\pi_A,\pi_B\}\rangle_{\rm ensemble}
 &=\mathbb E[{\Sigma^{pp}}_{AB}]+\mathbb E[\nu_A\nu_B].
\end{align*}
Thus the initial values are $(q+c)\delta_{AB}$ and $(k_0+k_c)\delta_{AB}$, respectively. The widths encode quantum fluctuations within a component, while $c$ and $k_c$ encode the statistical spread of its center. We evolve the means and covariances of each component before averaging over the ensemble.

The fermions start in the ground state of $h(\mu(0))$. If $h v_\ell=\epsilon_\ell v_\ell$, we take
\begin{equation}
 \langle\psi_r\psi_s\rangle_0
 =\sum_{\epsilon_\ell>0}(v_\ell)_r(v_\ell)_s^*,\qquad
 \Sigma^{\psi\psi}(0)=\Imm\langle\psi\psi^T\rangle_0.
 \label{eq:app-gaussian-fermion-initial-state}
\end{equation}
With Eq.~\eqref{eq:app-gaussian-fermion-hamiltonian}, this gives $E_{F,0}=-\tfrac14\Tr|h|$. The ensemble-averaged fermionic energy used to prepare the thermal parameters is approximated in Ref.~\cite{BuividovichGaussianBFSS} by
\begin{equation}
 \frac{\mathbb E E_{F,0}}{N^2-1}=-A_f\sqrt c,
 \qquad A_f=15.2661(34).
 \label{eq:app-gaussian-Af}
\end{equation}
The real-time evolution uses the full fermionic covariance sampled for each component; Eq.~\eqref{eq:app-gaussian-CXX} defines the subsequent unequal-time propagation.

Put $r=q+c$ and $f=\sqrt{rk}$. The approximate energy and entropy per color component are
\begin{align}
 e&=\frac d2\bigl[k+(d-1)r^2\bigr]-A_f\sqrt c,\nonumber\\
 s&=d\bigl[(f+\tfrac12)\ln(f+\tfrac12)
 -(f-\tfrac12)\ln(f-\tfrac12)\bigr].
 \label{eq:app-gaussian-eos}
\end{align}
We determine the thermal initial ensemble by minimizing $e-Ts$ over $q>0$, $c\geq0$, $k\geq1/(4q)$, the canonical equivalent of the maximum-entropy construction at fixed energy in Ref.~\cite{BuividovichGaussianBFSS}. At $T=0.5$ the solution lies on $k_c=0$; the derivative of the free energy toward positive $k_c$ is positive, as required by the boundary optimality condition.

The parameters used for the displayed Gaussian ensemble are:
\begin{center}
\begin{tabular}{@{}lr@{}}\toprule
Parameter & Gaussian construction\\\midrule
$q$ & 0.1832088224\\
$c$ & 0.1772296707\\
$k=k_0$ & 1.3645631074\\
$k_c$ & 0\\
$r=q+c$ & 0.3604384931\\
\bottomrule\end{tabular}
\end{center}
We keep these parameters fixed for every simulated $N$. They are determined by the approximate free-energy minimum at the preparation temperature.

\subsection{Unequal-time propagation and the quantum imaginary part}

For the unequal-time extension, we propagate fluctuations with the same instantaneous $\mathsf H_{xx}(t)$ that governs the covariance equations:
\begin{equation}
 \begin{pmatrix}\delta y(t)\\\delta\pi(t)\end{pmatrix}
 =\mathcal S(t,0)
 \begin{pmatrix}\delta y(0)\\\delta\pi(0)\end{pmatrix},\qquad
 \dot{\mathcal S}=
 \begin{pmatrix}0&\mathbf1\\-\mathsf H_{xx}(t)&0\end{pmatrix}\mathcal S,
 \qquad \mathcal S(0,0)=\mathbf1.
 \label{eq:app-gaussian-propagator}
\end{equation}
Write $\mathcal S=\left(\begin{smallmatrix}U&V\\W&Z\end{smallmatrix}\right)$. Then $\dot U=W$, $\dot V=Z$, $\dot W=-\mathsf H_{xx}U$, and $\dot Z=-\mathsf H_{xx}V$. The evolved equal-time covariance includes
\begin{equation}
 \Sigma^{xx}(t)=qUU^T+k_0VV^T.
 \label{eq:app-gaussian-propagated-Q}
\end{equation}
This expression is used self-consistently in the mean and curvature equations, so $U$ and $V$ propagate on a changing background.

For $\xi=(y,\pi)$, the initial non-symmetrized covariance is
\begin{equation}
 \langle\delta\xi(0)\delta\xi(0)^T\rangle
 =\mathcal V_0+\tfrac{\ii}{2}\Omega,\qquad
 \mathcal V_0=\begin{pmatrix}q\mathbf1&0\\0&k_0\mathbf1\end{pmatrix},\quad
 \Omega=\begin{pmatrix}0&\mathbf1\\-\mathbf1&0\end{pmatrix}.
 \label{eq:app-gaussian-unsymmetrized-covariance}
\end{equation}
Hence
\begin{equation}
 \langle\delta\xi(t)\delta\xi(0)^T\rangle_{\rm G}
 =\mathcal S(t,0)\bigl(\mathcal V_0+\tfrac{\ii}{2}\Omega\bigr),\qquad
 \langle\delta y(t)\delta y(0)^T\rangle_{\rm G}=qU-\tfrac{\ii}{2}V.
 \label{eq:app-gaussian-two-time-covariance}
\end{equation}
The canonical commutator supplies the quantum imaginary part of the two-time function.

Using the direction average to exploit the $SO(9)$-symmetric ensemble, the per-direction observable is
\begin{equation}
 C_N^{\rm G}(t)
 =\frac1{dN^2}\mathbb E\left[
 \mu(t)^T\mu(0)+q\Tr U(t)-\frac{\ii}{2}\Tr V(t)\right].
 \label{eq:app-gaussian-CXX}
\end{equation}
This per-direction expectation is the Gaussian approximation to Eq.~\eqref{eq:bfssrt-target}. The equal-time radius of Ref.~\cite{BuividovichGaussianBFSS} is
\begin{equation}
 r_{{\rm G},N}(t):=\frac1d\sum_I\left\langle\frac1N\Tr X_I^2(t)\right\rangle
 =\frac1{dN^2}\mathbb E[\mu(t)^T\mu(t)+\Tr \Sigma^{xx}(t)].
 \label{eq:app-gaussian-equal-time-radius}
\end{equation}
The equal-time radius is constant in equilibrium, while an unequal-time function can decay or oscillate. Equation~\eqref{eq:app-gaussian-CXX} defines our approximation to this two-time evolution along each Gaussian trajectory. Its accuracy relative to KMS equilibrium and mixed fermionic correlators is part of the Gaussian-closure error.

\subsection{Sampling, extrapolation, and numerical checks}
\label{app:gaussian-sampling}

For the Gaussian ensemble we use twelve independent samples at each of $N=3,5,7$, eight at $N=9$, and six at $N=11$: 50 trajectories in total. Each sampled initial state is evolved with an adaptive high-order Runge--Kutta method through $t=0.20$. The bootstrap comparison uses its existing nodes $0,0.02,\ldots,0.18$.

To estimate the planar result, remove the known $SU(N)$ color factor $\chi_N=1-1/N^2$ by defining $\widehat C_N=C_N/\chi_N$ and fitting
\begin{equation}
 \widehat C_N(t)=C_\infty(t)+\frac{a(t)}{N^2}.
 \label{eq:app-gaussian-N-extrapolation}
\end{equation}
The displayed least-squares fit uses $N=7,9,11$. For $z_N=N^{-2}$, its intercept weights are
\begin{equation*}
 w_N=\frac{\sum_Mz_M^2-z_N\sum_Mz_M}{n\sum_Mz_M^2-(\sum_Mz_M)^2},\qquad n=3.
\end{equation*}
We propagate the independent sample-mean variances to the intercept. If $v_N(t)$ is the variance of a sample mean and $w_N$ its intercept weight, the statistical variance is $\sum_Nw_N^2v_N(t)$.

We compare this fit with the $N=5,7,9,11$ intercept. The displayed envelope combines $1.96$ statistical standard errors with the absolute difference between the two fits. A linear fit over all five sizes and a quadratic fit $C_\infty+a/N^2+b/N^4$ provide further sensitivity checks. At $t=0.10$, the $N=5,7,9,11$ and all-size quadratic fits give $-0.00673191$ and $-0.00672324$ for $\Ree[C_\infty(t)-C_\infty(0)]$. These variations estimate the extrapolation sensitivity at the fixed initial preparation.

We reduce sampling noise with control variates whose Gaussian expectations are known. First we subtract each sample's excess initial radius and add the exact ensemble initial radius $\chi_Nr$. For $C_N(t)$ we also subtract the sample deviation of the purely bosonic second derivative times $t^2/2$, and the sample deviation of the imaginary cubic coefficient times $\ii t^3$. Their respective expectations are $-2(d-1)\chi_Nr^2$ and $(d-1)\chi_Nr/6$. For the equal-time radius, we subtract the same bosonic-curvature deviation times $t^2$. The Gaussian ensemble has $k_c=0$, so its initial center-momentum slope and sampled center kinetic energy both vanish. The control variates have zero ensemble mean and reduce the sampling variance.

\section{Numerical audits}
\label{app:numerical-audits}

This appendix specifies the truncations, numerical tolerances, and independent residual checks used for the reported results. Analytic operator identities and dual certificates are derived in the main text; the numerical tests below apply to the stated finite moment problems.

\subsection{Large-\texorpdfstring{$N$}{N} static curves}
\label{app:audit-static}

The Level-6 curves are the analytic boundaries of Sec.~\ref{large N static}. Equation~\eqref{eq:static-level8plus-radius-search} gives the Level-$8^+$ endpoint relaxation. Higher-level curves use the following constraint sets.

The Level-9 curve in Fig.~\ref{fig:l7} uses the complete Level-9 equations over $0.356\leq x_2\leq0.375$ and a partial Level-9 truncation at larger radii. These segments compare the indicated truncations. A uniform complete-Level-9 boundary requires a common equality and Gram system throughout the scan.

The Level-$10^+$ operator inventory contains 30 Gram blocks; the free-radius square lift adds a $2\times2$ cone. Its orange curve in Fig.~\ref{fig:l7} displays numerical candidates. At $x_2=0.3595$ the lower and upper search values are approximately $0.49363339715$ and $0.49911737748$. The vertical segment at this radius connects these endpoints graphically. The purple Level-9 curve similarly joins its sampled branches to the square-relaxation endpoint near $(x_2,K)=(0.355666,0.492089)$. These graphical connections summarize the sampled relaxations. Original-coordinate auditing remains pending for the Level-$10^+$ candidates, and the relaxation endpoint supplies an estimated closure for Level 9. 

\paragraph{Higher-level representation inventory.}
Table~\ref{tab:static-block-elements-l10plus} gives the one-sided words and multiplicities used in the Level-$10^+$ construction of Sec.~\ref{large N static}.

\begingroup
\footnotesize
\setlength{\tabcolsep}{3.5pt}
\renewcommand{\arraystretch}{1.18}
\begin{longtable}{@{}c c c >{\raggedright\arraybackslash\sloppy}p{12.0cm} c@{}}
\caption{Complete Level-$10^+$ irreducible static Gram blocks with their concrete one-sided words and multiplicities.}
\label{tab:static-block-elements-l10plus}\\
\toprule
$b$ & $R$ & $\dim R$ & operator list ${\cal B}_R$ & $n_R$\\
\midrule
\endfirsthead
\toprule
$b$ & $R$ & $\dim R$ & operator list ${\cal B}_R$ & $n_R$\\
\midrule
\endhead
1 & $(0,0,0,0)$ & 1 & $\{\mathbf1,\allowbreak{} [X X]_R,\allowbreak{} [X P]_R,\allowbreak{} [P X]_R,\allowbreak{} [P P]_R,\allowbreak{} [\psi \psi]_R,\allowbreak{} [X \psi \psi]_R,\allowbreak{} [P \psi \psi]_R,\allowbreak{} [\psi X \psi]_R,\allowbreak{} [\psi P \psi]_R,\allowbreak{} [\psi \psi X]_R,\allowbreak{} [\psi \psi P]_R,\allowbreak{} [X X X X]_R^{\oplus 3},\allowbreak{} [X X X P]_R^{\oplus 3},\allowbreak{} [X X P X]_R^{\oplus 3},\allowbreak{} [X X \psi \psi]_R^{\oplus 2},\allowbreak{} [X P X X]_R^{\oplus 3},\allowbreak{} [X \psi X \psi]_R^{\oplus 2},\allowbreak{} [X \psi \psi X]_R^{\oplus 2},\allowbreak{} [P X X X]_R^{\oplus 3},\allowbreak{} [\psi X X \psi]_R^{\oplus 2},\allowbreak{} [\psi X \psi X]_R^{\oplus 2},\allowbreak{} [\psi \psi X X]_R^{\oplus 2}\}$ & 39\\
2 & $(1,0,0,0)$ & 9 & $\{[X]_R,\allowbreak{} [P]_R,\allowbreak{} [\psi \psi]_R,\allowbreak{} [X X X]_R^{\oplus 3},\allowbreak{} [X X P]_R^{\oplus 3},\allowbreak{} [X P X]_R^{\oplus 3},\allowbreak{} [X P P]_R^{\oplus 3},\allowbreak{} [X \psi \psi]_R^{\oplus 2},\allowbreak{} [P X X]_R^{\oplus 3},\allowbreak{} [P X P]_R^{\oplus 3},\allowbreak{} [P P X]_R^{\oplus 3},\allowbreak{} [P \psi \psi]_R^{\oplus 2},\allowbreak{} [\psi X \psi]_R^{\oplus 2},\allowbreak{} [\psi P \psi]_R^{\oplus 2},\allowbreak{} [\psi \psi X]_R^{\oplus 2},\allowbreak{} [\psi \psi P]_R^{\oplus 2},\allowbreak{} [X X \psi \psi]_R^{\oplus 4},\allowbreak{} [X \psi X \psi]_R^{\oplus 4},\allowbreak{} [X \psi \psi X]_R^{\oplus 4},\allowbreak{} [\psi X X \psi]_R^{\oplus 4},\allowbreak{} [\psi X \psi X]_R^{\oplus 4},\allowbreak{} [\psi \psi X X]_R^{\oplus 4},\allowbreak{} [X X X X X]_R^{\oplus 15}\}$ & 75\\
3 & $(0,0,0,1)$ & 16 & $\{[\psi]_R,\allowbreak{} [X \psi]_R,\allowbreak{} [P \psi]_R,\allowbreak{} [\psi X]_R,\allowbreak{} [\psi P]_R,\allowbreak{} [X X \psi]_R^{\oplus 2},\allowbreak{} [X P \psi]_R^{\oplus 2},\allowbreak{} [X \psi X]_R^{\oplus 2},\allowbreak{} [X \psi P]_R^{\oplus 2},\allowbreak{} [P X \psi]_R^{\oplus 2},\allowbreak{} [P \psi X]_R^{\oplus 2},\allowbreak{} [\psi X X]_R^{\oplus 2},\allowbreak{} [\psi X P]_R^{\oplus 2},\allowbreak{} [\psi P X]_R^{\oplus 2},\allowbreak{} [\psi \psi \psi]_R^{\oplus 5},\allowbreak{} [X X X \psi]_R^{\oplus 4},\allowbreak{} [X X \psi X]_R^{\oplus 4},\allowbreak{} [X \psi X X]_R^{\oplus 4},\allowbreak{} [\psi X X X]_R^{\oplus 4},\allowbreak{} [X \psi \psi \psi]_R^{\oplus 9},\allowbreak{} [\psi X \psi \psi]_R^{\oplus 9},\allowbreak{} [\psi \psi X \psi]_R^{\oplus 9},\allowbreak{} [\psi \psi \psi X]_R^{\oplus 9}\}$ & 80\\
4 & $(2,0,0,0)$ & 44 & $\{[X X]_R,\allowbreak{} [X P]_R,\allowbreak{} [P X]_R,\allowbreak{} [P P]_R,\allowbreak{} [X \psi \psi]_R,\allowbreak{} [P \psi \psi]_R,\allowbreak{} [\psi X \psi]_R,\allowbreak{} [\psi P \psi]_R,\allowbreak{} [\psi \psi X]_R,\allowbreak{} [\psi \psi P]_R,\allowbreak{} [X X X X]_R^{\oplus 6},\allowbreak{} [X X X P]_R^{\oplus 6},\allowbreak{} [X X P X]_R^{\oplus 6},\allowbreak{} [X X \psi \psi]_R^{\oplus 3},\allowbreak{} [X P X X]_R^{\oplus 6},\allowbreak{} [X \psi X \psi]_R^{\oplus 3},\allowbreak{} [X \psi \psi X]_R^{\oplus 3},\allowbreak{} [P X X X]_R^{\oplus 6},\allowbreak{} [\psi X X \psi]_R^{\oplus 3},\allowbreak{} [\psi X \psi X]_R^{\oplus 3},\allowbreak{} [\psi \psi X X]_R^{\oplus 3}\}$ & 58\\
5 & $(0,1,0,0)$ & 36 & $\{[X X]_R,\allowbreak{} [X P]_R,\allowbreak{} [P X]_R,\allowbreak{} [P P]_R,\allowbreak{} [\psi \psi]_R,\allowbreak{} [X \psi \psi]_R^{\oplus 2},\allowbreak{} [P \psi \psi]_R^{\oplus 2},\allowbreak{} [\psi X \psi]_R^{\oplus 2},\allowbreak{} [\psi P \psi]_R^{\oplus 2},\allowbreak{} [\psi \psi X]_R^{\oplus 2},\allowbreak{} [\psi \psi P]_R^{\oplus 2},\allowbreak{} [X X X X]_R^{\oplus 6},\allowbreak{} [X X X P]_R^{\oplus 6},\allowbreak{} [X X P X]_R^{\oplus 6},\allowbreak{} [X X \psi \psi]_R^{\oplus 5},\allowbreak{} [X P X X]_R^{\oplus 6},\allowbreak{} [X \psi X \psi]_R^{\oplus 5},\allowbreak{} [X \psi \psi X]_R^{\oplus 5},\allowbreak{} [P X X X]_R^{\oplus 6},\allowbreak{} [\psi X X \psi]_R^{\oplus 5},\allowbreak{} [\psi X \psi X]_R^{\oplus 5},\allowbreak{} [\psi \psi X X]_R^{\oplus 5}\}$ & 77\\
6 & $(1,0,0,1)$ & 128 & $\{[X \psi]_R,\allowbreak{} [P \psi]_R,\allowbreak{} [\psi X]_R,\allowbreak{} [\psi P]_R,\allowbreak{} [X X \psi]_R^{\oplus 2},\allowbreak{} [X P \psi]_R^{\oplus 2},\allowbreak{} [X \psi X]_R^{\oplus 2},\allowbreak{} [X \psi P]_R^{\oplus 2},\allowbreak{} [P X \psi]_R^{\oplus 2},\allowbreak{} [P \psi X]_R^{\oplus 2},\allowbreak{} [\psi X X]_R^{\oplus 2},\allowbreak{} [\psi X P]_R^{\oplus 2},\allowbreak{} [\psi P X]_R^{\oplus 2},\allowbreak{} [\psi \psi \psi]_R^{\oplus 4},\allowbreak{} [X X X \psi]_R^{\oplus 6},\allowbreak{} [X X \psi X]_R^{\oplus 6},\allowbreak{} [X \psi X X]_R^{\oplus 6},\allowbreak{} [\psi X X X]_R^{\oplus 6},\allowbreak{} [X \psi \psi \psi]_R^{\oplus 12},\allowbreak{} [\psi X \psi \psi]_R^{\oplus 12},\allowbreak{} [\psi \psi X \psi]_R^{\oplus 12},\allowbreak{} [\psi \psi \psi X]_R^{\oplus 12}\}$ & 98\\
7 & $(0,0,0,2)$ & 126 & $\{[\psi \psi]_R,\allowbreak{} [X \psi \psi]_R^{\oplus 2},\allowbreak{} [P \psi \psi]_R^{\oplus 2},\allowbreak{} [\psi X \psi]_R^{\oplus 2},\allowbreak{} [\psi P \psi]_R^{\oplus 2},\allowbreak{} [\psi \psi X]_R^{\oplus 2},\allowbreak{} [\psi \psi P]_R^{\oplus 2},\allowbreak{} [X X X X]_R,\allowbreak{} [X X X P]_R,\allowbreak{} [X X P X]_R,\allowbreak{} [X X \psi \psi]_R^{\oplus 5},\allowbreak{} [X P X X]_R,\allowbreak{} [X \psi X \psi]_R^{\oplus 5},\allowbreak{} [X \psi \psi X]_R^{\oplus 5},\allowbreak{} [P X X X]_R,\allowbreak{} [\psi X X \psi]_R^{\oplus 5},\allowbreak{} [\psi X \psi X]_R^{\oplus 5},\allowbreak{} [\psi \psi X X]_R^{\oplus 5},\allowbreak{} [X X X X X]_R\}$ & 49\\
8 & $(0,0,1,0)$ & 84 & $\{[\psi \psi]_R,\allowbreak{} [X X X]_R,\allowbreak{} [X X P]_R,\allowbreak{} [X P X]_R,\allowbreak{} [X P P]_R,\allowbreak{} [X \psi \psi]_R^{\oplus 2},\allowbreak{} [P X X]_R,\allowbreak{} [P X P]_R,\allowbreak{} [P P X]_R,\allowbreak{} [P \psi \psi]_R^{\oplus 2},\allowbreak{} [\psi X \psi]_R^{\oplus 2},\allowbreak{} [\psi P \psi]_R^{\oplus 2},\allowbreak{} [\psi \psi X]_R^{\oplus 2},\allowbreak{} [\psi \psi P]_R^{\oplus 2},\allowbreak{} [X X \psi \psi]_R^{\oplus 5},\allowbreak{} [X \psi X \psi]_R^{\oplus 5},\allowbreak{} [X \psi \psi X]_R^{\oplus 5},\allowbreak{} [\psi X X \psi]_R^{\oplus 5},\allowbreak{} [\psi X \psi X]_R^{\oplus 5},\allowbreak{} [\psi \psi X X]_R^{\oplus 5},\allowbreak{} [X X X X X]_R^{\oplus 10}\}$ & 60\\
9 & $(3,0,0,0)$ & 156 & $\{[X X X]_R,\allowbreak{} [X X P]_R,\allowbreak{} [X P X]_R,\allowbreak{} [X P P]_R,\allowbreak{} [P X X]_R,\allowbreak{} [P X P]_R,\allowbreak{} [P P X]_R,\allowbreak{} [X X \psi \psi]_R,\allowbreak{} [X \psi X \psi]_R,\allowbreak{} [X \psi \psi X]_R,\allowbreak{} [\psi X X \psi]_R,\allowbreak{} [\psi X \psi X]_R,\allowbreak{} [\psi \psi X X]_R,\allowbreak{} [X X X X X]_R^{\oplus 10}\}$ & 23\\
10 & $(1,1,0,0)$ & 231 & $\{[X X X]_R^{\oplus 2},\allowbreak{} [X X P]_R^{\oplus 2},\allowbreak{} [X P X]_R^{\oplus 2},\allowbreak{} [X P P]_R^{\oplus 2},\allowbreak{} [X \psi \psi]_R,\allowbreak{} [P X X]_R^{\oplus 2},\allowbreak{} [P X P]_R^{\oplus 2},\allowbreak{} [P P X]_R^{\oplus 2},\allowbreak{} [P \psi \psi]_R,\allowbreak{} [\psi X \psi]_R,\allowbreak{} [\psi P \psi]_R,\allowbreak{} [\psi \psi X]_R,\allowbreak{} [\psi \psi P]_R,\allowbreak{} [X X \psi \psi]_R^{\oplus 4},\allowbreak{} [X \psi X \psi]_R^{\oplus 4},\allowbreak{} [X \psi \psi X]_R^{\oplus 4},\allowbreak{} [\psi X X \psi]_R^{\oplus 4},\allowbreak{} [\psi X \psi X]_R^{\oplus 4},\allowbreak{} [\psi \psi X X]_R^{\oplus 4},\allowbreak{} [X X X X X]_R^{\oplus 20}\}$ & 64\\
11 & $(2,0,0,1)$ & 576 & $\{[X X \psi]_R,\allowbreak{} [X P \psi]_R,\allowbreak{} [X \psi X]_R,\allowbreak{} [X \psi P]_R,\allowbreak{} [P X \psi]_R,\allowbreak{} [P \psi X]_R,\allowbreak{} [\psi X X]_R,\allowbreak{} [\psi X P]_R,\allowbreak{} [\psi P X]_R,\allowbreak{} [X X X \psi]_R^{\oplus 3},\allowbreak{} [X X \psi X]_R^{\oplus 3},\allowbreak{} [X \psi X X]_R^{\oplus 3},\allowbreak{} [\psi X X X]_R^{\oplus 3},\allowbreak{} [X \psi \psi \psi]_R^{\oplus 4},\allowbreak{} [\psi X \psi \psi]_R^{\oplus 4},\allowbreak{} [\psi \psi X \psi]_R^{\oplus 4},\allowbreak{} [\psi \psi \psi X]_R^{\oplus 4}\}$ & 37\\
12 & $(0,1,0,1)$ & 432 & $\{[X X \psi]_R,\allowbreak{} [X P \psi]_R,\allowbreak{} [X \psi X]_R,\allowbreak{} [X \psi P]_R,\allowbreak{} [P X \psi]_R,\allowbreak{} [P \psi X]_R,\allowbreak{} [\psi X X]_R,\allowbreak{} [\psi X P]_R,\allowbreak{} [\psi P X]_R,\allowbreak{} [\psi \psi \psi]_R^{\oplus 3},\allowbreak{} [X X X \psi]_R^{\oplus 3},\allowbreak{} [X X \psi X]_R^{\oplus 3},\allowbreak{} [X \psi X X]_R^{\oplus 3},\allowbreak{} [\psi X X X]_R^{\oplus 3},\allowbreak{} [X \psi \psi \psi]_R^{\oplus 9},\allowbreak{} [\psi X \psi \psi]_R^{\oplus 9},\allowbreak{} [\psi \psi X \psi]_R^{\oplus 9},\allowbreak{} [\psi \psi \psi X]_R^{\oplus 9}\}$ & 60\\
13 & $(1,0,0,2)$ & 924 & $\{[X \psi \psi]_R,\allowbreak{} [P \psi \psi]_R,\allowbreak{} [\psi X \psi]_R,\allowbreak{} [\psi P \psi]_R,\allowbreak{} [\psi \psi X]_R,\allowbreak{} [\psi \psi P]_R,\allowbreak{} [X X \psi \psi]_R^{\oplus 4},\allowbreak{} [X \psi X \psi]_R^{\oplus 4},\allowbreak{} [X \psi \psi X]_R^{\oplus 4},\allowbreak{} [\psi X X \psi]_R^{\oplus 4},\allowbreak{} [\psi X \psi X]_R^{\oplus 4},\allowbreak{} [\psi \psi X X]_R^{\oplus 4},\allowbreak{} [X X X X X]_R^{\oplus 4}\}$ & 34\\
14 & $(1,0,1,0)$ & 594 & $\{[X \psi \psi]_R,\allowbreak{} [P \psi \psi]_R,\allowbreak{} [\psi X \psi]_R,\allowbreak{} [\psi P \psi]_R,\allowbreak{} [\psi \psi X]_R,\allowbreak{} [\psi \psi P]_R,\allowbreak{} [X X X X]_R^{\oplus 3},\allowbreak{} [X X X P]_R^{\oplus 3},\allowbreak{} [X X P X]_R^{\oplus 3},\allowbreak{} [X X \psi \psi]_R^{\oplus 4},\allowbreak{} [X P X X]_R^{\oplus 3},\allowbreak{} [X \psi X \psi]_R^{\oplus 4},\allowbreak{} [X \psi \psi X]_R^{\oplus 4},\allowbreak{} [P X X X]_R^{\oplus 3},\allowbreak{} [\psi X X \psi]_R^{\oplus 4},\allowbreak{} [\psi X \psi X]_R^{\oplus 4},\allowbreak{} [\psi \psi X X]_R^{\oplus 4}\}$ & 45\\
15 & $(0,0,0,3)$ & 672 & $\{[\psi \psi \psi]_R,\allowbreak{} [X \psi \psi \psi]_R^{\oplus 3},\allowbreak{} [\psi X \psi \psi]_R^{\oplus 3},\allowbreak{} [\psi \psi X \psi]_R^{\oplus 3},\allowbreak{} [\psi \psi \psi X]_R^{\oplus 3}\}$ & 13\\
16 & $(0,0,1,1)$ & 768 & $\{[\psi \psi \psi]_R^{\oplus 2},\allowbreak{} [X X X \psi]_R,\allowbreak{} [X X \psi X]_R,\allowbreak{} [X \psi X X]_R,\allowbreak{} [\psi X X X]_R,\allowbreak{} [X \psi \psi \psi]_R^{\oplus 6},\allowbreak{} [\psi X \psi \psi]_R^{\oplus 6},\allowbreak{} [\psi \psi X \psi]_R^{\oplus 6},\allowbreak{} [\psi \psi \psi X]_R^{\oplus 6}\}$ & 30\\
17 & $(4,0,0,0)$ & 450 & $\{[X X X X]_R,\allowbreak{} [X X X P]_R,\allowbreak{} [X X P X]_R,\allowbreak{} [X P X X]_R,\allowbreak{} [P X X X]_R\}$ & 5\\
18 & $(2,1,0,0)$ & 910 & $\{[X X X X]_R^{\oplus 3},\allowbreak{} [X X X P]_R^{\oplus 3},\allowbreak{} [X X P X]_R^{\oplus 3},\allowbreak{} [X X \psi \psi]_R,\allowbreak{} [X P X X]_R^{\oplus 3},\allowbreak{} [X \psi X \psi]_R,\allowbreak{} [X \psi \psi X]_R,\allowbreak{} [P X X X]_R^{\oplus 3},\allowbreak{} [\psi X X \psi]_R,\allowbreak{} [\psi X \psi X]_R,\allowbreak{} [\psi \psi X X]_R\}$ & 21\\
19 & $(0,2,0,0)$ & 495 & $\{[X X X X]_R^{\oplus 2},\allowbreak{} [X X X P]_R^{\oplus 2},\allowbreak{} [X X P X]_R^{\oplus 2},\allowbreak{} [X X \psi \psi]_R,\allowbreak{} [X P X X]_R^{\oplus 2},\allowbreak{} [X \psi X \psi]_R,\allowbreak{} [X \psi \psi X]_R,\allowbreak{} [P X X X]_R^{\oplus 2},\allowbreak{} [\psi X X \psi]_R,\allowbreak{} [\psi X \psi X]_R,\allowbreak{} [\psi \psi X X]_R\}$ & 16\\
20 & $(3,0,0,1)$ & 1920 & $\{[X X X \psi]_R,\allowbreak{} [X X \psi X]_R,\allowbreak{} [X \psi X X]_R,\allowbreak{} [\psi X X X]_R\}$ & 4\\
21 & $(1,1,0,1)$ & 2560 & $\{[X X X \psi]_R^{\oplus 2},\allowbreak{} [X X \psi X]_R^{\oplus 2},\allowbreak{} [X \psi X X]_R^{\oplus 2},\allowbreak{} [\psi X X X]_R^{\oplus 2},\allowbreak{} [X \psi \psi \psi]_R^{\oplus 3},\allowbreak{} [\psi X \psi \psi]_R^{\oplus 3},\allowbreak{} [\psi \psi X \psi]_R^{\oplus 3},\allowbreak{} [\psi \psi \psi X]_R^{\oplus 3}\}$ & 20\\
22 & $(2,0,0,2)$ & 3900 & $\{[X X \psi \psi]_R,\allowbreak{} [X \psi X \psi]_R,\allowbreak{} [X \psi \psi X]_R,\allowbreak{} [\psi X X \psi]_R,\allowbreak{} [\psi X \psi X]_R,\allowbreak{} [\psi \psi X X]_R\}$ & 6\\
23 & $(0,1,0,2)$ & 2772 & $\{[X X \psi \psi]_R,\allowbreak{} [X \psi X \psi]_R,\allowbreak{} [X \psi \psi X]_R,\allowbreak{} [\psi X X \psi]_R,\allowbreak{} [\psi X \psi X]_R,\allowbreak{} [\psi \psi X X]_R\}$ & 6\\
24 & $(2,0,1,0)$ & 2457 & $\{[X X \psi \psi]_R,\allowbreak{} [X \psi X \psi]_R,\allowbreak{} [X \psi \psi X]_R,\allowbreak{} [\psi X X \psi]_R,\allowbreak{} [\psi X \psi X]_R,\allowbreak{} [\psi \psi X X]_R,\allowbreak{} [X X X X X]_R^{\oplus 6}\}$ & 12\\
25 & $(0,1,1,0)$ & 1650 & $\{[X X \psi \psi]_R,\allowbreak{} [X \psi X \psi]_R,\allowbreak{} [X \psi \psi X]_R,\allowbreak{} [\psi X X \psi]_R,\allowbreak{} [\psi X \psi X]_R,\allowbreak{} [\psi \psi X X]_R,\allowbreak{} [X X X X X]_R^{\oplus 5}\}$ & 11\\
26 & $(5,0,0,0)$ & 1122 & $\{[X X X X X]_R\}$ & 1\\
27 & $(3,1,0,0)$ & 2772 & $\{[X X X X X]_R^{\oplus 4}\}$ & 4\\
28 & $(1,2,0,0)$ & 2574 & $\{[X X X X X]_R^{\oplus 5}\}$ & 5\\
29 & $(1,0,0,3)$ & 4608 & $\{[X \psi \psi \psi]_R,\allowbreak{} [\psi X \psi \psi]_R,\allowbreak{} [\psi \psi X \psi]_R,\allowbreak{} [\psi \psi \psi X]_R\}$ & 4\\
30 & $(1,0,1,1)$ & 5040 & $\{[X \psi \psi \psi]_R^{\oplus 2},\allowbreak{} [\psi X \psi \psi]_R^{\oplus 2},\allowbreak{} [\psi \psi X \psi]_R^{\oplus 2},\allowbreak{} [\psi \psi \psi X]_R^{\oplus 2}\}$ & 8\\
\bottomrule
\end{longtable}
\endgroup

\subsection{Thermal energy--temperature scan}
\label{app:audit-thermal-energy}

This audit concerns the energy intervals in Fig.~\ref{fig:energy-temperature-bounds}, obtained from the $(n_{\rm R},n_{\rm s})=(3,3)$ EEB relaxation of Eq.~\eqref{eq:energy-temperature-complete-sdp}. The 51-source and 139-source models are labelled Level 7 and Level 8, respectively. At each of the six temperatures $T=0.5,0.6,\ldots,1.0$, the radius is fixed to the fitted central input in Table~\ref{tab:audit-thermal-radius-inputs}. The bosonic, fermionic, and total energies are each minimized and maximized independently. This gives 36 endpoint problems at each level and 72 in total; every retained endpoint has a passing original-coordinate primal--dual numerical audit. These are energy-objective optimizations, separate from the zero-objective thermal witnesses used for the correlator calculation below.

\paragraph{Original-source replay and acceptance conditions.}
The saved primal coordinates, equality multipliers, and dual cone matrices are replayed against the original source chunks after undoing the numerical reductions. Each Level-7 endpoint replays 12,839 equality rows and 188 PSD cones; each Level-8 endpoint replays 51,722 rows and 292 cones. The counts include the scalar total-energy positivity cone. The recorded replay precision ranges from 94 to 99 decimal digits at Level 7 and from 99 to 101 at Level 8. Increasing replay precision controls the arithmetic on the stored coefficients, without increasing the accuracy of the Monte Carlo radius input.

Let $p$ and $d$ denote the replayed primal and dual objectives in the common minimization orientation, including the sign reversal for an upper-bound problem. The checks include the infinity norms of the original equality and dual-stationarity residuals, the absolute objective gap, and
\begin{equation}
 \rho_{\rm comp}=\left|\sum_b\Tr(M_bZ_b)\right|,
 \qquad
 \rho_{\rm KKT}=\left|p-d-\sum_b\Tr(M_bZ_b)\right|.
 \label{eq:audit-energy-complementarity}
\end{equation}
Here $M_b$ and $Z_b$ are the primal and dual matrices in the original cone normalization. The saved complementarity metric is the absolute value of the signed total trace; it is not the sum of absolute block contributions. With $\epsilon=10^{-7}$, the scalar acceptance rule is
\begin{equation}
 \max\{\rho_{\rm eq},\rho_{\rm stat},|p-d|,
             \rho_{\rm comp},\rho_{\rm KKT}\}
       +\delta_{\rm export}\leq\epsilon,
 \qquad
 \delta_{\rm export}\leq\epsilon/100,
 \label{eq:audit-energy-acceptance}
\end{equation}
where $\delta_{\rm export}$ is the recorded coefficient-export rounding budget. Every primal and dual PSD check must also pass. The PSD audit uses numerical Cholesky factorization of $M_b+(\epsilon/2)I$ and $Z_b+(\epsilon/2)I$, with a reconstruction residual below $\epsilon/2$. These shifts are used only in the audit; they are not shifts of the optimization cones. The records do not quote independently computed minimum eigenvalues for these tests.

\begin{table}[htbp]
\centering\small
\caption{Upper-rounded maxima of original-coordinate numerical audit errors over all 36 energy endpoints at each level. All scalar checks, including the export budget, satisfy Eq.~\eqref{eq:audit-energy-acceptance}; all primal and dual cone checks pass.}
\label{tab:audit-thermal-energy-maxima}
\begin{tabular}{@{}lrr@{}}
\toprule
Audit quantity & Level 7 (51 sources) & Level 8 (139 sources)\\
\midrule
Original equality residual $\rho_{\rm eq}$ & $4.40\times10^{-58}$ & $2.37\times10^{-56}$\\
Original dual stationarity $\rho_{\rm stat}$ & $3.49\times10^{-10}$ & $2.80\times10^{-8}$\\
Absolute objective gap $|p-d|$ & $1.08\times10^{-10}$ & $4.59\times10^{-8}$\\
Total complementarity residual $\rho_{\rm comp}$ & $1.21\times10^{-10}$ & $6.44\times10^{-8}$\\
KKT identity residual $\rho_{\rm KKT}$ & $1.39\times10^{-10}$ & $3.94\times10^{-8}$\\
Export-rounding budget $\delta_{\rm export}$ & $1.42\times10^{-51}$ & $2.03\times10^{-53}$\\
\bottomrule
\end{tabular}
\end{table}

\begin{table}[htbp]
\centering\small
\caption{Upper-rounded absolute primal--dual objective gaps for the total-energy endpoints. Each entry is replayed in the original energy normalization; the bosonic and fermionic optimizations are included in the maxima of Table~\ref{tab:audit-thermal-energy-maxima}.}
\label{tab:audit-thermal-energy-gaps}
\begin{tabular}{@{}rrrrr@{}}
\toprule
 & \multicolumn{2}{c}{Level 7} & \multicolumn{2}{c}{Level 8}\\
\cmidrule(lr){2-3}\cmidrule(l){4-5}
$T$ & Lower & Upper & Lower & Upper\\
\midrule
0.50 & $1.15\times10^{-14}$ & $3.92\times10^{-12}$ & $3.15\times10^{-15}$ & $3.20\times10^{-10}$\\
0.60 & $2.51\times10^{-14}$ & $1.42\times10^{-11}$ & $1.21\times10^{-9}$ & $1.04\times10^{-9}$\\
0.70 & $1.11\times10^{-13}$ & $2.93\times10^{-12}$ & $4.59\times10^{-8}$ & $1.81\times10^{-9}$\\
0.80 & $2.73\times10^{-11}$ & $1.78\times10^{-11}$ & $1.19\times10^{-8}$ & $2.31\times10^{-10}$\\
0.90 & $3.53\times10^{-11}$ & $5.69\times10^{-12}$ & $8.61\times10^{-9}$ & $7.87\times10^{-10}$\\
1.00 & $2.13\times10^{-11}$ & $1.59\times10^{-11}$ & $1.98\times10^{-8}$ & $1.71\times10^{-9}$\\
\bottomrule
\end{tabular}
\end{table}

\paragraph{Scope of the numerical result.}
The audit accepts the replayed primal--dual data rather than relying on the solver status alone: 68 of the 72 saved optimization records have an undetermined solver status, and four report optimality, while all pass the stated residual and cone tests. The largest absolute objective gap is below $4.59\times10^{-8}$ over all 72 directions. This supports numerical optimality at the stated tolerance for each sampled finite relaxation. It is not an exact rational or interval-arithmetic certificate, and the residual threshold alone is not a rigorous physical endpoint error bar.

The plotted total-energy lower endpoint is the maximum of the accepted lower bound and the explicit positivity floor $\varepsilon=0$. The Level-7 floor is active at $T=0.5,0.6,0.7$; at Level 8 it is active at $T=0.5$, while the $T=0.6$ lower endpoint is $0.06246363$. Displayed lower and upper values are rounded outward to eight decimal places. The curves join the six audited temperature nodes for visualization; an energy bound at any additional temperature requires its own solve. The fitted-radius uncertainty and fit-model dependence have not been propagated into the energy intervals. The Level-10 family in Table~\ref{tab:energy-temperature-model-size} supplies no endpoints to this figure.

The accompanying public code repository collects the accepted endpoints, their original-coordinate audits, and the coverage and nesting checks. Rechecking all 72 source-audit records reproduces the maxima in Table~\ref{tab:audit-thermal-energy-maxima} and the gaps in Table~\ref{tab:audit-thermal-energy-gaps}.

\subsection{Thermal real-time calculation}
\label{app:audit-realtime}

The thermal energy and real-time intervals are evaluated at fixed central radii from the Monte Carlo fit. At $T=0.5$, the fitted extent is $R^2=3.705721611463$, giving the input $x_2=3705721611463/9000000000000$ in Eq.~\eqref{eq:bfssrt-level8-input}. The intervals in Figs.~\ref{fig:bfssrt-level8-refined} and \ref{fig:bfssrt-earlytime-comparison} are conditional on this central input.

\paragraph{Thermal radius inputs.}
The six-temperature scan uses the weighted quadratic fit to the continuum, large-$N$ ungauged radii of Ref.~\cite{BerkowitzUngauged},
\begin{equation}
 \begin{aligned}
 R^2_{\rm fit}(T)&=a+b(T-0.75)+c(T-0.75)^2,\\
 (a,b,c)&\simeq(3.73894763939239,\,0.209155920485344,\,0.305007235074200).
 \end{aligned}
 \label{eq:audit-thermal-radius-fit}
\end{equation}
The fit treats the six published errors as independent and gives $\chi^2=0.05778$ for three degrees of freedom. Table~\ref{tab:audit-thermal-radius-inputs} lists the input values. The displayed $R^2_{\rm fit}$ decimals are divided by nine exactly in the SDP; the $x_{2,\rm fit}$ column is rounded for display. The fitted standard errors describe radius-input uncertainty. The reported bootstrap intervals are evaluated at the central inputs.
\begin{table}[htbp]
\centering\small
\caption{Radius inputs for the ungauged thermal energy scan. Published radii are from Table~2 of Ref.~\cite{BerkowitzUngauged}. The last column is the standard error of the fitted $x_2$, propagated from the fit covariance.}
\label{tab:audit-thermal-radius-inputs}
\begin{tabular}{@{}rrrrr@{}}
\toprule
$T$ & Published $R^2$ & $R^2_{\rm fit}$ & $x_{2,\rm fit}$ & Fit standard error\\
\midrule
0.5 & 3.707(33) & 3.705721611463 & 0.411746845718 & 0.002272\\
0.6 & 3.714(12) & 3.714436914109 & 0.412715212679 & 0.001040\\
0.7 & 3.729(11) & 3.729252361456 & 0.414361373495 & 0.000793\\
0.8 & 3.752(12) & 3.750167953504 & 0.416685328167 & 0.000870\\
0.9 & 3.775(13) & 3.777183690254 & 0.419687076695 & 0.000811\\
1.0 & 3.811(13) & 3.810299571706 & 0.423366619078 & 0.001329\\
\bottomrule
\end{tabular}
\end{table}

\paragraph{Static thermal EEB feasibility and solver diagnostics.}
Table~\ref{tab:audit-thermal-static-primal-dual} records the static feasibility checks at the common input in Eq.~\eqref{eq:bfssrt-level8-input}. The original-coordinate equality residual is $\|Ay-b\|_\infty$, and the PSD defect is $\max_b\max\{0,-\lambda_{\min}(M_b(y))\}$. These are evaluated after restoring the original static coordinates. The solver-reported \texttt{PFEAS} and \texttt{DFEAS} instead refer to the transformed problem submitted to MOSEK; they are separate from the original-coordinate checks.
\begin{table}[htbp]
\centering\small
\caption{Static thermal feasibility audits at $T=0.5$, $\beta=2$, and $x_2=3705721611463/9000000000000$. The Level-8 solver diagnostics are taken from the last logged iteration of the auxiliary zero-objective feasibility solve. A dash denotes a quantity not saved in the retained static audit or log.}
\label{tab:audit-thermal-static-primal-dual}
\begin{tabular}{@{}lrr@{}}
\toprule
Quantity & Level 6 & Level 8\\
\midrule
Static PSD blocks & 35 & 107\\
Original-coordinate equality residual & $3.84\times10^{-13}$ & $7.35\times10^{-9}$\\
Original-coordinate PSD defect & $2.72\times10^{-11}$ & $3.54\times10^{-9}$\\
Solver \texttt{PFEAS} & --- & $2.2\times10^{-10}$\\
Solver \texttt{DFEAS} & --- & $6.3\times10^{-11}$\\
Solver absolute objective gap $|p_{\rm obj}-d_{\rm obj}|$ & --- & $4.75\times10^{-12}$\\
\bottomrule
\end{tabular}
\end{table}

Both static solves search for a feasible witness with a zero objective. The logged Level-8 solve also uses a finite trace cap of $2\times10^4$ to select a numerical witness; this cap is absent from the production static constraints and the real-time SDP. Its small objective gap therefore concerns this auxiliary feasibility problem and does not establish optimal thermal-energy or correlator endpoints. The retained Level-6 static files contain the original-coordinate checks and the solver status, but do not record \texttt{PFEAS}, \texttt{DFEAS}, or an objective gap.

The thermal correlator calculation uses the corresponding static Gram and EEB feasible set together with the dynamical and two-time positivity constraints of Sec.~\ref{sec:bfssrt-framework}. The radius is fixed to the common external input, while the remaining static moments are optimized jointly with the dynamical variables. The static witness supplies a feasibility check and numerical metrics; it does not fix all initial moments to one selected assignment. These Level-6/8 correlator models have their own EEB source inventories and lifts, specified in Sec.~\ref{sec:bfssrt-framework}, separately from the Level-7/8 thermal-energy scan in Sec.~\ref{sec:bfss-energy-temperature}.

The coordinate and cone counts are given in Table~\ref{tab:bfssrt-model-size}. They are read from the static affine reductions and the assembled quadratic certificate maps of this same run. The 1,648 and 23,321 totals count certificate coordinates before terminal substitution; they are not counts of independent equal-time physical moments. The static numerical ranks are 287 and 5,231, respectively, and the Level-8 terminal substitution removes 1,496 certificate coordinates. These scale checks do not establish completeness of all truncated Hamiltonian identities or primal--dual optimality.

The real-time grid is the union of $\{j/8:j=1,\ldots,12\}$ and $\{0.02j:j=1,\ldots,9\}$. All 84 endpoint directions at each level pass the original-coordinate numerical certificate checks. The PSD tolerance is $10^{-7}$, and the terminal and static coefficient-identity residual tolerances are $10^{-8}$. At Level 6, the largest PSD defect is $9.69\times10^{-8}$, the largest equality residual is $5.57\times10^{-11}$, and the largest original static-identity coefficient residual is $2.48\times10^{-11}$.

At Level 8, all 189 PSD matrices and the original terminal and static identities are independently evaluated from their symbolic expressions with 50-digit arithmetic. The largest PSD defect is $9.69\times10^{-8}$, the largest terminal residual is $1.74\times10^{-13}$, and the largest static-identity coefficient residual is $3.78\times10^{-9}$. Independent evaluations of a common certificate agree on the bound and PSD defect. These checks establish numerical feasibility of the dual certificates used to form the intervals. Their tightness depends on the operator truncation and the quadratic Bernstein ansatz of Eq.~\eqref{eq:bfssrt-bernstein}.

Every sampled Level-8 endpoint in the plotted range $0<t<0.8$ lies inside the corresponding Level-6 interval. At the longer times $t=1.125$ and $t=1.25$, three single-sided Level-8 bounds are weaker than their Level-6 counterparts by $2.21\times10^{-8}$ to $2.14\times10^{-7}$.

\paragraph{Certificate feasibility and primal--dual optimality.}
The real-time certificate checks above and optimization accuracy are recorded separately. For example, the retained Level-8 lower certificate for $\Ree G_I(0.5)$ gives $0.25676074794866505$ and has the rounded diagnostics in Table~\ref{tab:audit-thermal-correlator-primal-dual}. Its original-coordinate equality and PSD checks pass the stated tolerances. The transformed optimization stalled with an absolute objective gap of $2.57\times10^{-7}$, whereas the retained original-coordinate certificate passes the stated feasibility tolerances. This distinction supports the numerical outer bound without certifying optimization to the requested accuracy.
\begin{table}[htbp]
\centering\small
\caption{Diagnostics for the Level-8 real-part lower endpoint at $t=0.5$. The first two rows concern the retained certificate; the last two are archived diagnostics of the transformed optimization attempt before certificate refinement.}
\label{tab:audit-thermal-correlator-primal-dual}
\begin{tabular}{@{}lr@{}}
\toprule
Quantity & Rounded value\\
\midrule
Original-coordinate equality residual & $1.34\times10^{-15}$\\
Original-coordinate PSD defect & $6.17\times10^{-8}$\\
Transformed solver dual-stationarity residual & $1.64\times10^{-2}$\\
Solver absolute objective gap $|p_{\rm obj}-d_{\rm obj}|$ & $2.57\times10^{-7}$\\
\bottomrule
\end{tabular}
\end{table}

The solver gap in this example exceeds $10^{-7}$, and the saved transformed dual-stationarity residual also fails that threshold. The dynamic run therefore does not have a complete optimality certificate at the requested accuracy. More generally, an optimization gap saved before coefficient refinement or feasibility backoff is a diagnostic of that optimization attempt; it is not an independently verified error bar for the retained endpoint. The original-coordinate certificate feasibility checks support the reported numerical outer intervals, while full primal--dual optimality and an exact or interval-arithmetic certificate remain separate requirements. Complete original-coordinate dual audits have not been saved for all thermal real-time directions.

The public code repository provides the static feasibility records, transformed optimization diagnostics, and independent symbolic replays for the fitted-radius calculation reported here.

\paragraph{Initial-radius dependence of the Gaussian comparison.}
The bootstrap input is $x_2=0.4117468457181111\ldots$, while the Gaussian ensemble has $r_{\rm G}=C_{\rm G}(0)=0.36043849312256804$. At each of the nine nodes $t=0.02,0.04,\ldots,0.18$, we divide the slope-subtracted Gaussian value by $r_{\rm G}$ and both slope-subtracted bootstrap endpoints by $x_2$, as prescribed by Eq.~\eqref{eq:bfssrt-radius-normalized-imag}. All nine Gaussian central values lie within the normalized Level-8 intervals; their statistical and fit-sensitivity envelopes overlap these intervals as well. For example, at $t=0.10$,
\begin{equation}
 \mathcal I_{C_{\rm G}}(0.10)\simeq0.0013293169,
 \qquad
 \mathcal I_{G_I}(0.10)\in[0.0012530550,\,0.0013749420].
 \label{eq:bfssrt-radius-normalized-example}
\end{equation}
The cubic radius correction gives
\begin{align}
 \delta_{\rm rad}^{(3)}(t)&=\frac43(x_2-r_{\rm G})t^3,
 &\delta_{\rm rad}^{(3)}(0.10)&\simeq6.8411136794\times10^{-5},\nonumber\\
 \Imm C_{\rm G}(0.10)+\delta_{\rm rad}^{(3)}(0.10)
 &\simeq-0.0494524519,
 \label{eq:bfssrt-radius-cubic-example}
\end{align}
which lies inside the unnormalized Level-8 interval in Sec.~\ref{sec:bfssrt-all-irrep-results}. This cubic correction places all nine Gaussian central values within the corresponding original intervals. Both comparisons use the computed Gaussian trajectories and the same bootstrap endpoints. They isolate the known low-order radius dependence; the higher-order coefficients retain the remaining initial-moment and propagation dependence. A comparison with a common initial moment assignment would test the dynamical approximation under matched inputs. The intervals in this appendix condition on the fitted central radius; propagating its Monte Carlo uncertainty is a separate input-sensitivity calculation.

\subsection{Squeezed-state equal-time calculation}
\label{app:audit-quench}

We remove proved common kernels and use exact, objective-preserving dual facial reductions before the high-precision solve. All retained PSD families are kept, and every reported dual solution is pulled back through the reductions. The cluster calculations use SDPB~3.1.0~\cite{SimmonsDuffinSDPB} with 1024-bit arithmetic. The acceptance thresholds are $5\times10^{-7}$ for the PSD defect, absolute primal--dual gap, and sum of absolute complementarity terms, and $10^{-8}$ for unscaled equality and dual-stationarity residuals.

The conditioned $J$ scan fixes the diagonal norms of the $\mathbf9$ and $\mathbf{36}$ two-fermion rows in the conventions of Eq.~\eqref{eq:current-cg-convention}:
\begin{equation}
 f_{\mathbf9}^{\rm ref}\simeq4.82451,\qquad
 f_{\mathbf{36}}^{\rm ref}\simeq0.506612 .
 \label{eq:quench-four-fermion-reference}
\end{equation}
These are a jointly feasible reference assignment in the truncated initial thermal moment problem, rather than Monte Carlo measurements. The constraints use the exact saved values; the decimals above are for display only. Their joint original-coordinate feasibility was checked before the dynamical scans. The Level-8 closure check covers 266 words and 2,528 invariant channels, yielding 5,056 real derivative rows before dependencies and a projected rank of 116. Degree-ten Bernstein tests and projected evolution impose the dynamical constraints of Sec.~\ref{sec:bfss-quench-equal-time}.

\subsection{Finite-\texorpdfstring{$N$}{N} static calculation}
\label{app:audit-finite}

The finite-color numerical dataset reported in Sec.~\ref{sec:finite N} consists of the completed $SU(3)$ $K$ and $R^4$ scans and the saved endpoint vectors used to close the Level-10 curves. The $m=1$ construction is retained as a method description; its older numerical scans are not inputs to these figures. Table~\ref{tab:su3-full-color-spin-sizes} reports independently reduced complete component models with fixed-radius dimensions $14$, $22$, $161$, and $488$ at Levels 6, 7, 9, and 10. Normalization and radius are independent of the admitted Ward equations. The Level-10 exact replay covers all $61,906$ admitted real rows, including every one of the $20,946$ top-source rows; the $196$ excluded legacy equations are absent. This replay verifies the generated catalog and its elimination, rather than proving the separate asymptotic and operator-domain assumptions.

Four distinct checks enter the saved-state analysis.
\begin{enumerate}[leftmargin=*]
 \item The actual native input is bound to the exact affine chart and coefficient fragments. All pieces of a terminal or committed binary checkpoint are checked for a common generation, process geometry, and consistent primal vector. A small gap observed at another iteration is not assigned to this state.
 \item Original, unshifted Gram matrices $G_b(q)$ are reconstructed from the saved coordinates. Their PSD tests are separate from those of the native primal slack matrices $X_b$; positive $X_b$ alone does not establish $G_b(q)\succeq0$. The residual $G_b(q)-X_b$ is assessed in the original coordinates. Numerical interval PSD checks, and exact congruence lifts when available, are recorded for the primal and dual matrices. The right-endpoint vector is included as a numerical candidate, without a claim of original-coordinate PSD certification.
 \item Physical objective values are replayed with all affine constants restored. In particular, the fourth-moment objective is the double trace in Eq.~\eqref{eq:su3-radial-normalization}, and its plotted value is divided by $729$. The absolute physical objective difference is reported separately from the native normalized gap used to select candidates.
 \item Dual PSD and dual stationarity are checked independently. For a minimization pencil $G_b(q)=G_b^{(0)}+\sum_jq_jG_b^{(j)}$ and objective $c_0+c\cdot q$, write
 \begin{equation}
  \rho_j=c_j-\sum_b\Tr(G_b^{(j)}Z_b),\qquad
  d=c_0-\sum_b\Tr(G_b^{(0)}Z_b).
 \end{equation}
 The original-coordinate identity is
 \begin{equation}
  p-d=\sum_b\Tr(G_b(q)Z_b)+\rho\cdot q .
  \label{eq:su3-original-gap-identity}
 \end{equation}
 A small native gap does not bound the last term without control of the physical coordinates and residual. A strict dual bound requires stationarity and PSD to be certified, or a rigorous correction with an explicit error budget. The scans are therefore reported uniformly as numerical candidates rather than strict dual certificates.
\end{enumerate}

The kinetic dataset contains $75$ fixed-radius samples from Levels 6, 7, and 9 and one corresponding minimum-radius point for each level, together with $30$ Level-10 fixed-radius samples and its left and right endpoint vectors. The Level-9 refinements at $x_2=0.330$, $0.335$, $0.340$, and $0.345$ have completed checks of all $202$ original Gram blocks, lifted dual PSD, and the original gap identity. These checks do not imply exact dual stationarity. The Level-10 curve also includes explicitly selected numerical candidates, including the upper sample at $x_2=1.375$; the candidate designation does not assert identical PSD-certificate coverage for every entry.

The fourth-moment figure contains $30$ Level-6 lower samples and $31$ Level-10 fixed-radius directions, together with the separate common endpoint vectors. It displays only Levels 6 and 10. The full stored fixed-radius dataset has $71$ directions, of which $63$ have recorded original-coordinate PSD audits. Eight Level-10 directions are included as numerical candidate values: the upper directions at $0.3256$ and $89/150$, the lower direction at $1.22$, both directions at $1.36$ and $1.375$, and the lower direction at $1.385$. This provenance distinction is separate from the completion of the reported numerical dataset and is not encoded by dashed or solid line styles.

The common right endpoint in Eq.~\eqref{eq:su3-right-candidate} uses one complete saved vector from iteration 185, with native gap $5.30495\times10^{-8}$. This is the lowest-gap complete same-vector record selected for the displayed dataset; a smaller gap seen at another iteration without a corresponding $K/R^4$ vector is not combined with it. Both panels of Fig.~\ref{fig:finite-rank-comparison} use this same endpoint. Solid line segments connect it to the sampled upper and lower branches; this numerical closure does not certify a global maximum or interpolation between samples.

Decimal scan labels do not redefine their inputs: for example, $0.436667$, $0.593333$, $0.906667$, and $1.063333$ denote $131/300$, $89/150$, $68/75$, and $319/300$, respectively. Both coordinates of either radius endpoint, and the associated $K$ and $R^4$, are evaluated on a single saved primal vector. Vectors with a certified negative original Gram direction are distinguished from states with positive native slack matrices; a failed-vector test alone does not prove infeasibility of the full SDP.

The fixed-radius curves use the $488$-coordinate model, and the endpoint calculation uses its $489$-coordinate free-radius extension. Common-kernel compression and exact equality elimination certify their stated algebraic reductions, without establishing that all numerical ill-conditioning has been removed.

\subsection{Quartic MQM benchmarks}
\label{app:audit-quartic}

For each real-part bound, we obtain one exact endpoint and 24 verified SDP points. The imaginary part vanishes exactly at the five \(t=0\) points; its other 20 points are verified SDP bounds. Over the full run, we find
\begin{equation}
 \lambda_{\min}^{\rm worst}=-2.82\times10^{-8},
 \qquad
 r_{\rm eq}^{\rm worst}=2.86\times10^{-8},
 \label{eq:validation}
\end{equation}
within the \(10^{-6}\) acceptance tolerance. Here $\lambda_{\min}^{\rm worst}$ is the smallest checked PSD eigenvalue across all reported points and cones, and $r_{\rm eq}^{\rm worst}$ is the largest absolute unscaled equality residual.

For the Level-6 $N_f=4$ component optimizations, the equality residual is $1.12\times10^{-8}$ and the lowest checked full-PSD eigenvalue is about $-2.05\times10^{-8}$. At Level 8, $N_f=4$, these become $6.40\times10^{-8}$ and $-6.95\times10^{-8}$. In an exhaustive diagnostic scan across all 252 Level-6 ambient component rows (504 objective directions), the solver records 122 direct optima, 38 values fixed by linear equality, 212 fixed by symmetry, 44 unbounded directions, and 88 solver failures occurring on numerically ill-conditioned high-degree ambient entries not used in the physical $C_X(\tau)$ bounds in Appendix~\ref{subsubsec:quartic-frequency-results}.

These diagnostic counts describe ambient component objectives. The physical $C_X(\tau)$ intervals use the accepted joint optimizations and the analytic Fourier remainder of Appendix~\ref{app:frequency sdp}.

\section{Bound-state spectral weight near the two-D0 threshold}
\label{app:two-d0-point-weight}

\begin{proof}[Proof of Proposition~\ref{prop:current-bound-weight}]
We first bound the spectral weight of $\mathcal W|\Omega\rangle$ near threshold. Equations~\eqref{eq:current-window-estimate}--\eqref{eq:current-comparison-estimate} below collect the estimates from Ref.~\cite[Appendices~D.5 and D.6]{MuramatsuResponse} that enter the argument. We then compare the real-time propagation of each radial shell with free motion and sum the resulting bounds on the projection onto normalizable eigenstates.

\paragraph{The quadrupole source.}
Use the canonical two-body Hamiltonian $h$ of Ref.~\cite[Appendix~D]{MuramatsuResponse} and let $\eta$ be the quadrupole vector $\mathcal W|\Omega\rangle$ in these coordinates. Fixed unit conversions leave the exponents unchanged. Set $P_\epsilon=\mathbf1_{(0,\epsilon]}(h)$ and $w=(1+|x|^2)^{1/2}$, where $|x|$ is the full matrix radius. In the total $\mathbf{44}$ sector the weighted resolvent estimate of Ref.~\cite[Appendix~D.5]{MuramatsuResponse} gives
\begin{equation}
 \|P_\epsilon v\|
 \leq (2\epsilon)^{3/2}\|(h+\epsilon)^{-3/2}v\|
 \lesssim \epsilon^{3/2}\|w^3v\| .
 \label{eq:current-window-estimate}
\end{equation}
The first inequality follows by spectral calculus on $(0,\epsilon]$. The constants below are uniform for small $\epsilon$ and large shell radius $L$.

Let $y\in\mathbb R^9$ denote the relative coordinate, $r=|y|$, $n=y/r$, and $h_0=-\Delta_y/2$. Equations~(D.7) and (D.8) of Ref.~\cite{MuramatsuResponse} give the decomposition and comparison estimate
\begin{align}
 \eta&=J_d f+v_0,\qquad
 f(y)=\chi_{\rm out}(r)r^{-7}b(n),\qquad \|w^3v_0\|<\infty,
 \label{eq:current-tail-split}\\
 \|(hJ_d-J_dh_0)g\|
 &\lesssim\sum_{j=0}^3
 \|\langle y\rangle^{-\beta_j}\nabla^j g\|_2,\qquad
 (\beta_0,\beta_1,\beta_2,\beta_3)=(7/2,5/2,3,7/2).
 \label{eq:current-comparison-estimate}
\end{align}
Here $\chi_{\rm out}$ cuts off the interior, $b$ is a smooth angular wavefunction with the slow fermion polarizations, and $\langle y\rangle=(1+r^2)^{1/2}$. The insertion $J_d$ embeds the slow state into the physical valley. It includes the fast vacuum and both corrections of Ref.~\cite[Appendix~D.6]{MuramatsuResponse}. Its coefficients are bounded in the fast Hilbert norm after the interior cutoff, and it contains at most one slow derivative. Thus $\|J_d g\|\lesssim\|g\|_{H^1(\mathbb R^9)}$ on the physical slow sector. In Eq.~\eqref{eq:current-comparison-estimate} we include the fixed inner collar and the rapidly decaying cutoff terms, and weaken the last decay power from $5$ to $7/2$.

\paragraph{Propagation of one shell.}
Apply a smooth dyadic partition to $f$ in the relative radius and absorb the bounded radii into $v_0$. Radial cutoffs preserve the Weyl symmetry and the total $\mathbf{44}$. For $L=2^m\gg1$ the shell has the form
\begin{equation*}
 f_L=L^{-5/2}U_L g,\qquad (U_Lg)(y)=L^{-9/2}g(y/L),
\end{equation*}
with $g$ smooth and supported on a fixed annulus. The factor $L^{-5/2}$ comes from $r^{-7}$ and the nine-dimensional volume measure. The shell expansion converges absolutely in $H^1$, hence also in the physical norm after applying $J_d$. On the support of $J_d$ one has $w\lesssim\langle y\rangle$. Its coefficient bounds therefore give $\|w^3J_df_L\|\lesssim L^{1/2}$. To bound the overlap with eigenstates, propagate the same shell with the free Hamiltonian. For $0<\beta<9/2$ and $0\leq j\leq3$,
\begin{equation*}
 \big\||y|^{-\beta}\nabla^j e^{-\ii\tau h_0}g\big\|_2
 \lesssim (1+|\tau|)^{-\beta}.
\end{equation*}
Inside the ball of radius $1+|\tau|$, the free $L^\infty$ estimate for these data gives a factor $(1+|\tau|)^{-9/2}$, and the squared weight integrates as $r^{8-2\beta}\dd r$. Outside the ball the estimate follows from unitarity. With $D_d=hJ_d-J_dh_0$ and $t=L^2\tau$, Eq.~\eqref{eq:current-comparison-estimate} implies
\begin{equation}
 \int_0^\infty\!\|D_de^{-\ii t h_0}f_L\|\,\dd t
 \lesssim L^{-5/2+2}\sum_{j=0}^3 L^{-\beta_j-j}
 \int_0^\infty(1+\tau)^{-\beta_j}\,\dd\tau
 \lesssim L^{-4}.
 \label{eq:current-shell-propagation}
\end{equation}
Indeed, $\min_j(\beta_j+j)=7/2$ and each $\beta_j>1$.

Write $g_t=e^{-\ii t h_0}f_L$. Each $g_t$ is Schwartz. Approximating it in $H^3$ by smooth radial cutoffs gives convergence of $J_dg_t$ and of $J_dh_0g_t+D_dg_t$ in the physical norm by the $H^1$ bound and Eq.~\eqref{eq:current-comparison-estimate}. Closedness of $h$ therefore puts $J_dg_t$ in its domain. Since $t\mapsto g_t$ is differentiable in $H^1$, we obtain
\begin{equation*}
 \frac{\dd}{\dd t}\big(e^{\ii t h}J_dg_t\big)
 =\ii e^{\ii t h}D_dg_t,\qquad
 \Phi_L^+=\lim_{t\to+\infty}e^{\ii t h}J_dg_t,\qquad
 \|\Phi_L^+-J_df_L\|\lesssim L^{-4},
\end{equation*}
where the norm limit and the final bound follow from Eq.~\eqref{eq:current-shell-propagation}.

For each normalizable eigenvector $\phi$ of $h$, the modulus of its overlap with $e^{\ii t h}J_dg_t$ equals $|\langle\phi,J_dg_t\rangle|$. The vectors $J_dg_t$ are uniformly bounded in norm by conservation of the free $H^1$ norm. On each fixed ball they tend to zero in norm by free dispersion of $g_t$ and its first derivatives. Truncating $\phi$ to a ball and then sending its radius to infinity gives $\langle\phi,\Phi_L^+\rangle=0$. Orthogonality to the closed span of the eigenvectors implies
\begin{equation*}
 \|\Pi_{\rm b}J_df_L\|=\|\Pi_{\rm b}(J_df_L-\Phi_L^+)\|\lesssim L^{-4}.
\end{equation*}

\paragraph{Summing over separations.}
The projections $\Pi_{\rm b}$ and $P_\epsilon$ commute. For each shell we take the smaller of the low-energy estimate~\eqref{eq:current-window-estimate} and the bound-state estimate above. Splitting the dyadic sum at $L=\epsilon^{-1/3}$ gives
\begin{equation}
 \begin{aligned}
 \|\Pi_{\rm b}P_\epsilon\eta\|
 &\lesssim \epsilon^{3/2}
 +\sum_{L\ {\rm dyadic}}\min\{\epsilon^{3/2}L^{1/2},L^{-4}\}\\
 &\lesssim \epsilon^{3/2}
 +\epsilon^{3/2}(\epsilon^{-1/3})^{1/2}
 +(\epsilon^{-1/3})^{-4}
 =O(\epsilon^{4/3}) .
 \end{aligned}
 \label{eq:current-sum-shells}
\end{equation}
Squaring gives $F_{W,{\rm b}}(\epsilon)=O(\epsilon^{8/3})$. To transfer this estimate to the current, return to the two-body units of Sec.~\ref{sec:current-threshold}. On positive energies, Eq.~\eqref{eq:current-quadrupole-state-identity} gives $|\eta_O\rangle=H\mathsf U_\alpha|\eta_W\rangle$. The unitary $\mathsf U_\alpha$ commutes with the spectral projections of $H$ and preserves the closed span of its positive-energy eigenvectors. Hence
\begin{equation*}
 F_{O,{\rm b}}(\epsilon)=
 \int_{(0,\epsilon]}\omega^2\,\dd F_{W,{\rm b}}(\omega)
 \leq\epsilon^2F_{W,{\rm b}}(\epsilon)=O(\epsilon^{14/3}).
 \qedhere
\end{equation*}
\end{proof}

\end{document}